\documentclass[11pt,a4paper]{article}
\usepackage{amscd,amsmath,amssymb,amsfonts,xspace,mathrsfs,mathtools,amsthm}
\usepackage[color,matrix,arrow]{xy}
\usepackage[dvipsnames]{xcolor}
\usepackage{xr-hyper}
\usepackage{jheppub}
\usepackage[utf8]{inputenc}
\usepackage{xspace}
\usepackage{bm}
\usepackage{float}
\usepackage{bbm}
\usepackage{graphicx}
\usepackage{stmaryrd}
\SetSymbolFont{stmry}{bold}{U}{stmry}{m}{n}
\usepackage[shortlabels]{enumitem}
\usepackage{array,amsmath,booktabs}
\usepackage{slashed}
\usepackage{longtable}
\usepackage{tensor}
\usepackage{caption}
\usepackage{subcaption}
\usepackage{enumitem}
\usepackage[textsize=tiny]{todonotes}
\usepackage{slashed}
\usetikzlibrary{positioning,arrows.meta,calc}

\usepackage{needspace}
\usepackage{titlesec}
\usepackage{tocloft}

\renewcommand*{\backref}[1]{}
\renewcommand*{\backrefalt}[4]{{%
    \ifcase #1 % Not cited
    \or [Cited: p.~#2.]%
    \else [Cited: p. #2.]%
    \fi%
}}

\usepackage{diagbox}
\usepackage{pdflscape}
\usepackage{silence}
\usepackage{booktabs, cellspace, hhline}
\newcommand{\sss}[1]{\medskip \noindent  \textbf{#1}}
\usepackage{booktabs, cellspace, hhline}
\newcommand{\RN}[1]{%
  \textup{\uppercase\expandafter{\romannumeral#1}}%
}
\makeatletter
\def\th@plain{%
  \thm@notefont{}%
  \itshape
  \addtolength\thm@preskip\parskip
  \addtolength\thm@postskip\parskip
}
\makeatother

\newcommand{\ci}{\mathbb{S}^1_\beta}

\newcommand{\Sbeta}{\mathbb{S}^1_{\beta}}

\newcommand{\SW}{{\rm SW}}
\newcommand{\ws}{Weierstra{\ss}}

\newcommand{\UV}{{\rm UV}}
\newcommand{\IR}{{\rm IR}}

\providecommand{\qq}{\mathsf{q}}

\newcommand{\SU}{{\rm SU}} 
\newcommand{\SO}{{\rm SO}} 
\newcommand{\ie}{\emph{i.e.}}

\newcommand{\tr}{\text{tr}\,}

\newcommand{\spinc}{\text{Spin}^c} 
 
\newcommand{\Res}{\text{Res}}

\newcommand{\U}{{\rm U}}

\newcommand{\nstar}{\CN=2^*}

\newcommand{\jt}{\vartheta}
\newcommand{\tn}{\tau_0} 
\newcommand{\uv}{\tau_0}
\newcommand{\chih}{{\chi_{\rm h}}}

\newcommand{\bea}{\begin{equation} \begin{aligned}}
\newcommand{\eea}{\end{aligned} \end{equation}}
\newcommand{\beasmall}{\begin{equation}\footnotesize\begin{aligned}}
\newcommand{\eeasmall}{\end{aligned}\footnotesize\end{equation}}
\newcommand{\be}{\begin{equation}} 
\newcommand{\ee}{\end{equation}} 
\newcommand{\bes}{\begin{equation*}}
\newcommand{\ees}{\end{equation*}}

\newcommand{\im}{i}
\newcommand{\tC}{\mathtt C}
\newcommand{\tD}{\mathtt D}

\newcommand{\tu}{\mathtt u}
\newcommand{\tU}{\mathtt U}

\newcommand{\tv}{\mathtt v}

\newcommand{\CF}{\mathcal{F}}

\newcommand{\CI}{\mathcal{I}}
\newcommand{\CJ}{\mathcal{J}}

\newcommand{\CL}{\mathcal{L}} 
  
\newcommand{\CN}{\mathcal{N}}
\newcommand{\CO}{\mathcal{O}}

\newcommand{\CR}{\mathcal{R}}

\newcommand{\BR}{\mathbb{R}}

\newcommand{\BC}{\mathbb{C}}

\newcommand{\BZ}{\mathbb{Z}}

\newcommand{\sfq}{\mathsf{q}}

\newcommand{\bfk}{{\boldsymbol k}}

\newcommand{\bfmu}{{\boldsymbol \mu}}

\newcommand{\Tr}{\text{Tr}}

\newcommand{\SL}{\text{SL}(2,\BZ)}

\title{Refined Vafa--Witten invariants from the $U$-plane}

\abstract{
We study the 5d $\mathcal N=1^*$ theory, {\it i.e.}, $\mathfrak{su}(2)$ super Yang--Mills theory with a massive adjoint hypermultiplet, partially twisted on $X\times\mathbb S^1_\beta$ with $X$ a simply-connected four-manifold. The twist uses a background for the hypermultiplet flavour symmetry to couple it to a $\mathrm{Spin}^c$ structure on $X$. The partition function is a Witten index graded by this flavour symmetry, and for K\"ahler $X$ with the canonical $\mathrm{Spin}^c$ structure it computes refined Vafa--Witten invariants. Starting from the Ruijsenaars--Schneider integrable system, we determine the Seiberg--Witten geometry and its Coulomb branch functions in closed form, through the double-cover relation to the 4d $\mathcal N=2^*$ theory. We evaluate the partition function through the low-energy description and determine the couplings to the flavour background in closed form from the blowup formula. For rational surfaces, the $U$-plane integral reduces to a residue at a single point, giving closed-form generating functions in terms of mock modular forms and their non-holomorphic completions. We give the generating function for all blowups of $\mathbb P^2$, and evaluate it explicitly for $\mathbb P^2$ and the Hirzebruch surfaces $\mathbb F_0$ and $\mathbb F_1$, finding agreement with results in algebraic geometry and equivariant supersymmetric localisation. For K3 surfaces, the $U$-plane integral vanishes, and the contributions of the singularities reproduce the formula of Göttsche--Kool and Thomas, with the instanton and monopole branches arising from different singularities. The 4d limit agrees with the calculation of Manschot--Moore and recovers the unrefined Vafa--Witten invariants.}  

\author[1]{Elias Furrer,}
\affiliation[1]{NHETC and Department of Physics and Astronomy, Rutgers University,  \\ 126 Frelinghuysen Rd., Piscataway NJ 08855, USA}
\emailAdd{elias.furrer@physics.rutgers.edu}

\author[2]{Osama Khlaif}
\affiliation[2]{Philippe Meyer Institute, Physics Department, École Normale Supérieure (ENS), Université PSL, 24 rue Lhomond, F-75231 Paris, France}
\emailAdd{osama.khlaif@phys.ens.fr}

\preprint{}
\begin{document}
\maketitle
\baselineskip=18pt

\newpage
\section{Introduction and summary}\label{sec:intro}

Topological quantum field theory has been a fruitful source of insights into the topology of four-manifolds ever
since Witten's construction of Donaldson invariants from a topologically twisted $\mathcal N=2$ gauge
theory~\cite{Witten:1988ze}. The path integral of the twisted theory localises onto a finite-dimensional moduli
space, and its correlation functions become intersection numbers on this space. A particularly rich example is the
Vafa--Witten (VW) twist of $\mathcal N=4$ super Yang--Mills (SYM) theory~\cite{Vafa:1994tf}. Its partition function on a
four-manifold $X$ computes Euler characteristics of moduli spaces of instantons, and S-duality predicts that their
generating functions are modular. This prediction has been tested and extended in a large body of work, in
particular for rational surfaces, using the blowup formula, wall-crossing and toric
localisation~\cite{Klyachko1991,Yoshioka1994,Yoshioka1995,Dijkgraaf:1997ce,Haghighat:2012bm,Kool2015,Manschot:2010nc,Manschot:2011dj,Manschot:2011ym,Bringmann:2010sd,Manschot:2014cca,Alexandrov:2019rth,Beaujard:2020sgs,Dabholkar:2020fde,Alexandrov:2026lrd}.

A natural refinement replaces the Euler characteristic by the $\chi_y$-genus. Mathematically, the refined
VW invariants were introduced by Göttsche and Kool as virtual $\chi_y$-genera of moduli spaces of
sheaves~\cite{Gottsche:2017vxs}, and put on a firm footing by Tanaka and
Thomas~\cite{tanaka2017vafa,Thomas:2018lvl}, who define them by $\mathbb C^*$-localisation on the moduli space of
Higgs pairs. The fixed locus has two types of components: the instanton branch, \ie, the moduli space of
(semi)stable sheaves, and the monopole branch, which contributes for instance for surfaces with
$p_g>0$~\cite{Laarakker:2018cwb,Thomas:2018lvl,liu2023semistable}. More recently, the blowup formula for the instanton
part~\cite{Kuhn:2022blowup} and a wall-crossing approach via framed sheaves~\cite{Arbesfeld:2026nxw} were
established.

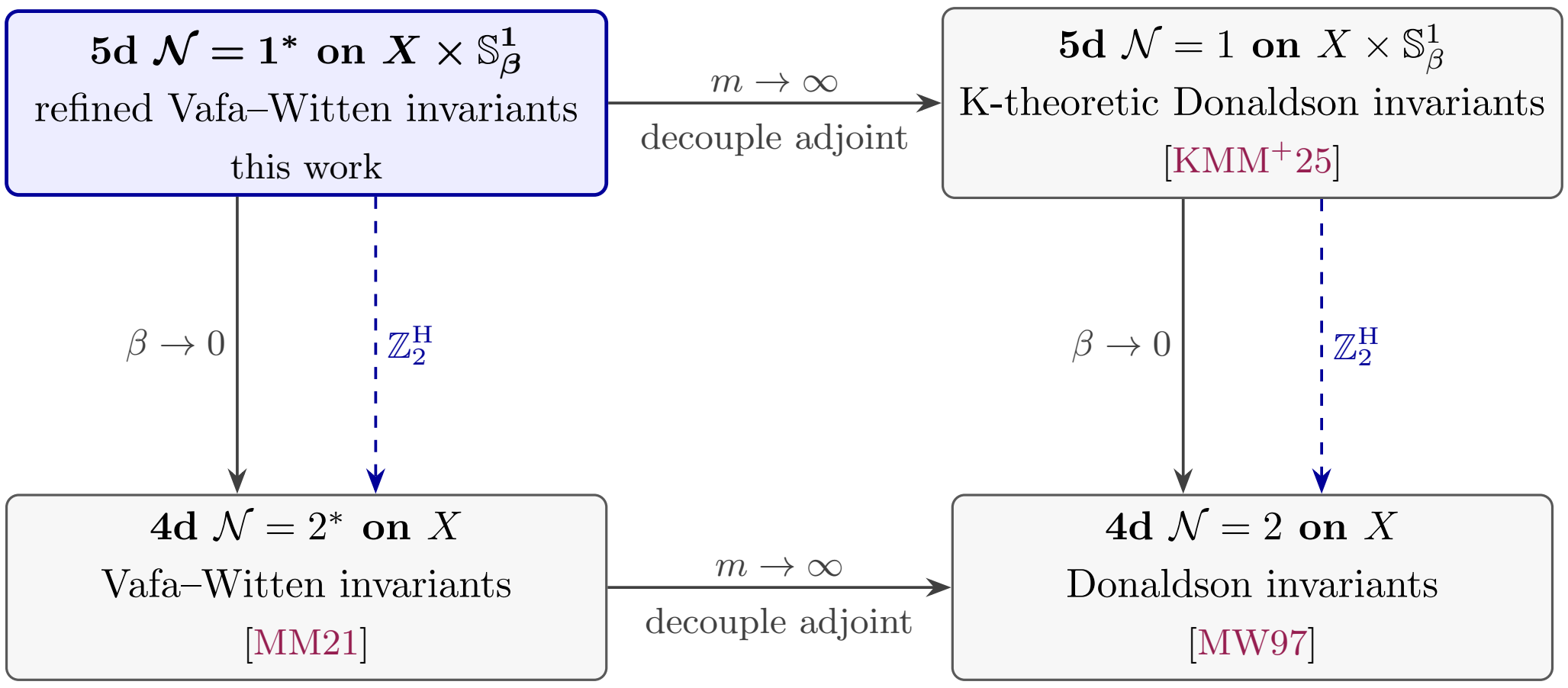
\begin{figure}[ht]
\centering
\begin{tikzpicture}[
    >={Stealth[length=2.2mm]},
    theory/.style={draw, rounded corners=3pt, line width=0.6pt, align=center,
        minimum width=5.2cm, minimum height=1.55cm, inner sep=4pt, font=\small},
    ours/.style={theory, fill=blue!7, draw=blue!60!black, line width=0.9pt},
    known/.style={theory, fill=gray!6, draw=gray!70!black},
    uv/.style={theory, minimum width=5.2cm, minimum height=0.9cm, fill=orange!8, draw=orange!70!black, dashed},
    lim/.style={->, line width=0.7pt, black!75},
    fold/.style={->, line width=0.7pt, blue!60!black, dashed},
    lab/.style={font=\footnotesize, fill=white, inner sep=1.5pt}
]
\node[ours]  (A) at (0,0)   {\textbf{5d $\boldsymbol{\CN=1^*}$ on $\boldsymbol{X\times\Sbeta}$}\\[1pt]
                             refined Vafa--Witten invariants\\[1pt]
                             {\footnotesize this work}};
\node[known] (B) at (8.2,0) {\textbf{5d $\CN=1$ on $X\times\Sbeta$}\\[1pt]
                             K-theoretic Donaldson invariants\\[1pt]
                             {\footnotesize \cite{Kim:2025fpz}}};
\node[known] (C) at (0,-4.2) {\textbf{4d $\CN=2^*$ on $X$}\\[1pt]
                             Vafa--Witten invariants\\[1pt]
                             {\footnotesize \cite{Manschot:2021qqe}}};
\node[known] (D) at (8.2,-4.2) {\textbf{4d $\CN=2$ on $X$}\\[1pt]
                             Donaldson invariants\\[1pt]
                             {\footnotesize \cite{Moore:1997pc}}};
\draw[lim] (A) -- node[lab,above=1pt] {$m\to\infty$} node[below=1pt,font=\footnotesize] {decouple adjoint} (B);
\draw[lim] (C) -- node[lab,above=1pt] {$m\to\infty$} node[below=1pt,font=\footnotesize] {decouple adjoint} (D);
% 4d limits
\draw[lim] ([xshift=-6mm]A.south) -- node[lab,left=1pt] {$\beta\to0$} ([xshift=-6mm]C.north);
\draw[lim] ([xshift=-6mm]B.south) -- node[lab,left=1pt] {$\beta\to0$} ([xshift=-6mm]D.north);
% Z2 quotients
\draw[fold] ([xshift=6mm]A.south) -- node[lab,right=1pt,text=blue!60!black] {$\mathbb Z_2^{\rm H}$} ([xshift=6mm]C.north);
\draw[fold] ([xshift=6mm]B.south) -- node[lab,right=1pt,text=blue!60!black] {$\mathbb Z_2^{\rm H}$} ([xshift=6mm]D.north);
\end{tikzpicture}
\caption{The four theories and their relations. The 4d limit is given by $\beta\to0$, while the $\mathbb Z_2^{\rm H}$ quotient relates Seiberg--Witten geometries of the 5d and 4d theories at finite radius $\beta$. Decoupling the adjoint hypermultiplet (horizontal) gives pure 5d/4d SYM.}
\label{fig:theories}
\end{figure}

Physically, the refinement has a natural origin in five and six dimensions. The 6d $\mathcal N=(2,0)$ theory of type $A_1$ on
$X\times T^2$ gives $\mathcal N=4$ SYM theory on $X$, whose coupling $\tau_0$ is the complex structure of the
torus~\cite{Witten:1995zh}. Keeping one circle $\mathbb S^1_\beta$ of finite size, and twisting the boundary
condition around it by a flavour holonomy, gives the 5d $\mathcal N=1^*$ theory, \ie, 5d $\mathcal N=1$ SYM
theory with a massive adjoint hypermultiplet, on $X\times\mathbb S^1_\beta$. After a partial topological twist along
$X$, its partition function is the Witten index of supersymmetric quantum mechanics on the moduli space, graded by the
charge of the $\mathrm U(1)^{(\rm A)}$ symmetry that rotates the adjoint hypermultiplet. Its fugacity $y=e^{-\beta m}$
refines the Euler characteristic into the $\chi_y$-genus~\cite{Hollowood:2003vt}. The 5d $\mathcal N=1^*$ theory is thus a natural parent theory for the other three theories shown in Figure~\ref{fig:theories}. Decoupling the adjoint hypermultiplet
gives pure 5d $\mathcal N=1$ SYM theory, whose partition function computes K-theoretic Donaldson
invariants~\cite{Gottsche:2006,Kim:2025fpz}. In the four-dimensional limit $\beta\to0$, one obtains the 4d
$\mathcal N=2^*$ and $\mathcal N=2$ theories, which compute the VW and Donaldson invariants,
respectively~\cite{Vafa:1994tf,Labastida:1998sk,Manschot:2021qqe,Moore:1997pc,mm1998,Marino:1998bm}.

There are two complementary ways to evaluate such partition functions. In the UV, one can use supersymmetric
localisation in the $\Omega$-background. On a toric surface, this reduces the path integral to a sum over fluxes of
products of Nekrasov partition functions at the fixed points of the torus
action~\cite{Ne,Nakajima:2003pg,Nakajima:2005fg,Gottsche:2006,Bershtein:2015xfa,Bershtein:2016mxz,Bonelli:2020xps,Closset:2022vjj,Dennemann:2026idg}.
Recently, the partition function of the 5d $\mathcal N=1^*$ theory on toric surfaces was computed in this way, and shown
to reproduce the refined VW invariants~\cite{Khlaif:2026rnb,KPTtoAppear1}. In the IR, one can instead integrate over
the Coulomb branch of the low-energy effective theory, following Moore and Witten~\cite{Moore:1997pc}. The
partition function then splits into two parts,
\begin{equation}\label{eq:Zdecomp}
  Z^J_{\bm\mu}=\Phi^J_{\bm\mu}+\sum_j Z^J_{{\rm SW},j}~,
\end{equation}
where $\Phi^J_{\bm\mu}$ is the integral over the Coulomb branch, the $u$-plane in four dimensions and the $U$-plane
in five, and $Z^J_{{\rm SW},j}$ are the contributions of its singularities, which are expressed in terms of
Seiberg--Witten (SW) invariants~\cite{Witten:1994cg}. The $U$-plane integral is non-zero for $b_2^+\leq 1$, where it
captures the dependence on the period point $J$. For $b_2^+>1$, only the SW contributions remain.

In recent years, Coulomb branch integrals have seen a revival. They have been evaluated for the 4d $\mathcal N=2^*$ theory~\cite{Manschot:2021qqe}, Argyres--Douglas theories~\cite{Moore:2017cmm}, massive SQCD~\cite{Aspman:2021vhs,Aspman:2022sfj,Aspman:2023ate,FMM:future}, theories of higher rank~\cite{Furrer:2026aea}, and pure 5d $\mathcal N=1$ SYM on a circle~\cite{Kim:2025fpz,Closset:2023pmc}.\footnote{See also~\cite{Korpas:2017qdo,Korpas:2019ava,Korpas:2019cwg,Shapere:2008zf,Furrer:2026byd,Pei:2025cud,Cushing:2023rha}.}
The next natural step is then to include matter. In this paper, we derive and evaluate the $U$-plane integral of the
5d $\mathcal N=1^*$ theory on $X\times\mathbb S^1_\beta$, which computes under certain conditions the refined VW invariants of $X$. Strictly speaking, we perform the Donaldson--Witten twist along $X$, with a $\mathrm{Spin}^c$ structure for the adjoint hypermultiplet. For K\"ahler surfaces and the canonical $\mathrm{Spin}^c$ structure, this agrees with the Vafa--Witten twist~\cite{Manschot:2021qqe,Khlaif:2026rnb}. The circle $\mathbb S^1_\beta$ is not twisted: it turns the cohomological invariants of the four-dimensional theory into a Witten index, \ie,  into their K-theoretic refinement. The main new
ingredient compared to~\cite{Kim:2025fpz} is the background for the flavour symmetry $\mathrm U(1)^{(\rm A)}$, whose
fugacity is the refinement parameter $y$. The SW geometry is that of rank-one M-strings~\cite{Haghighat:2013gba},
described by the elliptic Ruijsenaars--Schneider
system~\cite{Ruijsenaars:1986vq,Ruijsenaars:1987,Nekrasov:1996cz,Braden:1999zp}, the relativistic version of the
elliptic Calogero--Moser system of $\mathcal N=2^*$~\cite{Donagi:1995cf}. Its $U$-plane is a double cover of the
$u$-plane of the 4d $\mathcal N=2^*$ theory, reflecting the two holonomy saddles of the 5d
theory~\cite{Hwang:2017nop,Jia:2022dra,Furrer:2024zzu}.

Compared to equivariant localisation in the UV, the Coulomb branch approach has several advantages:
\begin{itemize}
\item It gives closed-form generating functions to all orders in $\sfq=e^{2\pi i\tau_0}$,  in terms of (mock) modular forms, together
  with their non-holomorphic completions. These completions are required by
  S-duality~\cite{Vafa:1994tf,Dabholkar:2020fde,Alexandrov:2019rth,Beaujard:2020sgs}.
\item The $U$-plane integral depends on $X$ only through its intersection form and the period point $J$, and the SW
  contributions only through the SW invariants of $X$~\cite{Moore:1997pc}. The approach therefore applies to any smooth,
  simply-connected four-manifold, and does not require a torus action. In particular, it treats non-toric surfaces
  such as K3 on the same footing. 
\item The dependence on $J$ is explicit. Wall-crossing is a total derivative on the $U$-plane, and the generating
  function in any chamber follows from the one in a reference chamber by adding an indefinite theta
  series~\cite{Gottsche:1996aoa,ZwegersThesis,Manschot:2021qqe}.
\item The blowup formula holds automatically, and the contributions of the instanton and monopole branches acquire
  a physical interpretation in terms of the singularities of the $U$-plane.
\end{itemize}
On the other hand, the Coulomb branch approach requires additional input to fix some couplings and normalisations,
and some couplings require significant effort to compute. For instance, the couplings to the flavour background do not follow immediately from the SW geometry. We determine them using the blowup formula in the UV~\cite{Kuhn:2022blowup}, following earlier work~\cite{Moore:1997pc,Gottsche:2010ig,Furrer:2026byd,Furrer:2026aea}.
Moreover, the approach relies on several rank-one coincidences and the calculation does not easily generalise to higher rank. The evaluation of Coulomb branch integrals for higher-rank
theories is currently still out of reach, although new techniques for the explicit evaluation of the SW contributions have recently been established~\cite{Furrer:2026aea}. 

In contrast, higher rank calculations are more accessible in the UV description. In \cite{KPTtoAppear1}, the localisation computation is formulated as a
Jeffrey--Kirwan (JK) residue prescription, which extends to higher rank and gives the refined VW invariants of rank 3
on $\mathbb P^2$ (see e.g.~\cite{Manschot:2010nc,Manschot:2011dj,Alexandrov:2019rth}). This builds on the four-dimensional analysis of~\cite{BBST}, where the JK prescription is derived from
Klyachko's filtration data and used to study higher-rank Donaldson--Witten invariants of toric surfaces. The two
approaches are therefore complementary, and we compare our results with~\cite{Khlaif:2026rnb,KPTtoAppear1}
throughout.

The evaluation of the $U$-plane integral depends on whether the intersection form of $X$ is odd or even. For odd
lattices, \ie, $\mathbb P^2$ blown up at $b_2^-$ points, the theta series factorises at the period point $J=H$, and the
blowup formula reduces the computation to $\mathbb P^2$. For even lattices, such as
$\mathbb F_0=\mathbb P^1\times\mathbb P^1$, we obtain the invariants from the del Pezzo surface
${\rm dP}_2$, which is a blowup of both $\mathbb P^2$ and $\mathbb F_0$, by combining the blowup and wall-crossing
formulas. We therefore treat the two cases separately.

\subsection*{Summary of results}

We now briefly summarise the main results of this paper.
\begin{enumerate}
\item \emph{SW geometry.} We derive the \ws{} form~\eqref{eq:Mcurve} of the SW curve of the 5d $\mathcal N=1^*$ theory on
  $\mathbb R^4\times\mathbb S^1_\beta$ from the elliptic Ruijsenaars--Schneider integrable system. 
  We determine all relevant Coulomb branch functions in closed form in terms of modular and elliptic functions. 
  
\item \emph{Flavour couplings.} The background for $\mathrm U(1)^{(\rm A)}$ couples to the low-energy dynamical $\mathrm U(1)$
  through the second derivatives of the prepotential $\mathcal F$ with respect to the Coulomb branch parameter $a$ and
  the mass $m$. In particular, the mixed coupling $v=\partial_a\partial_m\mathcal F$ enters the theta series of the
  $U$-plane integral as an elliptic variable, multiplying the background flux. By comparing the blowup formula in
  the UV and in the IR, we determine these couplings in closed form. As a function of the effective coupling $\tau$,
  $v$ is fixed by the identity
  \begin{equation}
    \frac{\vartheta_2(2\tau,v)}{\vartheta_3(2\tau,v)}=\frac{\vartheta_2(2\tau_0,z)}{\vartheta_3(2\tau_0,z)}~,
  \end{equation}
  where $z=-\beta m/(2\pi i)$ is the adjoint mass in units of the circle, so that $y=e^{2\pi iz}$. In the
  four-dimensional limit $z\to0$, this becomes a  relation established for $\mathcal N=2^*$
  in~\cite{Manschot:2021qqe}.
\item \emph{Rational surfaces.} For $b_2^+=1$ and $K\cdot J<0$, only the semi-classical point $U=\infty$ contributes, and the
  $U$-plane integral reduces to a residue. For  $\mathbb P^2$ and its blowups, this gives the generating
  function~\eqref{eq:Znat odd} in closed form at $J=H$ (the hyperplane class). We evaluate it explicitly for $\mathbb P^2$, for $\mathbb F_1$ at
  $J\propto-K$, by combining the blowup and wall-crossing formulas, and for $\mathbb F_0$ at $J\propto-K$, via
  ${\rm dP}_2$. We find agreement with~\cite{Yoshioka1994,Yoshioka1995,Beaujard:2020sgs,Khlaif:2026rnb,KPTtoAppear1}. For $\mathbb P^2$, the $U$-plane integral
  provides the non-holomorphic completion of the refined generating function of Hurwitz class numbers~\cite{Klyachko1991,Yoshioka1994,Bringmann:2010sd,Khlaif:2026rnb,KPTtoAppear1}.
\item  \emph{Rational and integer invariants.} When strictly semistable sheaves are present, e.g. for $c_1=0$, the $U$-plane integral computes the rational invariants $\bar\Omega^J$ (see e.g.~\cite{Manschot:2010qz,Manschot:2011dj,Joyce2011,Beaujard:2020sgs}). These include a constant term $-1/(2(w+w^{-1}))$, which in the localisation formula is due to the strictly semistable sheaf $\mathcal O\oplus\mathcal O$. We obtain the integer invariants $\Omega^J$ from the multicover formula; otherwise $\bar\Omega^J=\Omega^J$.
\item \emph{Wilson loops.} The Coulomb branch parameter is the vev of the fundamental Wilson loop around $\mathbb S^1_\beta$, $U=c\,\langle W\rangle$, where we fix the overall constant $c$ in~\eqref{eq:cW}. Odd powers of $W$ vanish by the $\mathbb Z_2$ centre symmetry, and even powers reduce again to a residue at $U=\infty$, see~\eqref{eq:W2n P2}. 
\item \emph{K3 surfaces.} For $b_2^+=3$, the $U$-plane integral vanishes, and only the six strong-coupling singularities contribute according to a refined formula, which we determine. The result is most naturally expressed as a Hecke-type sum of \ws{} $\wp$-functions over the half-periods of the torus with complex structure $\tn$: 
\begin{equation}\label{K3 final main}
  Z_0^{\rm K3}=\pi^2\eta(\tau_0)^{12}\,\frac{(w-w^{-1})^2}{\vartheta_1(\tau_0,z)^4}
  \sum_{\omega\in E_{\tau_0}[2]\setminus\{0\}}\frac{d_\omega\,\eta(\tau_\omega)^{-24}}{\wp(\omega)-\wp(z)}~.
\end{equation}
This agrees with a formula for the refined VW invariants of K3, as conjectured by
  Göttsche and Kool~\cite{Gottsche:2017vxs} and proven by Thomas~\cite{Thomas:2018lvl}. 
For $y=1$, we recover the original formula of Vafa and Witten~\cite{Vafa:1994tf}.
\end{enumerate}

\subsection*{Outline}

This paper is organised as follows. In Section~\ref{sec:twistof5d}, we review the 5d $\mathcal N=1^*$ theory, its
global symmetries and the partial topological twist on $X\times\mathbb S^1_\beta$, and relate its partition function to
the refined VW invariants. In Section~\ref{sec:u-plane}, we derive the SW geometry, set up the $U$-plane integral, and
determine the flavour couplings from the blowup formula. 
In Section~\ref{sec:rational}, we evaluate the $U$-plane integral for rational surfaces, in particular $\mathbb P^2$,  $\mathbb F_1$ and $\mathbb F_0$, and compute correlation functions of Wilson loops. In Section~\ref{sec:K3}, we calculate partition functions for K3
surfaces, where only the strong-coupling singularities contribute. Appendix~\ref{app:modularForms} collects the relevant modular and
elliptic functions, and Appendix~\ref{app:nstar} discusses the 4d limit to the $\mathcal N=2^*$ theory.

\section{Partial twist of 5d \texorpdfstring{$\CN=1^*$}{N=1*} theory}\label{sec:twistof5d}
In this section, we review some aspects of 5d $\mathcal{N}=1^*$ $\SO(3)$ SYM theory in the UV. We consider the 5d geometry to be $X\times\mathbb{S}^1_\beta$ with $X$ being smooth and simply-connected, and perform a partial topological twist along $X$. Finally, we discuss how the partition function of the theory computes refined Vafa--Witten invariants for $X$.

\subsection{Fields and global symmetries}
\sss{Fields.}
Consider 5d $\mathcal{N}=1$ $\SO(3)$ theory on $\BR^4\times \mathbb{S}^1_\beta$. This is a 4d $\mathcal{N}=2$ KK theory. We have a gauge vector multiplet
\begin{equation}\label{VG}
    \mathcal{V}^{(\rm G)} \,:=\, (A_\mu~,\, \phi~,\,\lambda_A~,\,D_{AB})~,    
\end{equation}
with $A_\mu$ being a connection 1-form of the $\SO(3)$ principal gauge bundle $P\rightarrow \mathbb{R}^4$, and $\phi$ is a complex scalar field. Denoting the real scalar field in the 5d $\mathcal{N}=1$ vector multiplet by $\sigma$, the complex field $\phi$ can be written as $\phi = \sigma+iA_\tau$, where $A_\tau$ is the component of the 5d gauge field along $\mathbb{S}^1_\beta$. For $A,B=1,2$, $\lambda_A$ are Majorana spinors and $D_{AB}$ are auxiliary complex fields. All the fields inside $\mathcal{V}^{(\rm G)}$ live in the adjoint representation of the gauge group.

Let us add a massive adjoint hypermultiplet $\mathcal{H}$ to our 4d KK theory. This has the following field content:
\begin{equation}\label{adjH}
    \mathcal{H} \,\coloneqq\, (q~,\,\widetilde{q}~,\,\psi_\alpha~,\,\widetilde\psi_\alpha~,\, f~,\,\widetilde f)~,
\end{equation}
 where $q$ and $\widetilde{q}$ are complex scalar fields, $\psi_\alpha$ and $\widetilde{\psi}_\alpha$ are Weyl spinors, and $f$ and $\widetilde f$ are complex auxiliary fields. Giving this hypermultiplet a complex mass $m$, the 4d $\mathcal{N}=2^*$ KK theory has the following superpotential:
\begin{equation}\label{W}
    W\,:=\,\tr\left(\widetilde{Q}\left[\partial_\tau\,Q\,+\,\,[\Phi,Q]\,+\,m\,Q\right]\right)~, 
\end{equation}
where $Q \coloneqq (q,\psi, f)$ and $\widetilde{Q} \coloneqq (\widetilde{q},\widetilde{\psi},\widetilde{f})$ are the 4d $\mathcal{N}=1$ chiral multiplets in $\mathcal{H}$, and $\Phi \coloneqq (\phi, \cdots)$ is the adjoint 4d $\mathcal{N}=1$ chiral multiplet part of the gauge vector multiplet~\eqref{VG}. The derivative in the first term is w.r.t. the $\mathbb{S}^1_\beta$ direction where $\tau\sim\tau+\beta$.

\subsubsection*{Flavour symmetries}
Let us now give a brief review of the flavour symmetries that the 4d $\mathcal{N}=2^*$ KK theory exhibits.

\sss{The KK symmetry.}
The first symmetry is the $\U(1)^{(\rm K)}$ KK symmetry, which is generated by translations along the circle. Its conserved charges are the momenta along the $\mathbb{S}^1_\beta$ fibres. We couple it to a background vector multiplet 
\begin{equation}\label{VK}
\mathcal{V}^{(\rm K)}\,\coloneqq\,(A_\mu^{(\rm K)}~,\,a^{(\rm K)}~,\,\lambda_A^{(\rm K)}~,\,D_{AB}^{(\rm K)})~. 
\end{equation}
The vev of the scalar field is fixed to be $\langle a^{(\rm K)}\rangle = \frac{2\pi i}{\beta}$.
Unlike the other background multiplets in the theory, $\mathcal{V}^{(\rm K)}$ is part of the 5d geometry (see also~\cite{Closset:2022vjj}). The gauge field $A_\mu^{(\rm K)}$ is the KK photon, under which a mode with momentum $n$ along the fibre has charge $n$. Its flux $\bfk^{(\rm K)}=[F^{(\rm K)}/4\pi]\in {\rm H}^2(X,\mathbb Z)$ is the first Chern class of the circle bundle
\bea
\mathbb S^1_{\beta}\,\longrightarrow\, X_5\, \longrightarrow X~, 
\eea
with $c_1(X_5)=\bfk^{(\rm K)}$.  An interesting example is $X=\mathbb P^2$ with $\bfk^{(\rm K)}=pH$, which gives the lens spaces $X_5=\mathbb S^5/\mathbb Z_p$. In particular, $p=1$ corresponds to the Hopf fibration $\mathbb S^1\to \mathbb S^5\to \mathbb P^2$ of $\mathbb S^5$. These examples are studied elsewhere~\cite{Closset:2022vjj,CFK:future}, and in this paper we focus on $\bfk^{(\rm K)}=0$ which gives the product geometry $X_5=X\times \ci$.

\sss{The instanton (topological) symmetry.}
This theory has a topological $\U(1)^{(\rm I)}$ symmetry whose conserved 4-form current is given by~\cite{Seiberg:1996bd}: 
\begin{equation}
    j^{(\rm I)}\,:=\,\frac{1}{8\pi^2}\,\tr\left(F\,\wedge\,F\right)~,
\end{equation}
where $F$ is the curvature of the $\SO(3)$ gauge bundle $P$. The conserved charge is the instanton number. Associated with it, one can turn on a background vector multiplet $\mathcal{V}^{(\rm I)}$ with the following components:
\begin{equation}\label{VT}
\mathcal{V}^{(\rm I)}\,:=\,(A_\mu^{(\rm I)}~,\,a^{(\rm I)}~,\,\lambda_A^{(\rm I)}~,\,D_{AB}^{(\rm I)})~, 
\end{equation}
where $A_\mu^{(\rm I)}$ is a connection of the $\U(1)^{(\rm I)}$-bundle $L^{(\rm I)}\rightarrow \BR^4$.
As was discussed in~\cite[Section 2]{Kim:2025fpz}, the complex scalar field $a^{(\rm I)}$ gives the 5d gauge coupling $g_{\rm 5d}$ and the $\theta$-angle of the 4d KK theory:
\begin{equation}
    \langle a^{(\rm I)}\rangle\,=\,\frac{2\pi i}{\beta}\,\uv\,\equiv\,-\,\frac{8\pi^2}{g_{\rm 5d}^2}\,+\,\frac{i}{\beta}\,\theta~.
\end{equation}
In terms of this, the instanton counting parameter $\sfq\equiv e^{\beta a^{(\rm I)}}$.\footnote{In~\cite{Kim:2025fpz}, $\beta$ is denoted by $R$, and $\mathsf q$ is denoted by $\CR^4$.} 

\sss{The adjoint symmetry.}
Additionally, we have a $\U(1)^{(\rm A)}$ symmetry that rotates the massive adjoint hypermultiplet~\eqref{adjH}. One can turn on a background vector multiplet for it with the following field contents:
\begin{equation}\label{VA}
\mathcal{V}^{(\rm A)}\,:=\,(A_\mu^{(\rm A)}~,\,a^{(\rm A)}~,\,\lambda_A^{(\rm A)}~,\,D_{AB}^{(\rm A)})~, 
\end{equation}
where $A_\mu^{(\rm A)}$ is a connection 1-form of the principal $\U(1)^{(\rm A)}$-bundle, and the complex scalar $a^{(\rm A)}$ is given a fixed VEV $\langle a^{(\rm A)}\rangle = m$ which is the complex mass of $\mathcal{H}$ as introduced in~\eqref{W}. Under this symmetry, the two chiral multiplets of $\mathcal{H}$ transform as follows:
\begin{equation}
    Q\,\longmapsto\,e^{i\alpha}\,Q~, \qquad \widetilde{Q}\,\longmapsto\,e^{-i\alpha}\,\widetilde{Q}~.
\end{equation}
This is the most important symmetry to our work, and the novelty compared to previous literature. 

\subsection{Partial topological twist}\label{sec:twist}

In our discussion so far, we have considered the 5d geometry to be $\mathbb{R}^4\times \mathbb{S}^1_\beta$. We put the theory now on $X\times \Sbeta$, with $X$ a smooth, oriented, closed (compact without boundary), connected and simply-connected four-manifold with odd $b_2^+$. Such four-manifolds admit a $\spinc$ structure and an almost complex structure (ACS). Basic topological data of $X$ are its Betti numbers $b_i\equiv b_i(X)$, Euler number $\chi\equiv\chi(X)$ and signature $\sigma\equiv \sigma(X)$.\footnote{In this article, we are using $\sigma$ to stand for both the real adjoint scalar field in the 5d $\mathcal{N}=1$ gauge vector multiplet and the signature of the four-manifold $X$. The notation should be clear from context.} 
To facilitate the comparison with the mathematical literature, we sometimes characterise a four-manifold by $(\chih,c_1^2)$, 
\bea\label{chih and c1}
\chih&\,=\,\frac14(\chi\,+\,\sigma)~, \\
c_1^2&\,=\,2\chi\,+\,3\sigma~,
\eea
with $\chih$ the holomorphic Euler characteristic and $c_1\equiv c_1(T_X)$ the first Chern class of the tangent bundle $T_X$, rather than $(\chi,\sigma)$, for which we use the inverse relations $\chi=-c_1^2+12\chih$ and $\sigma=c_1^2-8\chih$.

Since $X$ is almost complex, the cotangent bundle $T_X^*$ is a complex rank 2 vector bundle. The canonical bundle $K_X:=\det(T_X^*)$ has a well-defined first Chern class, which is the canonical class $K\coloneqq c_1(K_X)=c_1(T_X^*)=-c_1$, and, from~\eqref{chih and c1}, it satisfies $K^2=2\chi+3\sigma$.

\medskip 
\noindent
\textbf{The intersection form and the period point.}
The intersection form on ${\rm H}^2(X,\mathbb Z)$ is given by:
\begin{equation}
    B\,:\,{\rm H}^2(X,\BZ)\,\times\,{\rm H}^2(X,\BZ)\,\longrightarrow \,\BZ~,
\end{equation}
which, for $\boldsymbol{\alpha},\boldsymbol{\beta}\in {\rm H}^2(X,\BZ)$, is given explicitly as follows:
\begin{equation}\label{B(alpha,beta)}
    B(\boldsymbol{\alpha},\boldsymbol{\beta})\,:=\,\int_X \boldsymbol{\alpha}\,\wedge\,\boldsymbol{\beta}\,\in\BZ~.
\end{equation}
Denote by $L$ the embedding of ${\rm H}^2(X,\mathbb Z)$ in ${\rm H}^2(X,\mathbb Z)\otimes \mathbb R$ (mod torsion), $B$ can be extended to ${\rm H}^2(X,\BR)$ such that, when restricted to $L$, it reduces to~\eqref{B(alpha,beta)}.

Define $b_2^+\equiv\dim {\rm H}^{2,+}(X,\BR)$, where ${\rm H}^{2,+}(X,\BR)$ is the subspace of the self-dual 2-forms on $X$. In this work, we mostly focus on the case $b_2^+=1$, although we comment on K3 surfaces (for which $b_2^+=3$) in Section~\ref{sec:K3}. 
Let $J$ be a generator of ${\rm H}^{2,+}(X,\BR)$, which we refer to as the period point. It satisfies the following properties: 
\begin{equation}
    J \,=\, \star\, J~, \qquad dJ \,=\,0~, \qquad J^2 \,\equiv\, B(J,J) \,=\, \int_X J\,\wedge\, J \,=\, 1~.
\end{equation}
Using this, one can decompose any 2-form $\boldsymbol{\alpha}\in {\rm H}^2(X,\BR)$ as follows:
\begin{equation}\label{alpha+alpha-}
    \boldsymbol{\alpha}\,=\,\boldsymbol\alpha_+\,+\,\boldsymbol\alpha_-~, \qquad \boldsymbol\alpha_\pm\in {\rm H}^{2,\pm}(X,\BR)~,
\end{equation}
where
\begin{equation}
    \boldsymbol\alpha_+\,:=\,B(\boldsymbol\alpha,J)\,J~.
\end{equation}

\subsubsection*{Performing the twist}
We apply the topological Donaldson twist along $X$ (see~\cite{Manschot:2021qqe,Aspman:2023ate,Kim:2025fpz,Moore:2024vsd} for detailed discussions). As a result, we end up with a scalar supercharge $\mathcal{Q}$ that squares to a bosonic symmetry:
\begin{equation}
    \mathcal{Q}^2\,=\,{\rm ad}\,\phi\,+\,\frac{2\pi i }{\beta}\,j^{(\rm K)}\,+\,m\,j^{(\rm A)}~,
\end{equation}
where $j^{(\rm K)}$ and $j^{(\rm A)}$ are the generators of $\U(1)^{(\rm K)}$ and $\U(1)^{(\rm A)}$ symmetries, respectively.

In this case, the vector multiplets~\eqref{VG},~\eqref{VK},~\eqref{VT}, and~\eqref{VA} become:
\begin{equation}\label{twisVecMult}
    \begin{split}
        &\mathcal{V}^{(\rm G)}_{\rm twisted}\,\coloneqq\,(\eta~,\, \psi~,\,\chi_+~,\, \phi~,\, D~,\,F)~,\\
        &\mathcal{V}^{(\rm I)}_{\rm twisted}\,\coloneqq\,(\eta^{(\rm I)}~,\,\psi^{(\rm I)}~,\, \chi_+^{(\rm I)}~,\, a^{(\rm I)}~,\, D^{(\rm I)}~,\,F^{(\rm I)})~,\\
        &\mathcal{V}^{(\rm K)}_{\rm twisted}\,\coloneqq\,(\eta^{(\rm K)}~,\,\psi^{(\rm K)}~,\, \chi_+^{(\rm K)}~,\, a^{(\rm K)}~,\, D^{(\rm K)}~,\,F^{(\rm K)})~,\\
        &\mathcal{V}^{(\rm A)}_{\rm twisted}\,\coloneqq\,(\eta^{(\rm A)}~,\,\psi^{(\rm A)}~,\, \chi_+^{(\rm A)}~,\, a^{(\rm A)}~,\, D^{(\rm A)}~,\,F^{(\rm A)})~.
    \end{split}    
\end{equation}
Here, $\eta^{(\bullet)}$ is a scalar field, $\psi^{(\bullet)}$ is a 1-form, $\chi_+^{(\bullet)}$ is a self-dual 2-form, $a^{(\bullet)}$ is a complex scalar as in the untwisted multiplet, $D^{(\bullet)}$ is an auxiliary self-dual 2-form, and $F^{(\bullet)}$ is the curvature of the corresponding principal bundle on $X$. For the gauge vector multiplet, the fields live in the adjoint representation of the gauge group. Associated with each one of the $\U(1)$ flavour symmetries, one can turn on a background flux. We normalise all field
strengths in the same way, so that the fluxes are:
\begin{equation}\label{fluxes} 
\boldsymbol{k}^{(I)}\,\equiv\,\left[\frac{F^{( I)}}{4\pi}\right]~,
\end{equation}
for $I \in\{\rm I, A, K\}$. The instanton and KK modes have integer weights, so $\bm k^{(\rm I)},\bm k^{(\rm K)}\in L$.
The hypermultiplet has weight $m$ under $\U(1)^{(\rm A)}$ and is a spinor, so $\bm k^{(\rm A)}$ lies in the coset~\eqref{eq:twistcondition} derived below.

Let us now choose a Spin$^c$ structure $\mathfrak{s}$ on our Riemannian four-manifold $X$. We denote by $W^{\pm}_{\mathfrak{s}}$ the corresponding spin bundles on $X$. Moreover, let us take $L_{\mathfrak{s}} := \det(W_{\mathfrak{s}}^+)$ whose first Chern class is given by the second Stiefel--Whitney class of $X$:
\begin{equation}
    c_1(L_{\mathfrak{s}})\,=\,w_2(X)\mod 2~.
\end{equation}
For the case where we take $\mathfrak{s}$ to be the canonical Spin$^c$ structure on $X$, we have the following identifications for these vector bundles:
\begin{equation}
    W^+_{\rm can}\,=\,\Omega^{0,0}_X\,\oplus\,\Omega^{0,2}_X~, \qquad W^-_{\rm can}\,=\,\Omega^{0,1}_X~,\qquad L_{\rm can}\,=\,K_X^{-1}~.
\end{equation}

Upon twisting, the components of the massive adjoint hypermultiplet $\mathcal{H}$~\eqref{adjH} become:
\begin{equation}
    \mathcal{H}_{\rm twisted}\,=\,(M~,\,\rho~,\,\nu~,\,H)\,\oplus\,(\overline{M}~,\,\overline{\rho}~,\,\overline{\nu}~,\,\overline{H})~,
\end{equation}
where:
\begin{equation}
    \begin{split}
        M~,\,\rho\,\in\,\Gamma(W^+_{\mathfrak{s}}\,\otimes\,{\rm ad}P_{\mathbb C})~,\qquad \nu~,\,H\,\in\,\Gamma(W^-_{\mathfrak{s}}\,\otimes\,{\rm ad}P_{\BC})~,
    \end{split}
\end{equation}
where $M$ and $H$ are bosonic fields and $\rho$ and $\nu$ are fermionic. Here, $P_\BC$ is the complexification of the gauge $\SO(3)$-bundle $P\rightarrow X$, and ${\rm ad}P_\BC$ is the associated vector bundle for the adjoint representation of the gauge group. A similar discussion applies for the conjugate multiplet fields.

\sss{Consistency of the twist.}
\begin{enumerate}
\item[(a)] \emph{Hypermultiplet.}
On a non-spin $X$, the spinor bundles $W^\pm$ do not exist, and the twisted hypermultiplet fields are only defined as sections of the $\mathrm{Spin}^c$ bundles $W^\pm_{\mathfrak s}\otimes{\rm ad}P_{\mathbb C}$. The twist identifies the determinant line bundle $L_{\mathfrak s}$ with the $\U(1)^{(\rm A)}$ background~\cite[Subsection~3.4]{Manschot:2021qqe}, so that, by~\eqref{fluxes},
\begin{equation}\label{km=1/2c1(s)}
  \bm k_m:=\bm k^{(\mathrm A)}=\tfrac12\,c_1(\mathfrak s)~,\qquad
  c_1(\mathfrak s):=c_1(L_{\mathfrak s})~.
\end{equation}
A $\mathrm{Spin}^c$ structure with this determinant exists if and only if $c_1(\mathfrak s)\equiv w_2(X)$ mod 2. Since $K$ is characteristic, this gives the condition
\begin{equation}\label{eq:twistcondition}
  \bm k_m\in\tfrac12K+L~.
\end{equation}
The vector multiplets become forms on $X$, so they impose no condition. The hypermultiplet is in the adjoint representation, which is neutral under the centre of $\SU(2)$, so it does not constrain the 't Hooft flux $w_2(P)\equiv2\bm\mu$. We label the different choices of $\bfk_m$ by
\begin{equation}\label{ell}
  \ell=\tfrac12\bm k_m^2-\tfrac18K^2~,
\end{equation}
which is an integer by the Wu formula.\footnote{The Wu formula states that $w_2(X)$ is a characteristic vector: $\bm x^2\equiv B(\bm x,w_2(X))$ mod 2 for all $\bm x\in L$. Both $c_1(\mathfrak s)$ and $K$ reduce to $w_2(X)$ mod 2.} For the canonical $\mathrm{Spin}^c$ structure, $c_1(\mathfrak s)=-K$, we have $\ell=0$.

There are two further constraints, which involve the instanton sector. By~\eqref{eq:rootidentity}, each hypermultiplet zero mode carries $\U(1)^{(\rm A)}$ charge one in units of $L_{\mathfrak s}^{1/2}$, and by~\eqref{dk} the grading $y^{-d/2}=y^{-2k}y^{\frac32\chi_{\rm h}}$ assigns an instanton of charge $k$ the $\U(1)^{(\rm A)}$ charge $-2k$, \ie,  charge $-k$ with respect to $L_{\mathfrak s}$. For $\SO(3)$ bundles, $k\in-\bm\mu^2+\mathbb Z$ is fractional, and the coupling of instantons to the backgrounds requires care~\cite{Kim:2025fpz}.
\item[(b)] \emph{Instanton sector.} For pure 5d $\SU(2)$ SYM, the quantum mechanics on the instanton moduli space is anomalous unless~\cite[Equation~(1.2)]{Kim:2025fpz}
\begin{equation}\label{eq:KMMTZ}
  B\big(w_2(P),c_1(L^{(\rm I)})+w_2(X)\big)\equiv0\mod 2~.
\end{equation}
Here $L^{(\rm I)}$ is the line bundle of unit instanton charge, with $c_1(L^{(\rm I)})=\bm k^{(\rm I)}$ in the normalisation~\eqref{fluxes}. In the $\CN=1^*$ theory, instantons couple to $L^{(\rm I)}\otimes L_{\mathfrak s}^{-1}$, by their $\U(1)^{(\rm A)}$ charge. Replacing $c_1(L^{(\rm I)})$ in~\eqref{eq:KMMTZ} by $\bm k^{(\rm I)}-2\bm k_m$, and using~\eqref{eq:twistcondition}, the condition becomes
\begin{equation}\label{eq:instantoncondition}
  B\big(2\bm\mu,\bm k^{(\rm I)}\big)\equiv0\mod 2~.
\end{equation}
In particular, it holds for $\bm k^{(\rm I)}=0$, for every $\bm\mu$. The $\mathrm{Spin}^c$ twist of the hypermultiplet supplies the class $w_2(X)$ that pure SYM needs from the instanton background.
\item[(c)] \emph{$\U(1)^{(\rm A)}$ holonomy.} The shift $z\to z+1$ is a large gauge transformation of the $\U(1)^{(\rm A)}$ background around $\mathbb S^1_\beta$. Since $2k\equiv2\bm\mu^2$ mod 1, it multiplies the index by $(-1)^d=(-1)^{\chi_{\rm h}+B(2\bm\mu,K)}$. This is a mixed anomaly, fixed by a choice of counterterm, \ie,  of the branch of $y^{1/2}$. It is not an obstruction to the twist. It is the counterpart of the root-of-unity ambiguity of the instanton coupling for $\mathrm{PSU}(2)$ bundles in~\cite[Section~2.1]{Kim:2025fpz}.
\end{enumerate}
The KK flux $\bm k^{(\rm K)}$ gives no further condition, since the KK momenta are integers and the fermions are periodic around $\mathbb S^1_\beta$. The parameters $\beta$, $\tau_0$ and $m$ are not constrained. Throughout this paper we set $\bm k^{(\rm I)}=\bm k^{(\rm K)}=0$, so that~\eqref{eq:instantoncondition} is automatic, and~\eqref{eq:twistcondition} is the only condition.

\sss{Limits.}
The conditions (a)--(c) reproduce those of the theories that arise as limits of the 5d $\CN=1^*$ theory.
\begin{itemize}
\item \emph{4d $\CN=2^*$} ($\beta\to0$). The $\U(1)^{(\rm I)}$ and $\U(1)^{(\rm K)}$ backgrounds and the holonomy $z$ decouple, and only~\eqref{eq:twistcondition} remains. This is the twist $\bm k_m=\frac12c_1(\mathfrak s)$ of~\cite[Subsection~3.4]{Manschot:2021qqe}. The remnant of (c) is the phase $e^{-2\pi i\bm\mu^2}$ under $\tau_0\to\tau_0+1$, which relates the $\SO(3)_s$ theories, see the paragraph on global forms in Subsection~\ref{sec:refinedVW}.
\item \emph{Pure 5d $\SU(2)$ SYM} ($m\to\infty$). The decoupled theory sees the instanton background $L^{(\rm I)}_{\rm pure}=L^{(\rm I)}\otimes L_{\mathfrak s}^{-1}$, and (b) becomes~\eqref{eq:KMMTZ}. For $\bm k^{(\rm I)}=0$, $c_1(L^{(\rm I)}_{\rm pure})\equiv w_2(X)$, which is the anomaly-free choice of~\cite{Kim:2025fpz}. The $\CN=1^*$ theory therefore flows to the consistent pure theory in every flux sector.
\item \emph{$U$-plane of 5d $\CN=1^*$.} Condition (a)  ensures single-valuedness of the integrand in every flux sector. Condition (b) is reflected in the absence of a sign under $U\mapsto-U$. In pure SYM, this sign is $(-1)^{B(2\bm\mu,w_2(X))}$~\cite{Kim:2025fpz}.
\end{itemize}

\sss{Relation to the Vafa--Witten twist.}
The twist above is the Donaldson--Witten twist of the theory with an adjoint hypermultiplet, which exists on any $X$ once $\bm k_m$ satisfies~\eqref{eq:twistcondition}. It is a distinct topological twist from the Vafa--Witten twist of $\CN=4$ SYM~\cite{Vafa:1994tf}. As discussed in~\cite{Manschot:2021qqe,Khlaif:2026rnb}, the two agree for $X$ K\"ahler and the canonical $\mathrm{Spin}^c$ structure, $c_1(\mathfrak s)=-K$, \ie,  $\bm k_m=-\frac12K$ and $\ell=0$. This is due to the following facts discussed in detail in~\cite{Manschot:2021qqe}, which we just recall for convenience. For $X$ Kähler, the bosons that the Vafa--Witten twist adds to the $\CN=2$ vector multiplet are a scalar and a self-dual two-form, which combine into the section $M$. As shown in~\cite{Manschot:2021qqe}, this reproduces the Vafa--Witten twist. Similarly, the adjoint non-Abelian monopole equations in~\eqref{QfixedLocus} become the VW equations, and the integrals over the moduli space (see below) then give VW invariants. 

For non-canonical $\mathrm{Spin}^c$ structures ($\ell\neq0$) or non-K\"ahler $X$, the Donaldson--Witten twist still defines invariants, but they are not Vafa--Witten invariants. For instance, on the instanton branch, the hypermultiplet then gives the K-theoretic Euler class of $\mathcal E_{\mathfrak s}$, of rank $d-3\ell$, instead of the $\chi_{-y}$-genus. In this paper we always take the canonical $\mathrm{Spin}^c$ structure, such that $\ell=0$. All surfaces we consider are K\"ahler (rational surfaces and K3).

\subsection{Moduli spaces}
\label{sec:moduli spaces} 
Following the discussion in~\cite{Manschot:2021qqe,Kim:2025fpz,Khlaif:2026rnb}, the $\mathcal Q$-fixed-point equations are\footnote{For the conventions of the Pauli matrices, we follow
\cite[Equations~(3.27)--(3.29)]{Manschot:2021qqe}.}
\begin{subequations}\label{QfixedLocus}
\begin{align}
  F^+_{\mu\nu}+\tfrac12(\bar\sigma_{\mu\nu})^{\dot\alpha\dot\beta}
    \big[\overline M_{(\dot\alpha},M_{\dot\beta)}\big]&=0~,\label{eq:QF}\\
  \slashed DM&=0~,\label{eq:QD}\\
  F_{\tau\mu}=0~,\qquad D_\mu\sigma&=0~,\label{eq:Qloop}\\
  D_\tau\sigma&=0~,\label{eq:Qtau}\\
  (D_\tau-\mathrm{ad}\,\sigma-m)\,M&=0~.\label{eq:QT}
\end{align}
\end{subequations}
Here $\sigma$ is the real scalar of the five-dimensional vector multiplet,
$F^+$ is the self-dual part of the curvature of $A$ along $X$ at fixed $\tau$,
and $\overline M$ is the complex conjugate of $M$. The $\mathrm{Spin}^c$ Dirac
operator
\begin{equation}
  \slashed D:\Gamma(W^+_{\mathfrak s}\otimes\mathrm{ad}P_{\mathbb C})\longrightarrow
  \Gamma(W^-_{\mathfrak s}\otimes\mathrm{ad}P_{\mathbb C})
\end{equation}
contains the Levi-Civita connection of $X$, the gauge field $A_\mu$, and the
connection on $L_{\mathfrak s}$, which the twist identifies with the $\U(1)^{(\mathrm A)}$ background, see~\eqref{km=1/2c1(s)}.

The first two equations are the adjoint non-Abelian monopole equations~\cite{Labastida:1995zj,Manschot:2021qqe}. The remaining three are the conditions $\bar{\mathcal Q}\psi=\bar{\mathcal Q}\eta=0$ of the twisted five-dimensional vector multiplet~\cite[Equation~(3.10)]{Kim:2025fpz}, together with $\mathcal Q^2$-invariance of $M$. The last condition is the five-dimensional uplift of $(\phi+m)q=0$~\cite[Equation~(2.7)]{Manschot:2021qqe}. To our knowledge, the full system has not appeared in this form, although the two branches of its solutions discussed below were anticipated in~\cite[Subsection~10.2]{Kim:2025fpz}. For K\"ahler $X$ and the canonical $\mathrm{Spin}^c$ structure, it cuts out the same fixed locus as the Haydys--Vafa--Witten equations used in~\cite[Equation~(3.4)]{Khlaif:2026rnb}. See~\cite[Subsection~3.5]{Manschot:2021qqe} for the corresponding four-dimensional statement.\footnote{See also~\cite{Er:2023szy}.}

The equations have a simple interpretation if we view the theory as quantum
mechanics with time $\tau$. Equations~\eqref{eq:QF}--\eqref{eq:QD} hold at each
$\tau$. Since $F_{\tau\mu}=\partial_\tau A_\mu-D_\mu A_\tau$, Equation~\eqref{eq:Qloop} states that $\partial_\tau A_\mu$ is an infinitesimal gauge transformation, so the gauge equivalence class of $A$ along $X$ does not depend on $\tau$. Together with~\eqref{eq:Qtau}, it also states that $\sigma$ is covariantly constant on $X\times \mathbb{S}^1_\beta$, \ie, that $\sigma$ generates a gauge symmetry
of $A$. Finally,~\eqref{eq:QT} states that $M$ is $\mathcal Q^2$-invariant. On a KK mode $e^{-2\pi in\tau/\beta}$ of Cartan weight $\alpha$, it
reads
\begin{equation}\label{eq:QTmodes}
  \Big(\alpha(a)+m+\frac{2\pi in}{\beta}\Big)M_{n,\alpha}=0~,\qquad
  a=\sigma+iA_\tau~.
\end{equation}
We assume $y=e^{-\beta m}\neq1$, \ie,  $m\notin\frac{2\pi i}{\beta}\mathbb Z$.

The moduli space of solutions to these equations consists of the following components:
\begin{itemize}
    \item \emph{The instanton branch.} Let $A$ be irreducible. Then~\eqref{eq:Qloop}--\eqref{eq:Qtau} force $\sigma=0$ and a trivial holonomy
  around $\mathbb S^1_\beta$, so $A$ is the pullback of a connection on $X$.
  By~\eqref{eq:QTmodes}, $M=0$, and~\eqref{eq:QF} reduces to the ASD equations
  $F^+=0$. Their solutions modulo gauge transformations decompose according to
  the instanton number,
  \begin{equation}\label{eq:Mmu}
    \mathcal M^J_{\bm\mu}=\bigsqcup_{k}\mathcal M^J_{\bm\mu,k}~,
  \end{equation}
  with
  \begin{equation}\label{eq:Mk}
    \mathcal M^J_{\bm\mu,k}=\Big\{A:\ F_A^+=0~,\ -\tfrac14\,p_1(\mathrm{ad}P)=k~,\
    w_2(P)\equiv2\bm\mu\ \mathrm{mod}\ 2\Big\}\Big/\mathcal G~,
  \end{equation}
  where $\mathcal G$ is the group of gauge transformations on $X$.
  $\mathcal M^J_{\bm\mu,k}$ depends on the metric through the self-dual
  projection~\eqref{alpha+alpha-}. The invariants defined below depend on it
  only through the period point $J$, and for $b_2^+=1$ only through its
  chamber. The expected complex dimension is
  \begin{equation}\label{dk}
    d\equiv\dim_{\mathbb C}\mathcal M^J_{\bm\mu,k}=4k-3\chi_{\rm h}~.
  \end{equation}

  For $X$ K\"ahler with K\"ahler class proportional to $J$, the
  Donaldson--Uhlenbeck--Yau theorem identifies $\mathcal M^J_{\bm\mu,k}$ with
  the moduli space of $J$-slope-stable rank-2 bundles $E$. Here, $c_1(E)=2\bm\mu$ is an integral
  lift of $w_2(P)$, and $k=c_2(E)-\frac14c_1(E)^2$. There exists an algebraic compactification to the Gieseker moduli space $\mathcal M^J_X(2,c_1,c_2)$ of
  $J$-semistable sheaves, see~\cite{Khlaif:2026rnb} and references therein. 

  The fermion zero modes of the vector multiplet span the tangent bundle
  $T_{\mathcal M}$. Those of the hypermultiplet span
  $\mathrm{coker}\,\slashed D$ and form a vector bundle
  $\mathcal E_{\mathfrak s}\to\mathcal M^J_{\bm\mu,k}$. By the index theorem,
  using $c_1(\mathfrak s)^2-\sigma(X)=8(\chi_{\rm h}+\ell)$,
  \begin{equation}\label{eq:Es}
    \mathrm{ind}\,\slashed D=3(\chi_{\rm h}+\ell)+p_1(\mathrm{ad}P)=-d+3\ell~,\qquad
    \mathrm{rk}\,\mathcal E_{\mathfrak s}=d-3\ell~,
  \end{equation}
  when $\ker\slashed D=0$. For $X$ K\"ahler and the canonical
  $\mathrm{Spin}^c$ structure, we have in particular $\ell=0$ and 
  \begin{equation}\label{eq:EsTM}
    \mathcal E_{\mathfrak s}\cong T_{\mathcal M^J_{\bm\mu,k}}~.
  \end{equation}
  The contribution of the instanton branch is an integral of characteristic
  classes of these bundles. The identification~\eqref{eq:EsTM} is what turns
  the Euler class of the four-dimensional theory into the
  $\chi_{-y}$ genus, see Section~\ref{sec:refinedVW}. At $y=1$, the argument
  above for $M=0$ no longer applies. The vanishing of $\ker\slashed D$ then
  shows that $M=0$ on the instanton branch whenever $K\cdot J<0$.
    
\item \emph{The monopole/reducible/Abelian branch:} when $M\neq 0$, the phase rotation $M\to e^{i\varphi}M$ can be undone by a gauge transformation. This forces the connection to be reducible, such that the gauge bundle splits into a sum of two line bundles $L\oplus L^{-1}$, and $M$ becomes a section of $W_{\mathfrak s}^+\otimes L$. The first two equations in~\eqref{QfixedLocus} reduce to the Abelian Seiberg--Witten equations. For the canonical $\spinc$ structure on a Kähler surface, it is the $\mathbb C^*$-fixed locus of Higgs pairs of Tanaka and Thomas~\cite{tanaka2017vafa}. The new feature in 5d is the last equation in~\eqref{QfixedLocus}, which fixes $\sigma$. 
The contribution from the monopole branch is then a sum of integrals over the Seiberg--Witten moduli space, which evaluate to the Seiberg--Witten invariants $\SW(c)$. This contribution has recently been discussed in detail for twisted 4d SQCD~\cite{FMM:future}.
\end{itemize}

On a general four-manifold, we denote the solutions of~\eqref{QfixedLocus} modulo gauge transformations, \ie\ the $\U(1)^{(\rm A)}$-fixed locus, by 
\begin{equation}\label{MQlocus}
\mathcal M^{\mathcal Q,J}_{\bm\mu,k}=\mathcal M^J_{\bm\mu,k}\sqcup\mathcal M^J_{{\rm mon},\bm\mu,k}~,
\end{equation}
where $\mathcal{M}^{J}_{\rm mon}$ is the contribution coming from the monopole branch. Since~\eqref{eq:QT} is $\mathcal Q^2$-invariance, $\mathcal M^{\mathcal Q,J}_{\bm\mu,k}$ is the fixed locus of $\U(1)^{(\mathrm A)}$ acting on the moduli space of solutions to~\eqref{eq:QF}--\eqref{eq:QD}, the moduli space of adjoint non-Abelian monopoles. For $X$ K\"ahler and the canonical $\mathrm{Spin}^c$ structure, it is the $\mathbb C^*$-fixed locus of the moduli space of Vafa--Witten Higgs pairs~\cite{tanaka2017vafa}, and we adopt their terminology of instanton and monopole branches. The moduli space of adjoint non-Abelian monopoles has complex virtual dimension $\dim G\,\big(c_1(\mathfrak s)^2-K^2\big)/8=3\ell$~\cite{Manschot:2021qqe}. This is independent of $k$, and vanishes for the canonical $\mathrm{Spin}^c$ structure, as for the symmetric obstruction theory of Vafa--Witten Higgs pairs~\cite{tanaka2017vafa}. The components of the fixed locus have their own dimensions, $d$ in~\eqref{dk} for the instanton branch.

\subsection{Partition functions and refined Vafa--Witten invariants}\label{sec:refinedVW}

Reducing the twisted theory on $X$ gives supersymmetric quantum mechanics on
$\mathbb{S}^1_\beta$, as in~\cite{Kim:2025fpz} for the pure theory. Its target space is the moduli space of solutions to~\eqref{eq:QF}--\eqref{eq:QD}, cf.~\cite[Equation~(10.1)]{Kim:2025fpz}. The partition
function on $X\times \mathbb S^1_\beta$ is the Witten index, graded by the
$\U(1)^{(\mathrm A)}$ charge $Q^{(\mathrm A)}$:
\begin{equation}\label{eq:index}
    Z^{J,{\rm nat}}_{\bm\mu}=\sum_k\sfq^k\,\mathrm{Tr}_{\mathcal H_k}\,(-1)^{\sf F}\,e^{-\beta H}\,y^{Q^{(\mathrm A)}}~,
  \qquad y=e^{2\pi iz}=e^{-\beta m}~.
\end{equation}
Here $\mathcal H_k$ is the Hilbert space in the sector of instanton number $k$,
$\mathsf{F}$ is the fermion number, normalised below~\eqref{eq:rootidentity},  and
$\sfq=e^{2\pi i\tau_0}$. Since $y$ is the fugacity of $\U(1)^{(\mathrm A)}$, the
index localises onto the $\mathcal Q$-fixed locus~\eqref{MQlocus}, and it
receives contributions from both branches.

On the instanton branch, the hypermultiplet zero modes carry
$\U(1)^{(\mathrm A)}$ charge one and form the bundle
$\mathcal E_{\mathfrak s}$ of~\eqref{eq:Es}. From now on we take the canonical
$\mathrm{Spin}^c$ structure, $\ell=0$,
so that $\mathcal E_{\mathfrak s}\cong T_{\mathcal M}$ by~\eqref{eq:EsTM}. For
each Chern root $x$ of $T_{\mathcal M}$, the vector multiplet contributes
$x/2\sinh\frac x2$ and the hypermultiplet contributes
$2\sinh\frac{x+\beta m}{2}$, in units where the roots are rescaled by $\beta$.
Their product,
\begin{equation}\label{eq:rootidentity}
  \frac{x}{2\sinh\frac x2}\,2\sinh\frac{x+\beta m}{2}
  =y^{-1/2}\,\frac{x\,(1-y\,e^{-x})}{1-e^{-x}}~,
\end{equation}
is the Hirzebruch--Riemann--Roch integrand of the $\chi_{-y}$
genus\footnote{That the Witten index of the quantum mechanics computes the
$\chi_y$ genus in the presence of a massive adjoint hypermultiplet was anticipated
long ago in~\cite{Hollowood:2003vt}.}. The hypermultiplet inserts the K-theoretic Euler
class $\mathrm{ch}(\lambda_{-y}T^*_{\mathcal M})$ of $T_{\mathcal M}$, with a
normalisation fixed by the symmetric regularisation of the KK
towers.\footnote{See also~\cite{Closset:2018bjz}.} For $\ell\neq0$ one obtains instead the K-theoretic Euler class of
$\mathcal E_{\mathfrak s}$, whose rank is $d-3\ell$ rather than $d$.
The overall sign of the index~\eqref{eq:index} is fixed by the fermion parity of the vacuum of the $d$ fermionic zero modes of the hypermultiplet. Their creation operators carry $Q^{(\mathrm A)}=1$, and the symmetric regularisation assigns the vacuum the charge $Q^{(\mathrm A)}=-\frac d2$. We take this vacuum to be bosonic. On the instanton branch, the states are then $(0,q)$-forms with values in $\wedge^pT^*_{\mathcal M}$, with
\begin{equation}\label{eq:Fconvention}
  (-1)^{\sf F}=(-1)^{p+q}~,\qquad Q^{(\mathrm A)}=p-\tfrac d2~.
\end{equation}
The index therefore reduces to $\sum_{p,q}(-1)^{p+q}y^{p-\frac d2}h^{p,q}(\mathcal M)=y^{-d/2}\chi_{-y}(\mathcal M)$, with the sign of~\eqref{eq:rootidentity}.

We define the refined Vafa--Witten invariants $\Omega^J(c_1,c_2;y)$ as the
coefficients of the index~\eqref{eq:index}. When
the monopole branch is empty, which is the case for $K\cdot J<0$, they are
given by the normalised $\chi_{-y}$ genus of the instanton branch,
\begin{equation}\label{chi-y}
\begin{split}
  \Omega^J(c_1,c_2;y)&=y^{-d/2}\chi_{-y}(\mathcal M^J_{\bm\mu,k})~,\\
  \chi_{-y}(\mathcal M)&:=\sum_{p=0}^d(-y)^p\chi(\mathcal M,\Omega^p_{\mathcal M})
  =\int_{[\mathcal M]}\prod_{i=1}^d\frac{x_i\,(1-y\,e^{-x_i})}{1-e^{-x_i}}~,
\end{split}
\end{equation}
with $d=4k-3\chi_{\rm h}$ the dimension~\eqref{dk} of the instanton branch.
When the monopole branch is not empty, as for K3 surfaces, $\Omega^J$ also contains its contributions~\cite{tanaka2017vafa,Thomas:2018lvl,Gottsche:2017vxs,Laarakker:2018cwb}. In terms of these invariants,
several generating functions are in common use:\footnote{The grading is a choice of local counterterms in the background fields.}
\begin{align}
  Z^{J,{\rm nat}}_{\bm\mu}(\sfq,y)&:=\sum_{c_2}\Omega^J(c_1,c_2;y)\,
    \sfq^{\,c_2-\frac14c_1^2}~,\label{ZmuJ=chiy}\\
  Z^{J,{\rm hol}}_{\bm\mu}(\sfq,y)&:=\sum_{c_2}\Omega^J(c_1,c_2;y)\,
    \sfq^{\,c_2-\frac14c_1^2-\frac{\chi}{12}}~,\label{eq:Zhol}\\
  Z^J_{\bm\mu}(\tau_0,\bar\tau_0,z)&:=Z^{J,{\rm hol}}_{\bm\mu}(\sfq,y)
    +\big(\text{terms depending on }\bar\tau_0\big)~.\label{eq:Zfull}
\end{align}
\begin{itemize}
\item $Z^{J,{\rm nat}}_{\bm\mu}$ is the generating function in the natural
  grading by the instanton number $k=c_2-\frac14c_1^2$. It is the Witten
  index~\eqref{eq:index}, and the form used in most of the
  literature~\cite{Gottsche:2017vxs,Thomas:2018lvl,Khlaif:2026rnb}.
\item $Z^{J,{\rm hol}}_{\bm\mu}=\sfq^{-\chi/12}Z^{J,{\rm nat}}_{\bm\mu}$ is the
  same generating function in the modular grading, as in~\cite{Vafa:1994tf,Beaujard:2020sgs}. For instance,
  $h_{2,c_1}(\tau_0,\frac z2)=Z^{J,{\rm hol}}_{\bm\mu}/(w-w^{-1})$ with
  $w=y^{1/2}$, up to a sign convention, where $h_{2,c_1}$ is the generating
  function of~\cite[Equation~(2.7)]{Beaujard:2020sgs}.
\item $Z^J_{\bm\mu}$ is the partition function computed by the path integral
  of the low-energy theory, \ie,  the $U$-plane integral $\Phi^J_{\bm\mu}$
  plus the contributions $Z_{\rm SW}$ of the singularities. It is the modular
  completion of $Z^{J,{\rm hol}}_{\bm\mu}$, which transforms covariantly
  under S-duality~\cite{Vafa:1994tf,Dabholkar:2020fde,Alexandrov:2019rth,Beaujard:2020sgs}. For $b_2^+>1$ there are no
  terms depending on $\bar\tau_0$, and $Z^J_{\bm\mu}=Z^{J,{\rm hol}}_{\bm\mu}$.
\end{itemize}
 Here
$c_1=2\bm\mu\in L$ is a fixed integral lift of $w_2(P)$. Changing the lift by
$c_1\to c_1+2\bm x$ corresponds to $E\to E\otimes\mathcal O(\bm x)$. This maps
$c_2\to c_2+c_1\cdot\bm x+\bm x^2$ and leaves both $k=c_2-\frac14c_1^2$ and
$\Omega^J$ invariant. Thus, the generating functions depend on $\bm\mu$ only,
and the exponents of $Z^{J,{\rm nat}}_{\bm\mu}$ lie in
$-\bm\mu^2+\mathbb Z_{\geq0}$.

The integer invariants~\eqref{chi-y} are Laurent polynomials in $w=y^{1/2}$,
invariant under $y\to y^{-1}$ by Serre duality. Physically, this is the
flavour Weyl reflection $m\to-m$. The rational invariants discussed below are
rational functions of $w$ with the same symmetry. At $y=1$ (\ie, $m=0$),
$\Omega^J(c_1,c_2;1)$ is the Euler number of $\mathcal M^{\mathcal{Q},J}_{\bm\mu,k}$,
and~\eqref{ZmuJ=chiy} reduces to the Vafa--Witten partition
function~\cite{Vafa:1994tf,Khlaif:2026rnb}. We note the following points:
\begin{itemize}
\item \emph{Chamber dependence.} For $b_2^+=1$, the invariants $\Omega^J$ depend on the polarisation $J$ through the stability condition, and the $U$-plane integral $\Phi^J_{\bm\mu}$ depends on the period point $J$; in both cases only through the chamber of $J$. For $b_2^+>1$ the dependence on $J$
  drops out.
\item \emph{Strictly semistable sheaves.} Equation~\eqref{chi-y} holds as written
  when $\mathcal M^J_{\bm\mu,k}$ is smooth of dimension $d$. This is the case
  for stable sheaves when $K\cdot J<0$. When strictly semistable sheaves are
  present, as for $c_1=0$ on $\mathbb P^2$, $\Omega^J$ stands for the
  corresponding rational invariant, and the integer invariants differ from it
  by multicover terms. The path integral, or the $U$-plane integral,
  naturally computes the rational invariants, which have good modular
  properties~\cite{Manschot:2011dj,Beaujard:2020sgs,Alexandrov:2019rth}. The integer invariants are then obtained by inverting the multicover formula. This is a combinatorial operation and does not require a separate computation.
\item \emph{Non-holomorphic part.} The generating functions~\eqref{ZmuJ=chiy}
  and~\eqref{eq:Zhol} are holomorphic in $\sfq$. For $b_2^+=1$, they are in
  general mock modular. As we will discuss below, the $U$-plane integral computes the modular
  completion~\eqref{eq:Zfull}, which is non-holomorphic in $\tau_0$. The
  non-holomorphic terms are the analogue of the holomorphic anomaly
  of~\cite{Vafa:1994tf}.
\end{itemize}

\sss{Global forms and the flux $\bm\mu$.}\label{par:globalforms}
So far we have only specified the gauge algebra $\mathfrak{su}(2)$. The adjoint hypermultiplet is neutral under the centre $\mathbb Z_2$ of $\SU(2)$, so the $\SU(2)$ theory has an electric $\mathbb Z_2^{(1)}$ one-form symmetry~\cite{Aharony:2013hda,Gaiotto:2014kfa}. Since $X$ is simply connected, a background for it on $X\times\mathbb S^1_\beta$ is a class $B\in {\rm H}^2(X\times\mathbb S^1_\beta,\mathbb Z_2)\cong {\rm H}^2(X,\mathbb Z_2)$, and it is the obstruction $w_2(P)$ to lifting the $\SO(3)$ bundle to an $\SU(2)$ bundle. The flux $\bm\mu$ is thus a choice of background, $B=2\bm\mu$ mod 2.
We denote by $Z^J_{\bm\mu}$ the partition function of the $\SU(2)$ theory with background $B=2\bm\mu$. The partition function for the global form $\SU(2)$ is then $Z_{\SU(2)}=Z^J_{\bm 0}$. 
Gauging $\mathbb Z_2^{(1)}$ sums over $B$, and gives the $\SO(3)$ theories,
\begin{equation}\label{eq:ZSO3}
Z^J_{\SO(3)_s}=\mathcal N_{\rm c}\sum_{\bm\mu\in L/2\,{\rm mod}\,L}e^{2\pi i s\,\bm\mu^2}\,Z^J_{\bm\mu}~.
\end{equation}
The phase is the discrete theta angle $e^{\frac{\pi i}2 s\,\mathfrak P(B)}$, with $\mathfrak P(w_2)\equiv c_1^2$ mod 4 the Pontryagin square. The constant $\mathcal N_{\rm c}$ accounts for the centre and can be fixed as in~\cite{Vafa:1994tf}.

Since $Z^{J,{\rm nat}}_{\bm\mu}\in\sfq^{-\bm\mu^2}\mathbb Q(w)[[\sfq]]$, the shift $\tau_0\to\tau_0+1$ of the coupling multiplies $Z^J_{\bm\mu}$ by $e^{-2\pi i(\bm\mu^2+\chi/12)}$. It therefore maps $\SO(3)_s$ to $\SO(3)_{s-1}$, up to an overall phase, as in~\cite{Vafa:1994tf}. Since $4\bm\mu^2=(2\bm\mu)^2\in\mathbb Z$, the phase in~\eqref{eq:ZSO3} only depends on $s$ mod 4, and on $s$ mod 2 if $L$ is even, \ie, for spin $X$~\cite{Aharony:2013hda}. There are thus finitely many inequivalent theories, $\SU(2)$ and $\SO(3)_s$ with $s\in\mathbb Z/4\mathbb Z$, which are permuted by $\tau_0\to\tau_0+1$ and $\tau_0\to-1/\tau_0$. The vector $Z^J_{\bm\mu}$ is expected to transform as a vector-valued Jacobi form of $(\tau_0,z)$, with $\tau_0\to-1/\tau_0$ exchanging $\SU(2)$ and $\SO(3)_0$. This is the refinement of the S-duality of~\cite{Vafa:1994tf}, see also~\cite{Gottsche:2017vxs,Manschot:2021qqe}.

\sss{Other conventions and signs.} Besides the natural and modular
gradings in~\eqref{ZmuJ=chiy}--\eqref{eq:Zhol}, the following conventions
appear in the literature.
\begin{itemize}
\item \emph{Dimension grading and centring.} In~\cite{Gottsche:2017vxs}, they grade the generating function by
  $x^d$. Some references~\cite{Kuhn:2022blowup,Khlaif:2026rnb} use the uncentred $\chi_{-y}$ instead of
  $\Omega^J=y^{-d/2}\chi_{-y}$. With $d=4k-3\chi_{\rm h}$,
  \begin{equation}\label{eq:dimgrading}
  \begin{split}
    \sum_{c_2}x^d\,\Omega^J(c_1,c_2;y)&=x^{-3\chi_{\rm h}}\,
      Z^{J,{\rm nat}}_{\bm\mu}(x^4,y)~,\\
    \sum_{c_2}x^d\,\chi_{-y}(\mathcal M^J_{\bm\mu,k})&=
      \big(x\,y^{1/2}\big)^{-3\chi_{\rm h}}\,Z^{J,{\rm nat}}_{\bm\mu}(x^4y^2,y)~.
  \end{split}
  \end{equation}
  The second form, with $\sfq=x^4y^2$, is the one used for the comparison
  with~\cite{Kuhn:2022blowup}. In the $\sfq^{c_2}$-grading of~\cite{Khlaif:2026rnb},
  $\sum_{c_2}\chi_{-y}\,\sfq^{c_2}=y^{-\frac32\chi_{\rm h}}\,\sfq^{\frac14c_1^2}\,
  Z^{J,{\rm nat}}_{\bm\mu}(y^2\sfq,y)$.
\item \emph{Refinement variable.} Our $y=e^{-\beta m}$ is the $y_{\rm adj}$
  of~\cite[Equation~(3.7)]{Khlaif:2026rnb}, the $t$ of~\cite{Thomas:2018lvl} and the $y$
  of~\cite{Gottsche:2017vxs}. Ref.~\cite{Beaujard:2020sgs} use $w=y^{1/2}$, which they call $y$. Then
  $y^{-d/2}=w^{-d}$.
\item \emph{Signs.} The factor $y^{-d/2}$ requires a branch of $y^{1/2}$. We
  take $w=y^{1/2}=e^{\pi iz}=e^{-\beta m/2}$, so that $w\to1$ as $m\to0$. This is the branch selected by the bosonic vacuum in~\eqref{eq:Fconvention}. The
  other branch, $w\to-w$ or $z\to z+1$, multiplies $\Omega^J$ by $(-1)^d$. 
  The ``signed'' invariants $(-1)^d\Omega^J$
 of~\cite{tanaka2017vafa,Thomas:2018lvl}, and the signed Euler numbers
  of~\cite{Khlaif:2026rnb}, therefore, differ from ours only by an overall
  $\bm\mu$-dependent sign. For $\mathbb P^2$, this sign is $-1$ for $\bm\mu=0$
  and $+1$ for $\bm\mu=\frac12H$. Consistently, the $U$-plane result picks up exactly these signs under $z\to z+1$, \ie,  under the change of convention for $(-1)^{\sf F}$ below~\eqref{eq:rootidentity}. With our convention, the $U$-plane integral reproduces $y^{-d/2}\chi_{-y}$, without the sign: {\it e.g.,} the integer invariants in Section~\ref{sec:rational} have positive coefficients. The sign matters when different
  values of $\bm\mu$ are related, {\it e.g.,} by S-duality, which acts on the vector
  $Z^J_{\bm\mu}$, or by the blowup formula.
\end{itemize}

\section{\texorpdfstring{$U$}{U}-plane integrals for 5d \texorpdfstring{$\CN=1^*$}{N=1*}}\label{sec:u-plane}

In this section, we discuss aspects of the 5d $\mathcal{N}=1^*$ theory in the IR. On the $U$-plane of the theory, we derive the corresponding SW elliptic curve and work out explicitly the associated Coulomb branch (CB) functions and fundamental domain. Following~\cite{Furrer:2024zzu}, the latter is a double cover of the 4d $\mathcal{N}=2^*$ fundamental domain analysed in~\cite{Manschot:2021qqe}. Finally, we set up the $U$-plane integral of the theory on $X\times \mathbb{S}^1_\beta$ computing its partition function. This requires fixing a factor in the measure encoding the coupling to the $\U(1)^{(\rm A)}$ background fluxes. We achieve this by following blowup arguments in both the UV and the IR regimes analogous to~\cite{Moore:1997pc,Furrer:2026byd}.

\subsection{Seiberg--Witten geometry}\label{subsec:SW}

We consider the 5d $\CN=1^*$ theory with gauge algebra $\mathfrak{su}(2)$ on $\mathbb R^4\times \mathbb{S}^1_{\beta}$, with $\mathbb{S}^1_{\beta}$ a circle of size $\beta$. 

The low-energy theory depends on three parameters:
\begin{enumerate}
\item the adjoint mass $m$:
\bea\label{zvsm}
    y=e^{2\pi iz}~,
    \qquad 
    z=-\frac{\beta m}{2\pi i}~, \qquad 
    \eea
\item the instanton fugacity:
    \bea
    \mathsf q=e^{2\pi i\tn}~, \qquad \tau_0=\frac{\theta}{2\pi}+\frac{4\pi i\beta}{g_{\rm 5d}^2}~.
    \eea
\item  the low-energy effective coupling:\footnote{This normalisation is as in~\cite{Seiberg:1994aj,Manschot:2021qqe}.}
    \bea\label{tau eff}
    q=e^{2\pi i\tau}~,\qquad \tau=\frac{\theta_{\rm eff}}{2\pi}+\frac{4\pi i}{g_{\rm eff}^2}~.
\eea
\end{enumerate}
The first two are parameters of the UV theory, while the third is an IR coupling.

We introduce a fundamental Wilson loop wrapping the circle at a point $p\in \mathbb R^4$: 
\bea
 W= \Tr\, \mathsf P \exp\oint_{p\times \Sbeta}(\sigma+i A_\tau) d\tau~.
\eea
Here, $\sigma$ is the real scalar in the 5d vector multiplet, and $A_\tau$ is the component of the gauge field along $\Sbeta$. The gauge-invariant order parameter of the theory is
\bea\label{U wilson}
U=c\,  \langle W\rangle~,
\eea
which is independent of $p$ by supersymmetry. For $U$-plane calculations, $c$ will give only an overall factor. We fix it in Subsection~\ref{subsec:Wilson} by explicit calculations of Wilson loop correlation functions.

On the Coulomb branch, the component of the 5d $\mathbb Z_2^{(1)}$ one-form symmetry along $\mathbb S^1_\beta$ is a $\mathbb Z_2$ zero-form symmetry of the effective 4d theory. It multiplies the Wilson line around $\mathbb S^1_\beta$ by the centre element $-\mathbbm 1$, and hence acts as $U\mapsto-U$.\footnote{The global forms have been discussed from the Coulomb branch perspective in~\cite{Closset:2023pmc}.}

\sss{The spectral curve.}
The 5d $\CN=1^*$ theory has an  ultraviolet completion which is the 6d $\CN=(2,0)$ $A_1$ theory, where $\tn$ is the complex structure of the torus~\cite{Witten:1995zh}.\footnote{See also~\cite{Gadde:2013sca,Gukov:2025dol,Gukov:2018iiq}.} The Seiberg--Witten geometry is that of rank-one M-strings on $T^2$~\cite{Haghighat:2013gba}. The Coulomb branch of the 5d $\CN=1^*$ theory on $\Sbeta$ is described by the elliptic Ruijsenaars--Schneider (RS) system~\cite{Ruijsenaars:1986vq,Ruijsenaars:1987,Nekrasov:1996cz}, the relativistic version of the elliptic Calogero--Moser system of $\nstar$~\cite{Donagi:1995cf}. For gauge group $\SU(N)$, the elliptic RS system is a completely integrable model of $N$ interacting one-dimensional relativistic particles, described by a \emph{spectral curve}
\bea\label{lax}
\det\big(\lambda-\CL(\xi)\big)=0~.
\eea
Here, $\CL$ is the \emph{Lax matrix} of the system, with $\xi$ the spectral parameter, and $\lambda$ is an eigenvalue of $\CL$.

Focussing on gauge group $\SU(2)$, the RS system describes two particles on a torus $E_{\tn}=\mathbb C/(\mathbb Z+\tn\mathbb Z)$ with relative position $q$ and relative momentum $p$. We prescribe a twist $z$ of the boundary condition around the circle $\Sbeta$. 
The Hamiltonian is~\cite[Equation~(26)]{Braden:1999zp}\footnote{\cite{Braden:1999zp} use a \ws{} function with periods $\pi$ and $\pi\tn$, a twist $\epsilon$ and a Hamiltonian $u$. These are related to ours by $\wp_{\rm BMMM}(\pi\xi)=\pi^{-2}\wp(\xi;\tn)$, $\epsilon=\pi z$ and $u=\widetilde U$; their spectral parameter and position are $\pi\xi$ and $\pi q$.}
\be\label{eq:RS Hamiltonian}
\widetilde U=\frac2\pi\cosh p\,\sqrt{\wp(q)-\wp(z)}~.
\ee
Here, we use the convention of the \ws{} $\wp$-function as in Appendix~\ref{app:modularForms}.
The Seiberg--Witten curve is the level set of the Hamiltonian at energy $\widetilde U$. In the variables $\lambda=e^p$ and $\xi=q$ it reads~\cite[Equations~(25)--(29)]{Braden:1999zp}
\be\label{eq:RS curve}
\big(\lambda+\lambda^{-1}\big)^2\big(\wp(\xi)-\wp(z)\big)=\pi^2\,\widetilde U^2~,
\ee
which is equivalent to the Lax equation~\eqref{lax}.

\sss{The elliptic curve.}
To obtain from~\eqref{eq:RS curve} an elliptic curve 
\bea\label{curve ws}
Y^2=4X^3-g_2X-g_3~,
\eea
with \ws{} invariants $g_2$ and $g_3$ familiar from Seiberg--Witten theory, we make use of the Seiberg--Witten differential  $\lambda_\SW=\frac\pi\beta\,p\, dq$~\cite[Equation~(9)]{Braden:1999zp}, whose period integral gives the coordinate $a=\oint_A\lambda_\SW$. To obtain the elliptic curve, we use the fact that its derivative $\frac{ da}{ d\widetilde U}$ is (up to normalisation)   the Néron differential $\frac{ dX}{Y}$. 

From~\eqref{eq:RS Hamiltonian}, we obtain the derivative 
\be
\frac{\partial p}{\partial\widetilde U}=\frac{\pi}{\sqrt{\pi^2\widetilde U^2-4\big(\wp(q)-\wp(z)\big)}}~.
\ee
This depends on $q$ only through $\wp(q)$, so we use $X=\wp(q)/\pi^2$ as the coordinate. The change of variables is $ dq=\pi^2 dX/\wp'(q)$, and the \ws{} equation $\wp'(q)^2=4\prod_j\big(\wp(q)-\wp(\omega_j)\big)=4\pi^6\prod_j(X-e_j)$, with $\wp(\omega_j)=\pi^2e_j$, expresses $\wp'(q)$ in terms of $X$.\footnote{See Appendix~\ref{app:weierstrass} for more details.} Altogether,
\be
\frac{ da}{ d\widetilde U}=\frac\pi\beta\oint_A\frac{\partial p}{\partial\widetilde U}\, dq=\frac1{2\beta}\oint_A\frac{ dX}{Y}~,
\ee
from which we read off the quartic
\be\label{eq:RS quartic}
Y^2=4\left(\frac1M+\frac14\widetilde U^2-X\right)\prod_{j=1}^3(X-e_j)~.
\ee
Here, we define
\be\label{M wp}
M=\frac{\pi^2}{\wp(z)}~,
\ee
where we suppress the modular argument $\wp(z)\equiv \wp(z;\tn)$ in the following.
For small $\beta$, $M=-\frac14\beta^2m^2+\CO(\beta^6)$ where we recall the relation~\eqref{zvsm} between $z$ and $m$.
To obtain the cleanest limit $\beta\to 0$ to the 4d $\CN=2^*$ theory, we redefine
\bea\label{U tilde U}
U^2= -\frac M4\widetilde U^2~.
\eea

We use a standard procedure to obtain from the quartic curve~\eqref{eq:RS quartic} the cubic \ws{} form~\eqref{curve ws}, which is encoded in the \ws{} invariants:
\bea\label{eq:Mcurve}
g_2&=\frac{1}{27}\Big(9E_4(U^2-1)^2-6E_6M(U^2-1)+E_4^2M^2\Big)~,\\
g_3&=-\frac{1}{729}\Big(27E_6(U^2-1)^3-27E_4^2M(U^2-1)^2+9E_4E_6M^2(U^2-1)-(2E_6^2-E_4^3)M^3\Big)~.
\eea
The half-periods $e_j$ combine into Eisenstein series $E_4$ and $E_6$, which are functions of $\tn$.\footnote{See Appendix~\ref{app:modularForms} for the definition.}
The \ws{} invariants for this curve have appeared in previous work, where also the singularity structure and decoupling limits are discussed~\cite[Equation~(6.3)]{Closset:2023pmc}.\footnote{We correct two small typos in~\cite{Closset:2023pmc}: Their equation (6.4) should be~\eqref{M wp} (this depends on the normalisation of $\wp$ of course), and the last term in $g_2$ in their (6.3) should be $E_4^2M^2$.}

\sss{Singularities.}
The curve has Kodaira singularity structure
\bea
(I_0;6I_2)
\eea
for generic mass $M$. The fact that we have an $I_0$ fibre ({\it i.e.}, a smooth elliptic fibre) at infinity is because of the 6d UV completion~\cite{Ganor:1996pc,Closset:2021lhd}. The bulk singularity structure is also expected from the point of view of the holonomy saddles of the 5d $\CN=1^\ast$ gauge theory, since it corresponds to two `copies' of the 4d $\CN=2^\ast$ theory, as we discuss below. 
The six bulk $I_2$ singularities read
\bea\label{tU_j}
\mathtt U_j^\pm=\pm \sqrt{1-e_jM}~,
\eea
for $j=1,2,3$. Therefore, the physical discriminant reads:
\be\label{Delta RAM}
    \Delta =\prod_{j=1}^3\prod_\pm(U-\mathtt U_j^\pm)=\prod_{j=1}^3 \left(U^2-1 +   e_j   M \right)~.
\ee
For the special case $M=0$, the three $\tU_j^+$ and the three $\tU_j^-$ collide into $I_0^*$ each, and the singular configuration becomes $(I_0;2I_0^*)$. When $M=1/e_j$ for one $j$, the singularities $\tU_j^+$ and $\tU_j^-$ collide into an $I_4$, and the configuration becomes $(I_0;I_4,4I_2)$. Our results below are for generic $M$, and in particular exclude the second special case where the K3 partition function exhibits poles.

\sss{Holonomy saddles and double cover.}
The fact that the 5d $\CN=1^*$ curve has singular configuration $(I_0; 6 I_2)$ and a $\mathbb Z_2$ symmetry $U\mapsto -U$ is enough to guarantee a so-called \emph{folding} to a curve with configuration $(I_0^*;3I_2)$~\cite{Closset:2023pmc,Furrer:2024zzu}.
This curve corresponds to the 4d $\nstar$ theory. To demonstrate this, let $u$
be the 4d $\nstar$ Coulomb branch parameter. 
Using the techniques established in~\cite{Furrer:2024zzu}, we find
\bea\label{Mstring double cover}
{u}=\frac{m^2}{4M}(1-U^2)~.
\eea
We choose a branch of the square root:
\bea\label{tilde U sqrt u}
U=\sqrt{1-\tfrac{4M}{m^2} {u}}~.
\eea
The physical origin of this formula is the two holonomy saddles of the 5d theory on $\ci$~\cite{Hwang:2017nop,Jia:2022dra,Furrer:2024zzu}: when the holonomy of the gauge field around $\ci$ is a central element $\pm\mathbbm 1\in\SU(2)$, the gauge group is unbroken and the light degrees of freedom are those of the full 4d $\CN=2^*$ theory, with Wilson line $U\simeq \pm1$. Near each saddle the 4d CB parameter is $u\propto U^2-1$, and the two saddles are exchanged by the one-form symmetry $U\mapsto -U$. The fact that the map~\eqref{Mstring double cover} is \emph{exact} rather than just valid in the limit $\beta\to 0$ follows because the curve~\eqref{eq:Mcurve} admits a $\mathbb Z_2$ quotient, which is again a rational elliptic surface, and is isomorphic to the $\CN=2^*$ curve~\cite{Furrer:2024zzu}. 
This relation is analogous to the one for pure 5d $\CN=1$, which forms a double cover of the pure 4d $\CN=2$ curve~\cite{Closset:2023pmc,Furrer:2024zzu,Aspman:2026ftf,Kim:2025fpz}.

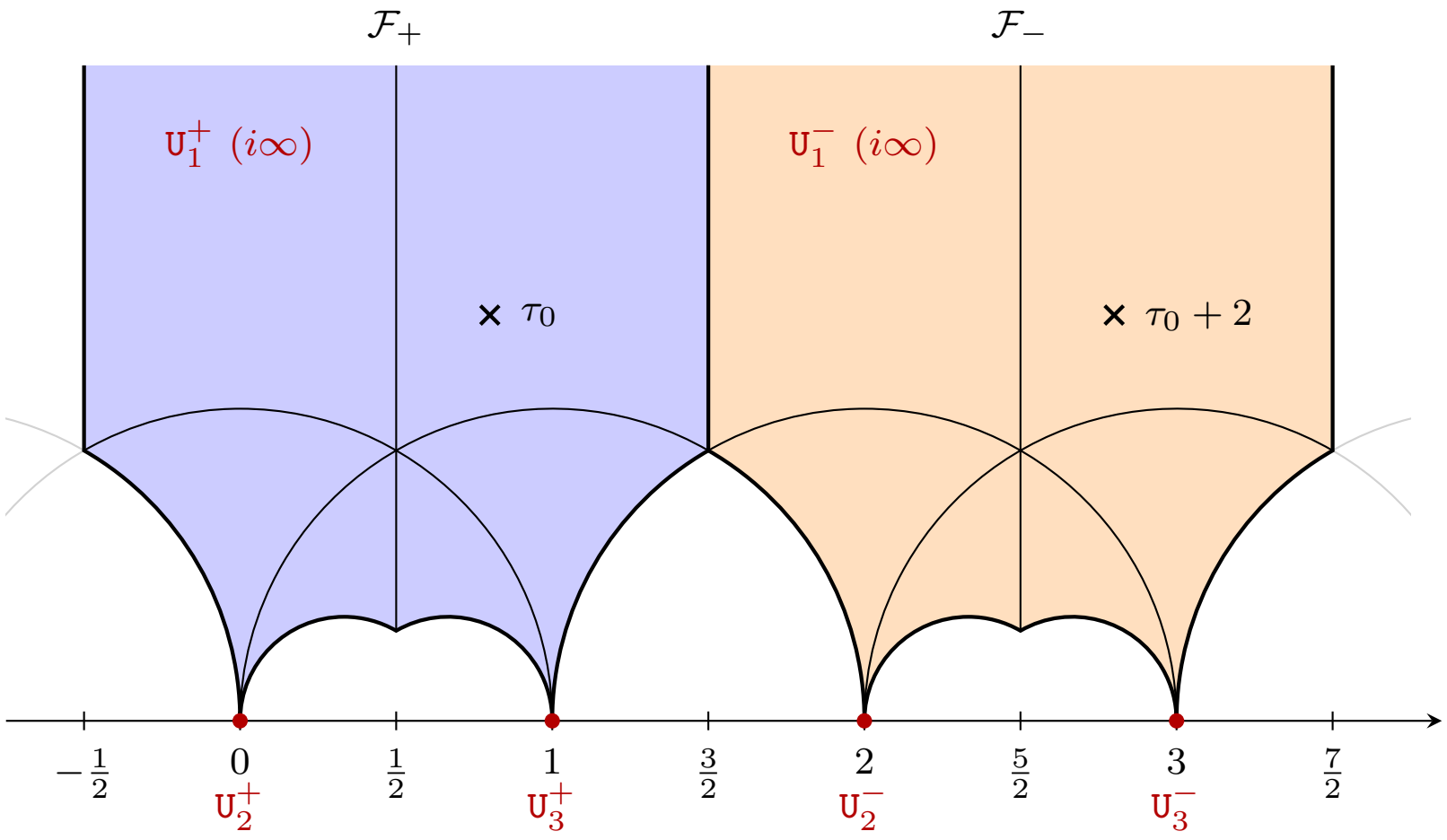
\begin{figure}[t]
\centering
\begin{tikzpicture}[x=2.3cm,y=2.3cm,>=stealth,font=\scriptsize]
\def\H{2.1}
\begin{scope}
\clip (-0.75,0) rectangle (3.75,\H);
\foreach \c in {-1,0,1,2,3,4} \draw[gray!35] (\c,0) circle (1);
\end{scope}
\foreach \d/\col in {0/blue!20,2/orange!25}{
\begin{scope}[xshift=\d*2.3cm]
\fill[\col] (-0.5,\H) -- (-0.5,0.866) arc[start angle=60,end angle=0,radius=1]
  arc[start angle=180,end angle=60,radius=1/3] arc[start angle=120,end angle=0,radius=1/3]
  arc[start angle=180,end angle=120,radius=1] -- (1.5,\H) -- cycle;
\draw[thick] (-0.5,\H) -- (-0.5,0.866) arc[start angle=60,end angle=0,radius=1]
  arc[start angle=180,end angle=60,radius=1/3] arc[start angle=120,end angle=0,radius=1/3]
  arc[start angle=180,end angle=120,radius=1] -- (1.5,\H);
\draw (0.5,0.2887) -- (0.5,\H);
\draw (1,0) arc[start angle=0,end angle=120,radius=1];
\draw (1.5,0.866) arc[start angle=60,end angle=180,radius=1];
\end{scope}}
\draw[->] (-0.75,0) -- (3.85,0);
\foreach \x/\l in {-0.5/{-\frac12},0/0,0.5/{\frac12},1/1,1.5/{\frac32},2/2,2.5/{\frac52},3/3,3.5/{\frac72}} \draw (\x,0.03) -- (\x,-0.03) node[below] {$\l$};
\node at (0.5,\H+0.12) {$\CF_+$}; \node at (2.5,\H+0.12) {$\CF_-$};
% cusps
\foreach \x/\l in {0/{\mathtt U_2^+},1/{\mathtt U_3^+},2/{\mathtt U_2^-},3/{\mathtt U_3^-}}{
\fill[red!70!black] (\x,0) circle (1.6pt); \node[red!70!black,below=9pt] at (\x,0) {$\l$};}
\node[red!70!black] at (0,1.85) {$\mathtt U_1^+$ ($i\infty$)};
\node[red!70!black] at (2,1.85) {$\mathtt U_1^-$ ($i\infty$)};
% interior point
\foreach \d/\s in {0/{},2/{+2}}{
\draw[thick] (0.77+\d,1.27) -- (0.83+\d,1.33) (0.77+\d,1.33) -- (0.83+\d,1.27);
\node[right] at (0.84+\d,1.3) {$\tau_0\s$};}
\end{tikzpicture}
\caption{Fundamental domain of the $U$-plane of 5d $\CN=1^*$, built from twelve images of the $\SL$ fundamental domain. $\CF_+$ (blue) is the fundamental domain of $\Gamma(2)$, and $\CF_-=T^2\CF_+$ (orange) carries the other sign of $U$. The cusps are the six $I_2$ singularities $\mathtt U_j^\pm$ of~\eqref{tU_j}. The cross marks the interior point $\tau=\tn$ (and its image $\tn+2$), where $U=\infty$ with a smooth $I_0$ fibre.}\label{fig:FDNstar}
\end{figure}

\sss{Coulomb branch functions.}
The relation~\eqref{tilde U sqrt u} allows us to calculate periods and discriminants for the 5d $\CN=1^*$ curve in terms of those of the 4d $\nstar$ curve. 
Those are defined in terms of the characteristic function
\be
f(\tau,\tau_0)\,\coloneqq\,\jt_4(\tau)^4\jt_3(\tau_0)^4-\jt_3(\tau)^4\jt_4(\tau_0)^4~.
\ee
In Appendix~\ref{app:nstar}, we collect the CB functions for $\CN=2^*$, which are all written in terms of~$f$. For instance, 
\bea\label{eq:n2star}
u(\tau)&=m^2\,\frac{\jt_4(\tau)^4\jt_3(\tau_0)^8+2\jt_2(\tau)^4\jt_3(\tau_0)^4\jt_4(\tau_0)^4-\jt_3(\tau)^4\jt_4(\tau_0)^8}{12\,f(\tau,\tau_0)}~,
\eea
is a modular function of $\tau$. Its three cusps $\tau\to i\infty, 0,1$ map to $u=\frac{m^2}{4}e_j$ with $j=1,2,3$.
Correspondingly, the fundamental domain for the 5d theory is a double cover of the $\Gamma(2)$ fundamental domain.\footnote{Similarly, the $U$-plane of pure 5d $\CN=1$ SYM is a double cover of the $u$-plane of pure 4d $\CN=2$ SYM~\cite{Closset:2023pmc,Furrer:2024zzu,Kim:2025fpz}.}  It is clear that these correspond to the singularities $\mathtt U_j$~\eqref{tU_j}, where the second set of the three singularities lies on the second sheet of the cover. A fundamental domain is shown in Figure~\ref{fig:FDNstar}: two copies $\CF_\pm$ of the $\Gamma(2)$ domain, $\CF_-=T^2\CF_+$, one for each sign of $U$. The six $I_2$ singularities are the cusps, and $U=\infty$ is the interior point $\tau=\tn$, where $u$ has a pole.

From the double cover relation~\eqref{tilde U sqrt u}, it is straightforward to obtain the remaining Coulomb branch functions, for instance, $\frac{d U}{da}=-\frac{2M}{m^2 U}\frac{d u}{da}$, or $ \Delta=-(\frac{4M}{m^2})^3\Delta_*$. We normalise the period such that $a\simeq -\frac{1}{2\beta}\log U$ for $U\to\infty$. When $m$ is real, $M\cong -\frac14\beta^2m^2<0$, which we use to resolve square roots. We find:
\bea\label{CB functions}
\frac{d U}{da}&=-8i\beta \sqrt M\frac{\eta(\tn)^6}{f(\tau,\tn)^{\frac12}}~,\\
\frac{d U}{d\tau}&=-\frac{128\pi i M}{ U}\frac{\eta(\tau)^{12}\eta(\tn)^{12}}{f(\tau,\tn)^{2}}~, \\
\Delta&=-\frac{2^{12}M^3\eta(\tau)^{12}\eta(\tn)^{24}}{f(\tau,\tn)^{3}}~.
\eea
The CB coordinate $ U(\tau)$ has a branch point at $U=0$, which is clear from~\eqref{tilde U sqrt u}. Another way to see the branch point without this parametrisation is from the branch point of the curve. For this, we define the monic polynomial $P_{\rm bp}$ from $2g_2g_3'-3g_2'g_3$, where the derivative is w.r.t. $ U$. We find
\bea
P_{\rm bp}= U~.
\eea
The branch point is then the non-removable singularity of $ \Delta/P_{\rm bp}$, which is exactly $U=0$~\cite{Aspman:2021vhs}. The quantities are related by a Matone-type relation~\cite[Section 3.2]{Aspman:2021vhs}, which in our case becomes:
\bea
\frac{d U}{d\tau}=-\frac{2\pi i\beta^2}{M}\,  \frac{ \Delta}{P_{\rm bp}}\left(\frac{da}{d U}\right)^2~.
\eea
Another important polynomial is the  polynomial $P_{\rm nl}=\Res(g_2,g_3)$, which is the resultant with respect to $U$. Since the resultant vanishes whenever both polynomials vanish, the zeros of $P_{\rm nl}$ determine the locus in parameter space for which non-local singularities collide, and the curve becomes a cusp $y^2=x^3$. We determine $P_{\rm nl}=M^{12}\eta(\tn)^{144}$, whose only zero is $M=0$. In that case, the six $I_2$ singularities collide into two $I_0^*$, which is the situation mentioned above.

\subsection{\texorpdfstring{$U$}{U}-plane measure}
Let us now flow to the IR regime of the 4d $\mathcal{N}=2^*$ KK theory and
compute its partition function as an integral over its $U$-plane. The measure
of the $U$-plane integral takes the form~\cite{Moore:1997pc},
\cite[Section~4]{Manschot:2021qqe}:
\begin{equation}\label{measure}
    K_U\,da\,\wedge\,d\overline{a}\,A^\chi\,B^\sigma\,\int d\eta\,d\chi\,dD\,e^{-\int_X\,\mathcal{L}}~.
\end{equation}
Here, $K_U$ is a normalisation factor that we will fix below. Unlike for pure
super Yang--Mills theory~\cite{Moore:1997pc,Kim:2025fpz}, there is no
flux-dependent phase $e^{\pi iB(\boldsymbol{k},K)}$ in~\eqref{measure}. Such
phases arise from integrating out the massive charged fermions. For the
$\mathcal{N}=2^*$ theory, the contributions of the vector multiplet and of the
adjoint hypermultiplet combine into a sign that is independent of
$\boldsymbol{k}$, and equal to $+1$ for
$c_1(\mathfrak{s})=\pm K_X$~\cite[Subsection~4.3]{Manschot:2021qqe}.
We expect the same cancellation to hold level by level in the Kaluza--Klein
towers.

Let us recall here that the path integral localises to an integral over the
zero modes of the fields in the gauge vector multiplet. Since $b_1=0$ for the
four-manifolds we are considering here, there are no $\psi$ zero modes.
Therefore, in the gauge vector multiplets of the low-energy effective theory below, the 1-form
$\psi^{(\bullet)}$ will be set to zero~\cite[Subsection~4.1]{Manschot:2021qqe}.

The effective gravitational couplings
are~\cite{Moore:1997pc,Shapere:2008zf},~\cite[Equation~(2.32)]{Manschot:2021qqe}:
\bea\label{A B couplings}
A&\,=\,\alpha_{\rm g}\,\left(\frac{dU}{da}\right)^{\frac12}~, \\
B&\,=\,\beta_{\rm g}\,\Delta^{\frac18}~.
\eea
 These couplings are therefore obtained directly
from the Seiberg--Witten curve. The universal constants $\alpha_{\rm g}$ and
$\beta_{\rm g}$ depend only on the theory (and conventions), and can be
determined by a calculation of the partition function in the
$\Omega$-background~\cite{Ne,Manschot:2019pog,Ashok:2023tsm}; for
the four-dimensional $\mathcal{N}=2^*$ theory they are given
in~\cite[Equation~(2.36)]{Manschot:2021qqe}. We fix them below by comparison with
mathematical and localisation results.

\medskip
\noindent
\textbf{Lagrangian of the LEET.}
In the IR, we have four Abelian symmetries: $\U(1)\subset \SU(2)$ gauge symmetry,
$\U(1)^{(\rm I)}$ topological symmetry (instanton number symmetry),
$\U(1)^{(\rm K)}$ Kaluza--Klein symmetry, and $\U(1)^{(\rm A)}$ symmetry rotating
the massive adjoint hypermultiplet. For the dynamical $\U(1)$ group, we have the gauge
vector multiplet introduced in~\eqref{twisVecMult}:
\begin{equation}
    \mathcal{V}^{(\rm G)}_{\rm twisted}\,=\,(\eta^{(\rm G)}~,\, \chi^{(\rm G)}_+~,\, a^{(\rm G)}~,\, D^{(\rm G)}~,\,F^{(\rm G)})\,\equiv\,(\eta~,\, \chi_+~,\, a~,\, D~,\,F)~,
\end{equation}
where $F$ is now the $\U(1)$ field strength. Associated with it, we have the following flux:
\begin{equation}\label{abelianFlux}
    \boldsymbol{k}\,\equiv\,\left[\frac{F}{4\pi}\right]\,\in\,L\,+\,\boldsymbol{\mu}~.
\end{equation}
The global symmetries come with
background vector multiplets
\begin{equation}
    \mathcal{V}^{(I)}\,=\,(\eta^{(I)}~,\, \chi^{(I)}_+~,\, a^{(I)}~,\, D^{(I)}~,\,F^{(I)})~,
    \qquad I\,\in\,\{{\rm I}~,\,{\rm K}~,\,{\rm A}\}~.
\end{equation}
The background fluxes for these symmetries are as in the UV~\eqref{fluxes}.

The LEET Lagrangian appearing on the r.h.s.\ of~\eqref{measure} is given
by~\cite[Equation~(4.1)]{Manschot:2021qqe} (see also~\cite[Equation~(5.1)]{Kim:2025fpz}
for the topological and Kaluza--Klein background multiplets):
\begin{equation}
    \mathcal{L}\,=\,\mathcal{L}_{\rm b}\,+\,\mathcal{L}_{\rm f}~,
\end{equation}
where the bosonic part $\mathcal{L}_{\rm b}$ is
\begin{equation}\label{Lb}
    \mathcal{L}_{\rm b}\,:=\,\frac{i}{8\pi}\,\sum_{I,J}\Big(\overline{\tau}_{IJ}\,F_+^{(I)}\wedge F_+^{(J)}\,+\,\tau_{IJ}\,F_-^{(I)}\wedge F_{-}^{(J)}\Big)
    \,-\,\frac{1}{4\pi}\sum_{I,J}{\rm Im}(\tau_{IJ})\,D^{(I)}\wedge D^{(J)}~.
\end{equation}
The sums here are taken over $I,J\in\{{\rm G},{\rm I},{\rm K},{\rm A}\}$.
Moreover, the couplings $\tau_{IJ}$ are defined as the second derivatives of
the prepotential:
\begin{equation}
    \tau_{IJ}\,:=\,\frac{\partial^2\mathcal{F}}{\partial a^{(I)}\,\partial a^{(J)}}~,
\end{equation}
with $\mathcal{F}$ normalised as in~\cite[Equations~(2.20)--(2.24)]{Manschot:2021qqe},
so that $\tau_{\rm GG}$ is the effective coupling $\tau$~\eqref{tau eff}, in the $\Gamma(2)$ convention. This part of the
Lagrangian can be expanded into:
\begin{equation}\label{L0bos}
    \begin{split}
        \mathcal{L}_{\rm b} &= \frac{i}{8\pi}\big(\bar\tau F_+\wedge F_+ + \tau F_-\wedge F_-\big)
        - \frac{{\rm Im}\,\tau}{4\pi}\,D\wedge D
        \\&+ \sum_{I}\Big[\frac{i}{4\pi}\big(\bar v_I F^{(I)}_+\wedge F_+ + v_I F^{(I)}_-\wedge F_-\big)
        - \frac{{\rm Im}\,v_I}{2\pi}\,D^{(I)}\wedge D\Big]
        \\& + \sum_{I,J}\Big[\frac{i}{8\pi}\big(\bar\xi_{IJ} F^{(I)}_+\wedge F^{(J)}_+ + \xi_{IJ} F^{(I)}_-\wedge F^{(J)}_-\big)
        - \frac{{\rm Im}\,\xi_{IJ}}{4\pi}\,D^{(I)}\wedge D^{(J)}\Big]~,
    \end{split}
\end{equation}
where the sums run over $I,J\in\{{\rm I},{\rm K},{\rm A}\}$, the second over
ordered pairs, and we introduced the notation:
\begin{equation}
    \tau\,\equiv \tau_{\rm GG}~, \qquad v_{I}\,\equiv\,\tau_{I{\rm G}}~, \qquad \xi_{IJ}\,\equiv\,\tau_{IJ}~, \qquad I,J\,\in\,\{{\rm I},{\rm K},{\rm A}\}~.
\end{equation}
In particular, $v_{\rm A}=\partial_a\partial_m\mathcal{F}$ and
$\xi_{\rm AA}=\partial_m^2\mathcal{F}$ are the couplings $v$ and $\xi$
of~\cite[Equation~(2.28)]{Manschot:2021qqe}.

As for the fermionic part $\mathcal{L}_{\rm f}$, it is of the form
\begin{equation}
    \mathcal{L}_{\rm f}\,:=\,\frac{i\sqrt2}{8\pi}\,\sum_{I,J,K}\,\overline{\mathcal{F}}_{IJK}\,\eta^{(I)}\,\chi^{(J)}\,\wedge\,(D^{(K)}\,+\,F_+^{(K)})~,
    \qquad \mathcal{F}_{IJK}\,:=\,\frac{\partial\tau_{JK}}{\partial a^{(I)}}~,
\end{equation}
where the sum is taken over $I,J,K\in\{{\rm G},{\rm I},{\rm K},{\rm A}\}$.

To ensure that the scalar supercharge is independent of the background fluxes
introduced in~\eqref{fluxes}, we take the following profile of the
non-dynamical fields~\cite[Equation~(4.6)]{Manschot:2021qqe},~\cite[Equation~(5.8)]{Kim:2025fpz}:
\begin{equation}
    \eta^{(\rm I)}\,=\,\chi^{(\rm I)}\,=\,\eta^{(\rm K)}\,=\,\chi^{(\rm K)}\,=\,\eta^{(\rm A)}\,=\,\chi^{(\rm A)}\,=\,0~,
\end{equation}
and
\begin{equation}
    D^{(\rm I)}\,=\,F^{(\rm I)}_+~, \quad D^{(\rm K)}\,=\,F^{(\rm K)}_+~, \quad D^{(\rm A)}\,=\,F^{(\rm A)}_+~.
\end{equation}
With this choice the $\xi$-terms in~\eqref{L0bos} become holomorphic,
$\frac{i}{8\pi}\,\xi_{IJ}\,F^{(I)}\wedge F^{(J)}$.
Integrating out the dynamical auxiliary field $D$ in~\eqref{L0bos}, as
in~\cite[Equations~(4.7)--(4.11)]{Manschot:2021qqe}, we get\footnote{This amounts
to substituting for $D$ the solution to its equation of motion,
\begin{equation}
    D\,=\,-\sum_{I={\rm I},{\rm K},{\rm A}}\frac{{\rm Im}(v_I)}{{\rm Im}(\tau)}\,D^{(I)}~.
\end{equation}}
\begin{equation}\label{Lbprime}
    \begin{split}
        \mathcal{L}'_{\rm b}\,&=\,\frac{i}{8\pi}\,\left(\overline{\tau}\,F_+\,\wedge\,F_+\,+\,\tau\,F_-\,\wedge\,F_-\right)\,+\,\frac{i}{4\pi}\,\sum_{I}\left(\overline{v}_{I}\,F^{(I)}_+\,\wedge\,F_+\,+\,v_{I}\,F^{(I)}_-\,\wedge\,F_-\right)\\
        &+\,\frac{i}{8\pi}\,\sum_{I,J}\,{\xi}_{IJ}\,F^{(I)}\,\wedge\,F^{(J)}\,+\,\frac{1}{4\pi}\,\sum_{I,J} \frac{{\rm Im}(v_I)\,{\rm Im}(v_J)}{{\rm Im}(\tau)}\,F_+^{(I)}\,\wedge\,F_+^{(J)}~.
    \end{split}
\end{equation}

\medskip
\noindent
\textbf{Performing the integrals over the zero modes.}
Let us define the vectors
\begin{equation}\label{boldsymbolz}
    \boldsymbol{z}\,\equiv\,\sum_{I} v_I\,\boldsymbol{k}^{(I)}~, \qquad
    \bar{\boldsymbol{z}}\,\equiv\,\sum_{I} \bar v_I\,\boldsymbol{k}^{(I)}~, \qquad
    \boldsymbol{b}\,\equiv\,\frac{{\rm Im}(\boldsymbol{z})}{{\rm Im}(\tau)}~.
\end{equation}

Inserting $F=4\pi\boldsymbol{k}$ and $F^{(I)}=4\pi\boldsymbol{k}^{(I)}$ and
integrating over the fermionic zero modes $\eta$ and $\chi$ in the $U$-plane
measure~\eqref{measure}, we end up with~\cite[Equation~(4.10)]{Manschot:2021qqe}:
\begin{multline}
\int d\eta\,d\chi\,dD\,e^{-\int_X\mathcal{L}}\,\propto\,\left[\prod_{I,J}C_{IJ}^{B(\boldsymbol{k}^{(I)},\boldsymbol{k}^{(J)})}\right]\,e^{-4\pi{\rm Im}(\tau)\boldsymbol{b}_+^2}\,q^{-\boldsymbol{k}_-^2}\, \overline{q}^{\,\boldsymbol{k}_+^2} \,\\
\times\,\partial_{\overline{a}}\left(\sqrt{2{\rm Im}(\tau)}\,B(\boldsymbol{k}+\boldsymbol{b},J)\right)\,\exp\left(-4\pi i \,B({\boldsymbol{k}_-,\boldsymbol{z}})\,-\,4\pi i\,B(\boldsymbol{k}_+,\bar{\boldsymbol{z}})\right)~,
\end{multline}
where the constant of proportionality is absorbed into $K_U$ introduced in~\eqref{measure}, and we
introduced the notation for the couplings:
\begin{equation}
    q\,\equiv e^{2\pi i \tau}~,  \qquad C_{IJ} \equiv e^{-2\pi i \xi_{IJ}}~,
\end{equation}
in agreement with~\cite[Equation~(2.33)]{Manschot:2021qqe}.

For a fixed $\boldsymbol{\mu}$, taking the sum over all possible Abelian
fluxes $\boldsymbol{k}\in L+\boldsymbol{\mu}$ and multiplying by
$\partial\overline{a}/\partial\overline{\tau}$, we end up with the following
Siegel--Narain (SN) theta series~\cite[Equation~(4.16)]{Manschot:2021qqe}:
\begin{multline}\label{SNtheta}
    \Psi_{\boldsymbol\mu}^J(\tau,\overline{\tau},\boldsymbol{z},\bar{\boldsymbol{z}})\,\coloneqq \,e^{-4\pi{\rm Im}(\tau)\boldsymbol{b}_+^2}\,\sum_{\boldsymbol{k}\in L+\boldsymbol{\mu}}\partial_{\overline{\tau}}\left(\sqrt{4{\rm Im}(\tau)}\,B(\boldsymbol{k}+\boldsymbol{b},J)\right)\,q^{-\boldsymbol{k}_-^2}\, \overline{q}^{\,\boldsymbol{k}_+^2}\,\\\times\,\exp\left(-4\pi i \,B({\boldsymbol{k}_-,\boldsymbol{z}})\,-\,4\pi i\,B(\boldsymbol{k}_+,\bar{\boldsymbol{z}})\right)~.
\end{multline}
With this, and changing variables from $a$ to $\tau$, which introduces the
Jacobian $\frac{da}{d\tau}$, the measure of the $U$-plane integral~\eqref{measure}
becomes:
\begin{equation}\label{ImuJ}
 \CI^{J}_\bfmu\,=\,   K_U\,d\tau\wedge d\overline{\tau}\,\frac{da}{d\tau}\,A^\chi\,B^\sigma\,\prod_{I,J}C_{IJ}^{B(\boldsymbol{k}^{(I)},\boldsymbol{k}^{(J)})}\,\Psi_{\boldsymbol\mu}^J(\tau,\overline{\tau},\boldsymbol{z},\bar{\boldsymbol{z}})~.
\end{equation}

With the $U$-plane integral set up in full generality, we specialise now to
$\bfk^{({\rm I})}=\bfk^{({\rm K})}=0$, and keep only the couplings to the
adjoint symmetry, which we dub ``flavour coupling''. We shorten the notation
to $\bfk_m\equiv \bfk^{({\rm A})}$, while $v\equiv v_{\rm A}$, $\xi\equiv\xi_{\rm AA}$, and
$C\equiv C_{\rm AA}=e^{-2\pi i\xi}$. The measure~\eqref{ImuJ} then becomes:
\bea\label{U-plane integrand}
\CI^{J}_\bfmu= K_U \, d\tau\wedge d\bar\tau\,  \nu\,\Psi_{\boldsymbol\mu}^J(\tau,\overline{\tau},v\bfk_m,\bar v \bfk_m)~,
\eea
with
\bea\label{measure factor}
\nu\,\equiv\, \frac{da}{d\tau}\,A^\chi\,B^\sigma\, C^{\bfk_m^2}~.
\eea
The Seiberg--Witten
solution determines the $A$ and $B$ couplings by~\eqref{A B couplings}, so we
are left with computing the couplings $C$ and $v$. These couplings are not
independent: $C$ depends elliptically on $v$, which follows from
electric-magnetic duality~\cite{LoNeSha}. More precisely, $C$ is a Jacobi form
of index 1 and weight 0 for $\Gamma(2)$ in $(\tau,v-\frac12)$~\cite[Subsection~2.8]{Manschot:2021qqe}.

\subsection{Flavour coupling}\label{sec:flavour coupling}
To determine the coupling $C$, we make use of the blowup formula, following ideas of previous work~\cite{Gottsche:2010ig,Furrer:2026byd,Furrer:2026aea}.

For $X$ a four-manifold, let $\widehat{X} = X\#\overline{\mathbb{P}}^2$ be the blowup of $X$ at a point, with blowdown map  $\phi:\widehat{X}\rightarrow X$. It adds an exceptional divisor $E$, with $E^2=-1$ and trivial intersection with the pullbacks of the divisors of $X$, such that 
\begin{align}
    {\rm H}^2(\widehat{X},\BZ)\,\cong\,\phi^*{\rm H}^2(X, \mathbb{Z})\,\oplus\,\mathbb{Z}E~.
\end{align}
We also have the following relations between the topological invariants of the two manifolds:
\begin{equation}\label{topInv}
   b_2(\widehat{X})\,=\,b_2(X)\,+\,1~, \qquad \chi(\widehat{X})\,=\,\chi(X)\,+\,1~, \qquad \sigma(\widehat{X})\,=\,\sigma(X)\,-\,1~.
\end{equation}
The canonical line bundles of the two manifolds are related via:
\begin{equation}
    K_{\widehat X}\,=\,\phi^*K_X\,+\,\CO_{\widehat X}(E)~,
\end{equation}
which, at the level of the first Chern classes, is written as:
\begin{equation}\label{Khat}
    \widehat{K}\,=\,K\,+\,E~.
\end{equation}
As we mentioned earlier, we turn off the background fluxes for the  $\U(1)^{(\rm K)}$ and $\U(1)^{(\rm I)}$ symmetries and keep only the flux of $\U(1)^{(\rm A)}$.  Then the instanton condition~\eqref{eq:instantoncondition} also holds on $\widehat X$, for both values of $\mu$. The blowup formula then determines the coupling $C\equiv C_{\rm AA}$.

\sss{UV blowup formula.}
To consider a topological theory on $\widehat X$, we extend the $\SO(3)$ bundle $P\to X$ to a bundle $\widehat P\to \widehat X$, with 't Hooft flux
\begin{equation}
    \widehat{\boldsymbol{\mu}}\,=\,\boldsymbol{\mu}\,+\,\mu E~,\qquad \mu\,=\,0~,\,\frac{1}{2}~.
\end{equation}
At the level of the partition function of the UV 5d $\mathcal{N}=1^*$ theory we are considering, the partition functions of the theory placed on the two geometries are related by the following formula:
\begin{equation}\label{UV blowup}
    Z^{\rm nat}_{\widehat{X},\widehat{\boldsymbol{\mu}}}=\mathsf{Y}_\mu^{\rm nat} Z^{\rm nat}_{X,\boldsymbol{\mu}}~,
\end{equation}
with the blowup factor $\mathsf{Y}_\mu^{\rm nat}$ that depends only on the rank and on $\mu$.  
Kuhn, Leigh, and Tanaka~\cite{Kuhn:2022blowup} determined the blowup factor $\mathsf{Y}_\mu^{\rm nat}$ by analysing the corresponding instanton partition functions à la~\cite{Nakajima:2003pg,Nakajima:2005fg,Gottsche:2006,Bonelli:2025bmt}.\footnote{In their work, they have done this for any rank. But here we will specialise their results to the rank $2$ case.} Their result is given by~\cite[Theorem 1.4]{Kuhn:2022blowup}:\footnote{When comparing with~\cite{Kuhn:2022blowup}, we defined $\sfq = e^{2\pi i \uv}\equiv x^4y^2$. Moreover, when comparing with~\cite{Kuhn:2022blowup}, they use the index $k =0,1$ which stands for the first Chern class of the $\U(2)$ lift of the $\SO(3)$ gauge bundle. Therefore, $\mu = \frac{1}{2}k$.}
\bea\label{Y UV}
    \mathsf{Y}_\mu^{\rm nat}(\tau_0,z)\,&=\,\hat{\eta}(\uv)^{-2}\,\sum_{\ell\in\mathbb{Z}+\mu}\sfq^{\ell^2}\,y^{\ell}=\frac{\vartheta_{3-2\mu}(2\uv,z)}{\hat{\eta}(\uv)^2}~, 
\eea
where $\sfq=e^{2\pi i\tn}$ and $y=e^{2\pi i z}$,
and $\mu=0,\frac12$.
Here, $\hat{\eta}$ is the normalised Dedekind $\eta$ function as defined below~\eqref{etaFunc}, and $\jt_j$ are the Jacobi theta functions listed in~\eqref{JTFSsum}. 

The formula~\eqref{Y UV} holds for the generating functions in the natural grading $\sfq^{\,c_2-\frac14c_1^2}$. Since $\chi(\widehat X)=\chi(X)+1$, in the modular grading~\eqref{eq:Zhol} the blowup formula reads $Z^{\rm hol}_{\widehat X,\widehat\bfmu}=\mathsf Y^{\UV}_\mu\,Z^{\rm hol}_{X,\bfmu}$, and similarly for the completions $Z$, with
\be\label{Y UV mod}
\mathsf Y^{\UV}_\mu(\tn,z)\coloneqq \sfq^{-\frac1{12}}\,\mathsf Y^{\rm nat}_\mu(\tn,z)=\frac{\jt_{3-2\mu}(2\tn,z)}{\eta(\tn)^2}~.
\ee
This is the 5d lift of the blowup factor $\jt_{3-2\mu}(2\tn)/\eta(\tn)^2$ of Vafa and Witten for $\nstar$~\cite[Equations~(4.36) and (4.38)]{Vafa:1994tf}.

\sss{IR blowup formula.}
Let us now look at the IR perspective of the blowup process. For instance, the new divisor $E$ supports fluxes of the dynamical $\U(1)$ symmetry and of the background $\U(1)$ symmetries. In particular, the flux vectors $\boldsymbol{k}$ and $\boldsymbol{k}_m$ get extended as follows:
\begin{equation}\label{hatk&hatkA}
    \widehat{\boldsymbol{k}}\,=\,\boldsymbol{k}\,+\,k E~, \qquad \widehat\bfk_m\,=\, \bfk_m\,-\,\frac12  E~,
\end{equation}
where, in the dynamical case, $k\in\BZ+\mu$.
The second follows from~\eqref{Khat}, since for the canonical $\spinc$ structure $\bfk_m=\frac12c_1(\mathfrak s)=-\frac12K$. 
Therefore, 
\begin{align}\label{hatk2&hatkA2}
\widehat{\boldsymbol{k}}^2 = \boldsymbol{k}^2-k^2~, \qquad \widehat\bfk_m^2 = \bfk_m^2-\frac{1}{4}~.
\end{align}
Moreover, we take the extension of the period point to be $\widehat{J} = (J,0)\in {\rm H}^2(\widehat{X},\BR)$. Therefore, for $\boldsymbol{\alpha}\in {\rm H}^2({X},\BZ)$ whose extension is of the form $\widehat{\boldsymbol\alpha} = \boldsymbol{\alpha}\,+\,\alpha E\in {\rm H}^2(\widehat{X},\BZ)$, we have:
\begin{equation}
    \widehat{\boldsymbol{\alpha}}_+\,=\,\boldsymbol{\alpha}_+\,+\,0E~, \qquad   \widehat{\boldsymbol{\alpha}}_-\,=\,\boldsymbol{\alpha}_-\,+\,\alpha E~.
\end{equation}
It is straightforward to see:
\begin{equation}\label{idenI}
    \widehat{\boldsymbol k }_+^2\,=\,\boldsymbol{k}_+^2~, \qquad \widehat{\boldsymbol{k}}_-^2\,=\,\boldsymbol{k}_-^2\,-\,k^2~,
\end{equation}
and, 
\begin{equation}\label{idenII}
    B(\widehat{\boldsymbol{k}}_+, \widehat\bfk_m)\,=\,B(\boldsymbol{k}_+,\bfk_m)~, \qquad B(\widehat{\boldsymbol{k}}_-, \widehat\bfk_m)\,=\,B(\boldsymbol{k}_-,\bfk_m)\,+\,\frac{k}{2}~.
\end{equation}
Additionally, from~\eqref{Khat}, we have:
\begin{equation}
    B(\widehat{\boldsymbol k}, \widehat{K})\,=\,B(\boldsymbol{k},K)\,-\,k~.
\end{equation}

\medskip
\noindent
\textbf{The blowup as an operator insertion.} Following the arguments of Moore and Witten~\cite[Section 6]{Moore:1997pc}, correlation functions on $\widehat X$ are correlation functions on $X$ with an extra operator ${\sf Y}^{\rm IR}_\mu$ inserted, associated with the surface $E$: 
\begin{equation}
\left\langle\mathcal{O}\right\rangle_{\widehat{X},\widehat{\boldsymbol\mu}}\,=\,\left\langle {\sf Y}^{\rm IR}_\mu \,\mathcal{O}\right\rangle_{X,\boldsymbol{\mu}}~.
\end{equation}
In the low-energy limit, we evaluate these correlation functions on the $U$-plane, such that ${\sf Y}^{\rm IR}_\mu$ becomes the quotient of the two integrands,
\be\label{YIR def}
{\sf Y}^{\rm IR}_\mu\coloneqq \frac{\nu_{\widehat X}\,\Psi^{\widehat J}_{\widehat\bfmu}[\widehat X]}{\nu_X\,\Psi^J_{\bfmu}[ X]}~.
\ee
The measure factors $\nu$ are as in~\eqref{measure factor}.
We show now that it is a universal holomorphic function of $\tau$ ({\it i.e.}, independent of $X$). 
From the relations between the topological invariants in~\eqref{topInv} and the extension of the flux $\widehat{\boldsymbol k}_m$~\eqref{hatk&hatkA}, we have:
\begin{equation}
\frac{\nu_{\widehat X}}{\nu_X}=\frac{A^{\chi(\widehat{X})}B^{\sigma(\widehat{X})}C^{\widehat \bfk_m^2}}{A^{\chi({X})}B^{\sigma({X})} C^{\bfk_m^2}} = A B^{-1} C^{-\frac{1}{4}}~.
\end{equation}
By~\eqref{idenI}--\eqref{idenII}, the SN theta series~\eqref{SNtheta} for $\widehat X$ factorises: 
\begin{equation}\label{psihat=psitheta}
     \Psi_{\widehat{\boldsymbol\mu}}^{\widehat J}(\tau,\overline{\tau},v\widehat\bfk_m,\bar v\widehat\bfk_m)\,=\, \Psi_{\boldsymbol\mu}^J(\tau,\overline{\tau},v\bfk_m,\bar v\bfk_m)\,\Theta_\mu(\tau,v)~, 
\end{equation}
with the holomorphic factor from the sum over $k$:
\begin{equation}\label{Theta_mu blwp}
\Theta_\mu(\tau, v)  =  \sum_{k\in\BZ+\mu} q^{k^2} e^{-2\pi i kv}  =  \vartheta_{3-2\mu}(2\tau,v)~.
\end{equation}
These fit precisely in our convention of the Jacobi theta functions in Appendix~\ref{app:modularForms}.
Combining everything,~\eqref{YIR def} becomes
\begin{equation}\label{Y IR}
    {\sf Y}_\mu^{\rm IR} = A B^{-1} C^{-\frac{1}{4}}\vartheta_{3-2\mu}(2\tau,v)~.
\end{equation}

\sss{UV = IR: fixing $C$.} 
We have shown by direct calculation that ${\sf Y}^{\rm IR}_\mu$ is universal, it does not depend on $X$, $\bfmu$ or $J$. It is a holomorphic function on the $U$-plane. The UV factor ${\sf Y}^{\UV}_\mu$ depends on $\tn$ but not on $\tau$ and is therefore a constant on the $U$-plane. Hence, the blowup formula gives
\be\label{YIR-YUV}
\int_{\CF}\big({\sf Y}^{\rm IR}_\mu-{\sf Y}^{\UV}_\mu\big) \nu \Psi^J_{\bfmu} d\tau\wedge d\bar\tau=0~,
\ee
since $Z_{\widehat X}=\int{\sf Y}^{\rm IR}_\mu \nu\Psi$ by~\eqref{YIR def} and ${\sf Y}^\UV_\mu Z_X=\int{\sf Y}^\UV_\mu \nu\Psi$. This holds for all $X$, $\bfmu$ and period points $J$, which give infinitely many independent integrands. Moreover, as in~\cite[Section~6]{Moore:1997pc}, the simple blowup formula without insertions on $E$ also holds with point observables, \ie,  insertions of powers of $U$. For Donaldson invariants this is the statement that the blowup function is $B(x,0)=1$~\cite{Fintushel1996}, and only insertions of the exceptional class change the factor. We expect the same for the K-theoretic version, where the blowup formulas of~\cite{Gottsche:2006} hold for all line bundles pulled back from $X$. Since, as we will see in more detail shortly, the partition functions for $b_2^+=1$ only probe the integrand at $U=\infty$, it cannot be proven from~\eqref{YIR-YUV} that the integrand vanishes pointwise. The difference ${\sf Y}^{\rm IR}-{\sf Y}^{\rm UV}$ is thus a ``null vector'' only in the weak sense. In the following, we assume that the difference vanishes pointwise, and provide more evidence for it in Subsection~\ref{subsec:Wilson}.

That is, we \emph{assume} that ${\sf Y}^{\rm IR}_\mu$ must be independent of $U$ and equal to the UV factor:
\bea\label{YIR = YUV}
{\sf Y}^{\IR}_\mu={\sf Y}^{\UV}_\mu~.
\eea
Note that this uses that the partition functions on $X$ and $\widehat X$ are both given by $U$-plane integrals, without Seiberg--Witten contributions. This holds for the rational surfaces with $K\cdot J<0$ considered in this work.\footnote{For K3 surfaces, as we will see below in Section~\ref{sec:K3}, the partition function does not depend on the flavour coupling $C$. Therefore, we do not need to fix it in the first place for those cases.} 

This identity enables closed-form solutions for both couplings $C$ and $v$, as follows. 
For $\mu=0$ and $1/2$, we obtain by combining~\eqref{Y IR} and~\eqref{Y UV}: 
\bea\label{UV=IR mu0}
A B^{-1} C^{-\frac{1}{4}}  \vartheta_3(2\tau,v) & =  \frac{\vartheta_3(2\tau_0,z)}{{\eta}(\uv)^2}~, \\
A  B^{-1} C^{-\frac{1}{4}} \vartheta_2(2\tau,v) & =  \frac{\vartheta_2(2\tau_0,z)}{{\eta}(\uv)^2}~.
\eea
The ratio of the two relations gives the remarkable result:
\bea\label{v identity 5d}
    \frac{\vartheta_2(2\tau,v)}{\vartheta_3(2\tau,v)} =\frac{\vartheta_2(2\tau_0,z)}{\vartheta_3(2\tau_0,z)}~.
\eea
This identity determines the coupling $v=v(\tau)$ in closed form.\footnote{It can be expressed in terms of the inverse Jacobi elliptic function.} In the 4d limit $\beta\to 0$, we have $z\to 0$ from~\eqref{zvsm}, and the identity becomes:
\bea\label{nstar identity main}
\frac{\jt_2(2\tau,v)}{\jt_3(2\tau,v)}=\frac{\jt_2(2\tn)}{\jt_3(2\tn)}~.
\eea
This identity for 4d $\CN=2^*$  was found experimentally in~\cite[Subsection~2.8]{Manschot:2021qqe}. An analogous argument to~\eqref{YIR = YUV} can be made for 4d $\nstar$, and leads directly to~\eqref{nstar identity main}. 

On the other hand, either of the identities~\eqref{UV=IR mu0} fixes the coupling $C$:
\begin{equation}\label{C blowup}
    C = \left(\frac{A}{B}\right)^4 \eta(\uv)^8\frac{\vartheta_3(2\tau,v)^4}{\vartheta_3(2\uv,z)^4}~.
\end{equation}
Inserting the gravitational couplings~\eqref{A B couplings} together with the CB functions~\eqref{CB functions} gives:
\bea\label{C coupling 5d}
C = \CN \frac{f(\tau,\tn)^{\frac12}  \eta(\tn)^8  \jt_3(2\tau,v)^4}{\eta(\tau)^6  \jt_3(2\tn,z)^4}~,\qquad \CN \coloneqq -i \frac{\alpha_{\rm g}^4 \beta^2}{\beta_{\rm g}^4 \sqrt{M}}~.
\eea
With the couplings $A$, $B$, and $C$ determined in closed form, the integrand~\eqref{U-plane integrand} is well understood, and we can analyse the integral.

\subsection{Further aspects of the \texorpdfstring{$U$}{U}-plane integral}\label{subsec:furtheraspects}

\sss{$U$-plane measure.}
The  $U$-plane integral is~\eqref{U-plane integrand}
\bea
\label{Phi}
\Phi^J_{\bfmu}=K_U\int_{\CF}d\tau\wedge d\bar\tau\;\nu(\tau)\,\Psi^J_{\bfmu}(\tau,\bar\tau,v\bfk_m,\bar v\bfk_m)~.
\eea
The normalisation factor $K_U$ is undetermined, does not depend on $X$, but suffers from an ambiguity~\cite{Moore:2017cmm}. The measure factor $\nu=\frac{da}{d\tau}A^\chi\,B^\sigma\, C^{\bfk_m^2}$~\eqref{measure factor} contains the gravitational $A$ and $B$ coupling and the flavour coupling $C$. Using~\eqref{C blowup}, it evaluates to 
\be\label{eq:nu rational}
\nu\,=\,\frac{da}{d\tau}\,A^{12}\,B^{-8}\,\bigg(\frac{\eta(\tn)^2\,\jt_3(2\tau,v)}{\jt_3(2\tn,z)}\bigg)^{K^2}~.
\ee
The fact that it depends only on $K^2$ is because we fix one topological number through $b_2^+=1$.\footnote{Recall that, in this case we have $\chi = 3+b_2^-$. Since $\chi+\sigma=4$, then, $\sigma = 1-b_2^-$.}

The fundamental domain $\CF$ consists of two copies of the $\Gamma(2)$ domain. The proper definition of this integral requires a regularisation of all non-smooth regions: introducing a cut-off $Y={\rm Im}(\tau)$ for the $\tau\to i\infty$ limit, excluding small disks near the cusps on the ${\rm Im}(\tau)=0$ axis, disks near the singularity $\tau=\tn$, and near the branch points. This has been done carefully in previous work~\cite{Korpas:2019ava,Aspman:2022sfj}, and we simply adopt the results. Before analysing all the potential contributions, we first study the anti-holomorphic dependence.

\subsubsection*{Single-valuedness}
The integrand of~\eqref{Phi} is built from quantities that are multivalued on the $U$-plane. The couplings $\tau$ and $v$ undergo duality transformations around the singular fibres, and $A^\chi$, $B^\sigma$ and $C^{\bm k_m^2}$ involve fractional powers. Being the zero-mode measure of a path integral, the integrand must be a single-valued $(1,1)$-form. We show that this is the case, along the lines of~\cite{Moore:1997pc,Manschot:2021qqe,Kim:2025fpz}.

\sss{Monodromy group.}
The singular fibres on the $U$-plane are the six $I_2$ fibres at $\mathtt U_j^\pm$~\eqref{tU_j}. The fibre at $U=\infty$ is smooth. The branch point $U=0$ is a regular point of the curve: only the coordinate $\tau$ is branched there, $\tau-\tau_{\rm b}\propto U^2$, and all ingredients of the integrand are analytic at $U=0$. Hence, the monodromy group is generated by the loops $\gamma_j^\pm$ around $\mathtt U_j^\pm$, and the product of all six is the loop around $U=\infty$. By~\eqref{Mstring double cover}, $\gamma_j^+$ projects to the loop around $\mathtt u_j$ on the $u$-plane of $\CN=2^*$, and $\gamma_j^-=\boldsymbol{T}(\gamma_j^+)$ under the deck transformation $\boldsymbol{T}:U\mapsto-U$ . With a base point near $U=\infty$, the monodromies act on the periods $(da_D/dU,da/dU)$ and consequently on  $\tau$ by
\begin{equation}\label{eq:monodromies}
  M_1=T^2=\begin{pmatrix}1&2\\0&1\end{pmatrix},\qquad
  M_2=ST^2S^{-1}=\begin{pmatrix}1&0\\-2&1\end{pmatrix},\qquad
  M_3=(TS)T^2(TS)^{-1}=\begin{pmatrix}-1&2\\-2&3\end{pmatrix},
\end{equation}
which generate $\Gamma(2)$. We write $M_j=\left(\begin{smallmatrix}a&b\\c&d\end{smallmatrix}\right)$ below.

\sss{Transformation of the couplings.}
One can show that the function $\vartheta_2(2\tau,v)/\vartheta_3(2\tau,v)$ is invariant under
\begin{equation}\label{eq:vmonodromy}
  (\tau,v)\longmapsto\bigg(\frac{a\tau+b}{c\tau+d}~,~\frac{v+\frac12(c\tau+b)}{c\tau+d}\bigg)~,
\end{equation}
for $M_1$, $M_2$ and $M_3$. Hence,~\eqref{v identity 5d} is preserved by~\eqref{eq:vmonodromy}.

By~\eqref{CB functions}, the couplings are built from $f(\tau,\tau_0)$, $\eta(\tau)$ and, for $C$~\eqref{C coupling 5d}, $\vartheta_3(2\tau,v)$. Along $\gamma_j^+$, we find
\begin{equation}\label{eq:basic monodromies}
\begin{split}
  f^{\frac12}&\mapsto(c\tau+d)\,f^{\frac12}~,\qquad \eta^6\mapsto-(c\tau+d)^3\,\eta^6~,\\
  \vartheta_3(2\tau,v)^4&\mapsto\epsilon_j\,(c\tau+d)^2\,e^{2\pi i\frac{c(v-\frac12)^2}{c\tau+d}}\,\vartheta_3(2\tau,v)^4~,\qquad (\epsilon_1,\epsilon_2,\epsilon_3)=(1,-1,-1)~.
\end{split}
\end{equation}
Since $\Delta\propto\eta^{12}/f^3$ has weight zero, $\log\Delta$ shifts by $2\pi i$ along each $\gamma_j^+$, as for an $I_2$ singularity. This gives
\begin{equation}\label{eq:coupling monodromies}
\begin{split}
  \frac{da}{d\tau}&\mapsto(c\tau+d)^3\,\frac{da}{d\tau}~,\qquad
  A^\chi\mapsto(c\tau+d)^{-\frac\chi2}A^\chi~,\qquad
  B^\sigma\mapsto e^{\frac{2\pi i\sigma}8}\,B^\sigma~,\\
  C^{\bm k_m^2}&\mapsto
  \begin{cases}
    e^{-\pi i\bm k_m^2}\,C^{\bm k_m^2}~, & j=1~,\\
    e^{2\pi i\bm k_m^2\frac{c(v-\frac12)^2}{c\tau+d}}\,C^{\bm k_m^2}~, & j=2,3~.
  \end{cases}
\end{split}
\end{equation}
So $C$ is a Jacobi form of weight zero and index one in $(\tau,v-\frac12)$, as it should be~\cite{Manschot:2021qqe}.

\sss{Transformation of the theta function.}
Along $\gamma_j^+$, we have
\begin{equation}\label{eq:Psi monodromy}
  \Psi^J_{\bm\mu}\mapsto\varepsilon_j(\bm\mu)\,(c\tau+d)^{\frac{b_2}2}(c\bar\tau+d)^2\,e^{-2\pi i\bm k_m^2\frac{c(v-\frac12)^2}{c\tau+d}}\,\Psi^J_{\bm\mu'}~.
\end{equation}
For $j=1$, we have $\bm\mu'=\bm\mu$ and $\varepsilon_1(\bm\mu)=e^{2\pi iB(\bm\mu,K+2\bm k_m)}$. This combines $e^{-4\pi i\bm\mu^2}$ from $\tau\to\tau+2$ with $e^{-4\pi iB(\bm\mu,\bm k_m)}$ from $v\to v+1$, together with the Wu formula. For $\bm k_m\in\frac12K+L$, $\varepsilon_1=1$.
For $j=2,3$, $T^2$ acts on the sectors by the character $e^{-4\pi i\bm\nu^2}=e^{\pi iB(2\bm\nu,K)}$, by the Wu formula. So, $ST^2S^{-1}$ shifts $\bm\mu\to\bm\mu+\frac12K$. The characteristic shift $\frac12c\tau\,\bm k_m$ in~\eqref{eq:vmonodromy}, with $c=-2$, shifts back by $-\bm k_m$. Altogether, $\bm\mu'=\bm\mu+\frac12K-\bm k_m$, and $\varepsilon_{2,3}=e^{-2\pi i\sigma/8}$.

\sss{Result.}
Combining~\eqref{eq:coupling monodromies} and~\eqref{eq:Psi monodromy} with $d\tau\wedge d\bar\tau\mapsto(c\tau+d)^{-2}(c\bar\tau+d)^{-2}d\tau\wedge d\bar\tau$, the weights cancel, since $3-\frac\chi2+\frac{b_2}2-2=0$ for $b_1=0$, and so do the elliptic factors. What remains is
\begin{equation}\label{eq:total monodromy}
  \gamma_1^+:\ e^{\frac{2\pi i\sigma}8-\pi i\bm k_m^2+2\pi iB(\bm\mu,K+2\bm k_m)}~,\qquad
  \gamma_{2,3}^+:\ \Psi^J_{\bm\mu}\to\Psi^J_{\bm\mu+\frac12K-\bm k_m}~.
\end{equation}

The first is the phase of~\cite[Equation~(4.37)]{Manschot:2021qqe}. Assuming the twist condition~\eqref{eq:twistcondition}, it is straightforward to show that the full integrand is invariant under all monodromies. For $\gamma_1^+$, use $\bm k_m^2=\frac14K^2+2\ell$ from~\eqref{ell}, together with $K^2=2\chi+3\sigma$ and $\chi+\sigma=4\chi_{\rm h}$, which gives 1. For $\gamma_{2,3}^+$ this is clear from the fact that the sum in~\eqref{SNtheta} runs over $L+\bm\mu$. We have thus shown that the twist condition~\eqref{eq:twistcondition} gives a single-valued integrand.

\sss{Deck transformation.}
Under $\boldsymbol{T}$, $\tau$ is invariant, $v\mapsto-v$, and $da/d\tau\mapsto-da/d\tau$ through the factor $U^{-1}$, while $f$, $\eta$, $\Delta$, $dU/da$ and $C$ are invariant. Since $\bm\mu\equiv-\bm\mu$ mod $L$, $\Psi^J_{\bm\mu}$ is odd in $v$, and the integrand is invariant for every $\bm\mu$. The loops $\gamma_j^-$ therefore give the same monodromies as $\gamma_j^+$, and the loop around $U=\infty$ is trivial, consistent with the smooth fibre there. In pure 5d SYM, the integrand is odd under $U\mapsto-U$ whenever $B(2\bm\mu,w_2(X))$ is odd~\cite[Equation~(5.35)]{Kim:2025fpz}. No such sign arises here, because the flux-dependent phase $e^{\pi iB(\bm k,K)}$ is absent for $\mathcal N=1^*$ as discussed around~\eqref{measure}. This is the infrared counterpart of the instanton condition~\eqref{eq:instantoncondition}, which holds automatically for $\bm k^{(\rm I)}=0$. In particular, it implies that the two sheets contribute equally to each $Z^J_{\bm\mu}$, and the choice of global form only enters through the sum~\eqref{eq:ZSO3}.

\sss{Wall-crossing formula.}
For two period points $J$ and $J'$, the theta series~\eqref{SNtheta} differ by a total derivative,
\begin{equation}
  \Psi^J_{\bm\mu}-\Psi^{J'}_{\bm\mu}=\partial_{\bar\tau}\widehat\Theta^{J,J'}_{\bm\mu}~,
\end{equation}
where $\widehat\Theta^{J,J'}_{\bm\mu}$ is the completion of an indefinite theta
series~\cite{Gottsche:1996aoa,ZwegersThesis,Manschot:2021qqe}. Hence
$\widehat G^J_{\bm\mu}=\widehat G^{J'}_{\bm\mu}+\widehat\Theta^{J,J'}_{\bm\mu}$. At $v=z$, one has
$e^{-4\pi iB(\bm k,z\bm k_m)}=y^{B(\bm k,K)}$, and the holomorphic part of $\widehat\Theta^{J,J'}_{\bm\mu}$ is
\begin{equation}\label{eq:WC}
  \Theta^{J,J'}_{\bm\mu}(\tau_0,z)=\frac12\sum_{\bm k\in L+\bm\mu}
  \big[{\rm sgn}\,B(\bm k,J)-{\rm sgn}\,B(\bm k,J')\big]\,y^{B(\bm k,K)}\,\sfq^{-\bm k^2}~,
\end{equation}
with ${\rm sgn}(0)=0$.

\subsection{Seiberg--Witten contributions}
\label{sec:SWcontr}
We have described in detail the $U$-plane integral $\Phi_\bfmu^J$ for our theory of interest. In general, there is also a Seiberg--Witten contribution $Z_\SW$, and the total partition function reads:
\bea
Z_\bfmu^J=\Phi_\bfmu^J +Z_\SW~.
\eea
The SW contribution contains a sum over the Seiberg--Witten invariants $\SW(c)$, which are metric-dependent for $b_2^+=1$. For $b_2^+>1$, they are metric-independent, and the $U$-plane integral vanishes. In the 4d case,
the Seiberg--Witten contribution has been determined for various rank-one theories in previous work, and it contains universal ($X$-independent) contributions~\cite{Moore:1997pc,Manschot:2021qqe,Aspman:2023ate}. For 5d $\CN=1^*$ on a circle, it consists of contributions from the six singularities $\mathtt U_j^\pm$ in~\eqref{tU_j}. Since these are $I_2$ singularities and the general formula~\cite{Moore:1997pc} is established for $I_1$ singularities, the analysis needs to be adjusted slightly.

\sss{Contribution from singularities.}
Since the two sheets of the double cover contribute equally, we consider the singularities $\mathtt U_j^+$ on the first sheet. Near $\mathtt U_j^+$, the local coupling
$\tau_{{\rm D},j}$ is defined by
\begin{equation}\label{cusps}
  \tau=\tau_{{\rm D},1}~,\qquad \tau=-1/\tau_{{\rm D},2}~,\qquad \tau=1-1/\tau_{{\rm D},3}~,
\end{equation}
and $\qq_{{\rm D},j}=e^{2\pi i\tau_{{\rm D},j}}$. For a modular form $f$ of weight $k$, its dual is $f_{\rm D}(\tau_{{\rm D},1})=f(\tau)$ for $j=1$, and $f_{\rm D}(\tau_{{\rm D},j})=\tau_{{\rm D},j}^{-k}f(\tau)$ for $j=2,3$. Since
$\mathtt U_j$ is an $I_2$ singularity, the Coulomb branch parameter is a series in $\qq_{{\rm D},j}^{1/2}$,
\begin{equation}\label{eq:UD local}
  U_{{\rm D},j}(\tau_{{\rm D},j})=\mathtt U_j+\mathtt m_j\,\qq_{{\rm D},j}^{1/2}+\mathcal O(\qq_{{\rm D},j})~,
\end{equation}
and we denote the leading coefficient of the dual period by
\begin{equation}\label{eq:tx}
  \mathtt x_j:=\Big(\frac{da}{dU}\Big)_{\rm D}(\tau_{{\rm D},j})\Big|_{\qq_{{\rm D},j}^0}~.
\end{equation}

Near $\mathtt U_j$, $a_{\rm D}\simeq\mathtt x_j\,(U-\mathtt U_j)$ and $\Delta\simeq\Delta'(\mathtt U_j)\,(U-\mathtt U_j)$. For an
$I_n$ singularity, where $a_{\rm D}\propto\qq_{\rm D}^{1/n}$, the gravitational couplings in the dual frame give the
contribution\footnote{This is a small adjustment of the argument of~\cite{Moore:1997pc}, which is done more rigorously in~\cite{Manschot:2021qqe}.}
\begin{equation}\label{contr I_n}
  \lim_{a_{\rm D}\to0}\left(\frac{dU}{da_{\rm D}}\right)^{\frac\chi2}\left(\frac{\Delta}{a_{\rm D}}\right)^{\frac\sigma8}
  \left(\frac{a_{\rm D}}{\qq_{\rm D}^{1/n}}\right)^{\frac{K^2}8}~.
\end{equation}
Here and in the following, we assume that $X$ is of Seiberg--Witten simple type.
For an $I_1$ singularity, as for topological SQCD, $\Delta\propto\eta(\tau_{\rm D})^{24}(dU/da)_{\rm D}^{12}$ with
$\eta(\tau_{\rm D})^{24}\simeq\qq_{\rm D}$. Hence, $\Delta'(\mathtt U_j)^{-1}\propto\mathtt m_j\mathtt x_j^{12}$, and~\eqref{contr I_n}
becomes $(\mathtt m_j\mathtt x_j^7)^{\chi_h}\mathtt x_j^{-K^2}$~\cite[Equations (2.36)--(2.37)]{Furrer:2026byd}. For the $I_2$
singularities here, the physical discriminant~\eqref{Delta RAM} still has a simple zero, but now
$\Delta^2\propto\eta(\tau_{\rm D})^{24}(dU/da)_{\rm D}^{12}$ by~\eqref{CB functions}. Hence,
$\Delta'(\mathtt U_j)^{-1}\propto\mathtt m_j\mathtt x_j^{6}$, and we use simple type $c^2=K^2$ for the basic classes. 

The flavour couplings $C$ and $v$ become functions $\tC_j$ and $\tv_j$ at the singularities, where the latter appears in exponentiated form $\tD_j\equiv e^{-\pi i \tv_j}$. These are obtained by modular transformation of the Coulomb branch functions $C$ and $v$ and may require multiplicative regularisation as the couplings above.\footnote{We only study this formula below for $\bfk_m=0$ where the couplings drop out, and  postpone the precise definition to future work.}
The full contribution from a singularity $\tU_j$ is then the gravitational coupling~\eqref{contr I_n} together with a signed sum over infrared $\spinc$ structures, which couple to the flavour background:
\begin{equation}\label{eq:ZSWj}
  Z_{{\rm SW},j}^{\bm\mu}=\mathcal N\,c_j^{-1}\big(\alpha_{\rm g}^{12}\beta_{\rm g}^{-8}\,\mathtt m_j\mathtt x_j\big)^{\chi_h}
  \big(\alpha_{\rm g}^{-1}\beta_{\rm g}\,\mathtt x_j^{-1/4}\big)^{K^2}\,\tC_j^{\,\bm k_m^2}
  \sum_c{\rm SW}(c)\,\epsilon_j(\bm\mu,c)\, \tD_j^{B(c,\bm k_m)}~.
\end{equation}
The normalisation factor $\CN$ is fixed by comparison with mathematical results. Each term is weighted by a factor $c_j^{-1}$. These originate from the $S$-transformations of the theta series. We conjecture that they are $c_j=(1,2^{b_2/2},2^{b_2/2})$, which agree with $S$-duality and the unrefined limit $\beta\to 0$. The phase $\epsilon_j(\bm\mu,c)$ is obtained by a careful analysis in the local frames. 

The full partition function for $b_2^+>1$ is then the sum of the contributions~\eqref{eq:ZSWj} over all singularities $\tU_j^\pm$. Since $b_2^+>1$, it does not depend on
$J$:
\bea\label{ZSW sum}
Z_\bfmu^X=\sum_{j=1}^3\sum_\pm Z_{\SW,j}^{\bfmu}~.
\eea
We evaluate this sum in detail for K3 surfaces in Section~\ref{sec:K3}.

\sss{Instanton and monopole branches.}
The three types of singularities divide the contributions according to the two branches of Section~\ref{sec:moduli spaces}. The partition function can accordingly be split as\footnote{See~\cite{FMM:future} for a recent discussion of these branches in 4d.}
\bea
Z=Z^{\rm i}+Z^{\rm r}~.
\eea

In the UV, the monopole branch consists of reducible connections. In the IR, this corresponds to the hypermultiplet that becomes massless at $\tU_1^\pm$. The instanton branch on the other hand localises onto the $U$-plane integral and onto the singularities $\tU_2^\pm$ and $\tU_3^\pm$, where a monopole and a dyon become massless. Consistently, in the limit where the adjoint hypermultiplet decouples, $\mathtt U_1^\pm$ moves off to $U=\infty$, while $\mathtt U_2^\pm$ and $\mathtt U_3^\pm$ become the monopole and dyon points of pure SYM, whose theory has only the instanton branch.
 In the IR, all three types of singularities give Seiberg--Witten contributions, and they are exchanged by the modular transformations of $\tau_0$, see~\eqref{eq:tauomega}.\footnote{The split into branches is therefore not duality invariant, as in~\cite{Manschot:2021qqe}.} We thus propose:
 \bea
 Z^{\rm i}&=\Phi_\bfmu^J+\sum_\pm\sum_{j=2}^3 Z_{\SW,j,\pm}~, \\
 Z^{\rm r}&=\sum_\pm Z_{\SW,1,\pm}
 \eea

\section{Rational surfaces and refined VW invariants}
\label{sec:rational}

Let $X$ be a rational surface with $b_2^+=1$. Every rational surface is obtained by blowing up a minimal one, which is either $\mathbb P^2$, or a Hirzebruch surface $\mathbb F_n$ with $n\neq 1$.\footnote{$\mathbb F_1={\rm Bl}_{\rm pt}\mathbb P^2$ is rational but not minimal.}
Up to diffeomorphism, there are two families: $\mathbb F_{2n}\simeq \mathbb F_0=\mathbb P^1\times \mathbb P^1$ has the even lattice $L\cong\left(\begin{smallmatrix}0&1\\1&0\end{smallmatrix}\right)$ (This case is treated in more detail in the next section). All other rational surfaces are diffeomorphic to $\mathbb P^2\#_{b_2^-}\overline{\mathbb P}^2$,
with odd lattice $\langle1\rangle\oplus b_2^-\langle-1\rangle$. This family includes $\mathbb F_{2n+1}\simeq\mathbb F_1=\mathrm{Bl}_{\rm pt}\mathbb P^2$, the del Pezzo surfaces ${\rm dP}_n=\mathrm{Bl}_n\mathbb P^2$ with $n\le8$ (where ${\rm dP}_1=\mathbb F_1$), and for $b_2^-\ge9$ non-Fano blowups such as the rational elliptic surface. 

We let $H$ be the pullback of the hyperplane class of $\mathbb P^2$ to $X$ through the blowdown map, and $K$ is the canonical class on $X$. We have $\chi+\sigma=4$ and $K^2=9-b_2^-$. We set $\bfk_m=-\frac12K$, such that $\bfk_m^2=\frac14K^2$, that is,  $\ell=0$~\eqref{ell}.

\subsection{Setting up the \texorpdfstring{$U$}{U}-plane integral}

\subsubsection*{Factorisation of the theta series}
We choose a basis $H,E_1,\dots,E_{b_2^-}$ of the odd lattice
$L\cong\langle1\rangle\oplus b_2^-\langle-1\rangle$, with $H^2=1$ and $E_i^2=-1$, so that
$K=-3H+\sum_iE_i$ and $\bm k_m=\frac32H-\frac12\sum_iE_i$. We take the period point $J=H$ and write
\begin{equation}
  \bm k=k_0H+\sum_ik_iE_i~,\qquad \bm\mu=\mu_0H+\sum_i\mu_iE_i~,\qquad
  k_0\in\mathbb Z+\mu_0~,\quad k_i\in\mathbb Z+\mu_i~,
\end{equation}
so that $\bm k_+=k_0H$ and $\bm k_-=\sum_ik_iE_i$. The theta
series~\eqref{SNtheta} then factorises~\cite{Korpas:2019cwg}:
\begin{equation}\label{Psi factor}
  \Psi^H_{\bm\mu}(\tau,\bar\tau,v\bm k_m,\bar v\bm k_m)
  =\Psi_{\mu_0}(\tau,\bar\tau,\rho,\bar\rho)\prod_{i=1}^{b_2^-}\vartheta_{3-2\mu_i}(2\tau,v)~,
  \qquad \rho=\tfrac32v~.
\end{equation}
Each $E_i$ spans a negative definite direction. Its flux sum is holomorphic, and it is the
factor~\eqref{Theta_mu blwp} of the blowup formula. The positive definite direction $H$
gives the theta series of $\mathbb P^2$, with elliptic variable $\rho=(\bm k_m\cdot H)\,v$,
\begin{equation}\label{Psi P2}
  \Psi_{\mu_0}(\tau,\bar\tau,\rho,\bar\rho)
  =e^{-4\pi{\rm Im}(\tau)b^2}\sum_{k\in\mathbb Z+\mu_0}
  \partial_{\bar\tau}\Big(\sqrt{4{\rm Im}(\tau)}\,(k+b)\Big)\,\bar q^{\,k^2}e^{-4\pi ik\bar\rho}~,
  \qquad b=\frac{{\rm Im}(\rho)}{{\rm Im}(\tau)}~.
\end{equation}

\subsubsection*{Anti-derivative}
The theta series~\eqref{Psi factor} is a total $\bar\tau$-derivative,
\begin{equation}\label{GH}
  \Psi^H_{\bm\mu}=\partial_{\bar\tau}\widehat G^H_{\bm\mu}~,\qquad
  \widehat G^H_{\bm\mu}(\tau,\bar\tau,v,\bar v)
  =\widehat G_{\mu_0}(\tau,\bar\tau,v,\bar v)\prod_{i=1}^{b_2^-}\vartheta_{3-2\mu_i}(2\tau,v)~,
\end{equation}
where $\Psi_{\mu_0}=\partial_{\bar\tau}\widehat G_{\mu_0}$, and the holomorphic factors pass through the
derivative. Here and below, $\partial_{\bar\tau}$ also acts on $\bar v(\bar\tau)$. Anti-derivatives
of this type were constructed in~\cite{Korpas:2019cwg,Manschot:2021qqe}. $\widehat G_{\mu_0}$ is a
completed Appell--Lerch sum~\cite{ZwegersThesis,zagier2009,Bringmann2015}. A natural candidate
is~\cite[Equation~(6.9)]{Manschot:2021qqe}
\begin{equation}\label{eq:Fhat}
  \widehat F_{\mu_0}(\tau,\bar\tau,\rho,\bar\rho)=F_{\mu_0}(\tau,\rho)
  -\frac12\sum_{k\in\mathbb Z+\mu_0}\Big[{\rm sgn}(k)-E\big(\sqrt{4{\rm Im}(\tau)}\,(k+b)\big)\Big]
  q^{-k^2}e^{-4\pi ik\rho}~,
\end{equation}
with $E(t):=2\int_0^te^{-\pi u^2}du$. The second term is the non-holomorphic completion of the
Appell--Lerch sums
\begin{equation}\label{eq:F}
  F_0(\tau,\rho):=\frac12-\frac1{\vartheta_4(2\tau)}\sum_{n\in\mathbb Z}
  \frac{(-1)^nq^{n^2}}{1+e^{4\pi i\rho}q^{2n}}~,\qquad
  F_{\frac12}(\tau,\rho):=-\frac{e^{2\pi i\rho}}{\vartheta_4(2\tau)}\sum_{n\in\mathbb Z}
  \frac{(-1)^nq^{n^2-\frac14}}{1+e^{4\pi i\rho}q^{2n-1}}~.
\end{equation}
Using $\partial_{\bar\tau}E(t)=2e^{-\pi t^2}\partial_{\bar\tau}t$, one finds
$\partial_{\bar\tau}\widehat F_{\mu_0}=\Psi_{\mu_0}$. However, $F_{\mu_0}(\tau,\frac32v)$ has poles where
$\vartheta_2(2\tau,3v)=0$ for $\mu_0=0$, and where $\vartheta_3(2\tau,3v)=0$ for $\mu_0=\frac12$. The
coupling $v(\tau)$ can reach these points, which would give spurious interior contributions. One
therefore adds meromorphic Jacobi forms $D_{\mu_0}$ which remove these poles and leave the completion
unchanged~\cite[Equations~(6.18)--(6.19)]{Manschot:2021qqe}:
\begin{equation}\label{eq:Ghat}
  \widehat G_{\mu_0}(\tau,\bar\tau,v,\bar v)
  =\widehat F_{\mu_0}\big(\tau,\bar\tau,\tfrac32v,\tfrac32\bar v\big)+D_{\mu_0}(\tau,v)~,
\end{equation}
with
\begin{equation}\label{eq:D}
\begin{split}
  D_0(\tau,v)&:=\frac{i\,\eta(2\tau)^3\,\vartheta_1(2\tau,2v)\,\vartheta_3(2\tau,v)}
  {\vartheta_2(2\tau,3v)\,\vartheta_4(2\tau)\,\vartheta_4(2\tau,2v)\,\vartheta_2(2\tau,v)}~,\\
  D_{\frac12}(\tau,v)&:=\frac{i\,\eta(2\tau)^3\,\vartheta_1(2\tau,2v)\,\vartheta_2(2\tau,v)}
  {\vartheta_3(2\tau,3v)\,\vartheta_4(2\tau)\,\vartheta_4(2\tau,2v)\,\vartheta_3(2\tau,v)}~.
\end{split}
\end{equation}
Since $D_{\mu_0}$ does not depend on $\bar\tau$, still $\partial_{\bar\tau}\widehat G_{\mu_0}=\Psi_{\mu_0}$.
The holomorphic part $G_{\mu_0}=F_{\mu_0}(\tau,\frac32v)+D_{\mu_0}(\tau,v)$ simplifies
to~\cite[Equation~(6.20)]{Manschot:2021qqe}
\begin{equation}\label{eq:G}
\begin{split}
  G_0(\tau,v)&=\frac12+\frac{q^{-\frac34}e^{-5\pi iv}}{\vartheta_2(2\tau,v)}\sum_{n\in\mathbb Z}
  \frac{q^{n^2+n}e^{2\pi inv}}{1-e^{-4\pi iv}q^{2n-1}}~,\\
  G_{\frac12}(\tau,v)&=\frac{q^{-\frac14}e^{-3\pi iv}}{\vartheta_3(2\tau,v)}\sum_{n\in\mathbb Z}
  \frac{q^{n^2}e^{2\pi inv}}{1-e^{-4\pi iv}q^{2n-1}}~.
\end{split}
\end{equation}

\sss{Regularity on the $U$-plane.}
$G_{\mu_0}$ has poles only where $\vartheta_2(2\tau,v)=0$, where $\vartheta_3(2\tau,v)=0$, or at
$v=(n-\frac12)\tau+\frac m2$ with $m,n\in\mathbb Z$. At these points, the ratio
$\vartheta_2(2\tau,v)/\vartheta_3(2\tau,v)$ takes one of the values $0,\infty,\pm1,\pm i$,
independently of $\tau$. On the $U$-plane, this ratio is fixed to $\vartheta_2(2\tau_0,z)/\vartheta_3(2\tau_0,z)$
by~\eqref{v identity 5d}, which for generic $z$ is none of these values. Hence,
$\widehat G^H_{\bm\mu}$ is regular on the $U$-plane.

\subsubsection*{Stokes' theorem and contributions}
Since $\nu$ is holomorphic, the integrand is exact:
\begin{equation}\label{eq:exact}
  d\tau\wedge d\bar\tau\;\nu\,\Psi^H_{\bm\mu}=-\,d\big(\nu\,\widehat G^H_{\bm\mu}\,d\tau\big)~.
\end{equation}
By the invariance under $U\mapsto-U$, we may integrate over one copy of the fundamental domain
$\mathcal F_{\Gamma(2)}$ and multiply by two. We regularise the domain as
in~\cite[Subsection~4.9]{Manschot:2021qqe},~\cite[Subsection~5.5]{Kim:2025fpz}
and~\cite{Korpas:2019ava,Aspman:2022sfj}: near each cusp we cut off at ${\rm Im}\,\tau_j=Y$, in terms of
the local couplings $\tau_1=\tau$, $\tau_2=-1/\tau$ and $\tau_3=-1/(\tau-1)$, and we remove disks of radius
$\varepsilon$ around $\tau_0$ and $\tau_{\rm b}$. Stokes' theorem turns the integral into
$-\oint\nu\,\widehat G^H_{\bm\mu}\,d\tau$ over the boundary, oriented with the interior on the left. There
are four kinds of boundary components~\cite{Moore:1997pc,Aspman:2022sfj}:
\begin{itemize}
\item \emph{Edges.} The edges of $\mathcal F_{\Gamma(2)}$ are identified pairwise by $T^2$, $ST^2S$ and
  $(TS)T^2(TS)^{-1}$. Their contributions cancel if the one-form $\nu\,\widehat G^H_{\bm\mu}\,d\tau$ is
  invariant under these maps; single-valuedness of the integrand is not sufficient. This fixes the
  ambiguity $\widehat G\to\widehat G+h(\tau,v)$ by a holomorphic
  function~\cite[Subsection~4.10]{Manschot:2021qqe}. The anti-derivative~\eqref{eq:Ghat} satisfies the
  condition: $\widehat F_{\mu_0}$ transforms as in~\cite[Equations~(6.11)--(6.13)]{Manschot:2021qqe}, and so
  do the Jacobi forms $D_{\mu_0}$. Moreover, $\nu\,\widehat G^H_{\bm\mu}$ is invariant under $U\mapsto-U$,
  so the two sheets glue consistently across the cut $[\tau_{\rm b},\tau_0]$.
\item \emph{Cusps} $\tau_j\to i\infty$. Each cusp of $\Gamma(2)$ has width $w_j=2$, so local expansions run
  over powers of $q_j^{1/2}$, with $q_j=e^{2\pi i\tau_j}$. The cut-off curve ${\rm Im}\,\tau_j=Y$ contributes
  \begin{equation}
    \int_x^{x+2}d\tau_j\,K_U\,\nu\,\widehat G^H_{\bm\mu}\,\frac{d\tau}{d\tau_j}
    \ \xrightarrow{\;Y\to\infty\;}\ w_j\,d_j(0)~,
  \end{equation}
  where $d_j(0)$ is the $q_j^0$ coefficient of the limit ${\rm Im}\,\tau_j\to\infty$ of
  $K_U\,\nu\,\widehat G^H_{\bm\mu}\,d\tau/d\tau_j$. This limit is the holomorphic part plus the terms of the
  completion~\eqref{eq:Fhat} for which $E\big(\sqrt{2{\rm Im}(\tau)}(k+b)\big)\to{\rm sgn}(k+b)\neq{\rm sgn}(k)$.
  These terms are holomorphic too, since $b$ has a finite limit at the cusp. Negative powers of $q_j$
  integrate to zero with the regularisation of~\cite[Equation~(4.80)]{Manschot:2021qqe}
  and~\cite[Equations~(5.45)--(5.48)]{Kim:2025fpz}.
\item \emph{The interior point $\tau_0$} ($U=\infty$). Here, $\nu$ has a pole. With $s=-\pi i(\tau-\tau_0)$,
  \ie,  $d\tau=\frac i\pi\,ds$, the small circle contributes $-2\,d_s(-1,0)$, where $d_s(-1,0)$ is the
  coefficient of $s^{-1}\bar s^0$ in $K_U\,\nu\,\widehat G^H_{\bm\mu}$.\footnote{Alternatively, a small circle
  around $U=\infty$ is a circle around $s=0$ with winding number 2, since $s\propto U^{-2}$.}
\item \emph{The branch point $\tau_{\rm b}$} ($U=0$). Likewise, with $t=-\pi i(\tau-\tau_{\rm b})$, it contributes
  $-2\,d_{\rm b}(-1,0)$.
\end{itemize}
There are no elliptic points, since $\Gamma(2)$ is torsion-free. Altogether, with a factor of two for
the two sheets,
\begin{equation}\label{u-plane contributions}
  \Phi^J_{\bm\mu}=2\left[\sum_{j=1}^3w_j\,d_j(0)-2\,d_s(-1,0)-2\,d_{\rm b}(-1,0)\right]~.
\end{equation}

\subsubsection*{Vanishing of cusps and branch points}
We now show that $d_j(0)=d_{\rm b}(-1,0)=0$, so that only $U=\infty$ contributes. For $b_2^+>1$, this question does not arise, since the $U$-plane integral vanishes and only the contributions of the singularities remain, see Subsection~\ref{sec:SWcontr}. For the odd lattices, we take $J=H$. The chamber $J=-K$ of $\mathbb F_1$ is discussed at the end. $\mathbb F_0$ is not a blowup of $\mathbb P^2$, but we obtain it from ${\rm dP}_2$ with the blowup and wall-crossing formulas in Subsection~\ref{sec:evenlattices}, so it needs no separate analysis. Three observations make our claim straightforward:

\emph{(i) Reduction to $\mathbb P^2$.} By~\eqref{eq:nu rational}
and~\eqref{GH}, each exceptional class $E_i$ contributes to
$\nu\,\widehat G^H_{\bm\mu}$ the factor
\begin{equation}
  \frac{\vartheta_3(2\tau_0,z)}{\eta(\tau_0)^2\,\vartheta_3(2\tau,v)}\;
  \vartheta_{3-2\mu_i}(2\tau,v)
  \,=\,\frac{\vartheta_{3-2\mu_i}(2\tau_0,z)}{\eta(\tau_0)^2}
  \,=\,\mathsf Y_{\mu_i}^{\rm UV}~,
\end{equation}
where we used~\eqref{v identity 5d} for $\mu_i=\tfrac12$. Hence, \emph{exactly} on the $U$-plane,
\begin{equation}\label{eq:reduceP2}
  \big[\nu\,\widehat G^H_{\bm\mu}\big]_{X}\,=\,
  \Big(\prod_{i=1}^{b_2^-}\mathsf Y_{\mu_i}^{\rm UV}\Big)\,
  \big[\nu\,\widehat G_{\mu_0}\big]_{\mathbb P^2}~.
\end{equation}
Every boundary contribution for $X$ is therefore a constant multiple of the corresponding one for $\mathbb P^2$. This is also why the blowup formula
holds automatically. It suffices to show $d_j(0)=d_{\rm b}(-1,0)=0$ for $X=\mathbb P^2$, for which $\nu\propto\vartheta_3(2\tau,v)^9/\big(f(\tau,\tau_0)\,f(\tau,\tau_{\rm b})^{1/2}\big)$.

\emph{(ii) Cusps.} Near $\mathtt U_j^\pm$ the integrand has the same local form
as that of $\mathcal N=2^*$ near $\mathtt u_j$, so the power counting of~\cite[Subsection~6.4]{Manschot:2021qqe} applies. Consider first
$\tau\to i\infty$:
\begin{itemize}
\item $\vartheta_3(2\tau,v)\to1$, so $\nu$ tends to a constant by~\eqref{eq:nu rational}. This is not obvious from~\eqref{measure factor}, since $C\sim q^{-1/4}$ diverges at this cusp. By~\eqref{C blowup}, $C^{\bm k_m^2}=C^{K^2/4}$ combines with $A^\chi B^\sigma$ into $A^{12}B^{-8}$ times a finite factor, and in $\frac{da}{d\tau}A^{12}B^{-8}$ the divergence $B^{-8}\propto\Delta^{-1}\sim q^{-1/2}$ cancels against $dU/d\tau\sim q^{1/2}$;
\item $G_0\to\mp\frac12$, while $G_{1/2}=\mathcal O(q^{1/2})$;
\item since $b\to\pm\frac34$, the completion contributes $\pm\frac12$ (the
  term $k=0$ for $\mu_0=0$) and a term of order $q^{1/2}$ (the term
  $k=\mp\frac12$ for $\mu_0=\frac12$).
\end{itemize}
The constants cancel, and $\nu\,\widehat G_{\mu_0}=\mathcal O(q^{1/2})$, so
$d_1(0)=0$. At the cusps $\tau\to0,1$ one uses the $S$-transformations
of $G_\mu$ and finds again a leading power
$q_j^{1/2}$. Hence, $d_j(0)=0$ for $j=1,2,3$, on both sheets.

\emph{(iii) Branch point.} Near $\tau_{\rm b}$ we have $\nu\propto t^{-1/2}$
and $v=\mathcal O(t^{1/2})$, while $\widehat G_{\mu_0}$ is odd under
$(v,\bar v)\mapsto(-v,-\bar v)$. This holds for $\widehat F_{\mu_0}$ and for
$D_{\mu_0}$. Thus, $\nu\,\widehat G_{\mu_0}$ is bounded at $\tau_{\rm b}$, and
$d_{\rm b}(-1,0)=0$. See also the argument in~\cite[Subsection~9.3]{Aspman:2023ate}.

Consequently, only $\tau_0$ contributes and~\eqref{u-plane contributions} reduces
to
\begin{equation}
    \Phi_{\bfmu}^J\,=\,-\,4\,d_s(-1,0)~.
\end{equation}
We are thus left with a residue calculation of the integrand at $\tau=\tn$.

\sss{The residue at $U=\infty$.}
We expand the integrand in $s=-\pi i(\tau-\tau_0)$. The series of $v$ follows
from~\eqref{v identity 5d}, that of $C$ from~\eqref{C coupling 5d}, and the
Coulomb branch functions~\eqref{CB functions} follow from $f(\tau,\tau_0)=16\,\eta(\tau_0)^{12}s+\CO(s^2)$
and $u=\frac{m^2}{4s}+\CO(1)$, with $u$ the 4d $\nstar$ coordinate as in~\eqref{Mstring double cover}:
\begin{equation}
\begin{aligned}
  U&=i\sqrt M\,s^{-\frac12}+\CO(s^{\frac12})~, &
  \frac{dU}{d\tau}&=-\frac{\pi\sqrt M}{2}\,s^{-\frac32}+\CO(s^{-\frac12})~, &
  \frac{da}{dU}&=\frac{i}{2\beta\sqrt M}\,s^{\frac12}+\CO(s^{\frac32})~,\\
  \Delta&=-M^3s^{-3}+\CO(s^{-2})~, &
  \frac{da}{d\tau}&=-\frac{\pi i}{4\beta}\,s^{-1}+\CO(s^0)~, &
  v&=z+\CO(s)~,\\
  C&=4{\cal N}\,\eta(\tau_0)^8\,s^{\frac12}+\CO(s^{\frac32})~,
\end{aligned}
\end{equation}
with $\cal N$ as in~\eqref{C coupling 5d}. Inserting these in~\eqref{eq:nu rational}, all
dependence on $M$ cancels, and
\begin{equation}\label{nu*}
  \nu=\frac{\nu_*}{s}+\CO(s^0)~,\qquad
  \nu_*=-16\pi i\,\beta^5\alpha_{\rm g}^{12}\beta_{\rm g}^{-8}\,\eta(\tau_0)^{2K^2}~.
\end{equation}

For general $\ell$, the extra factor $C^{2\ell}$ gives $\nu\propto s^{\ell-1}$. Hence, there is no
contribution for $\ell>0$, while, for $\ell<0$, higher Taylor coefficients of $\widehat G$ are needed. For
$\ell=0$ and generic $z$, $\widehat G^J_{\bm\mu}$ is smooth at $(\tau_0,z)$, so that
$d_s(-1,0)=K_U\nu_*\,\widehat G^J_{\bm\mu}(\tau_0,z)$, where $\widehat G^J_{\bm\mu}(\tau_0,z)$ denotes the completed
function at $\tau=\tau_0$, $v=z$. Therefore
\begin{equation}\label{Phi kappa}
  \Phi^J_{\bm\mu}(X)=-4K_U\nu_*\,\widehat G^J_{\bm\mu}(\tau_0,z)
  =\kappa(\tau_0,z)\,\eta(\tau_0)^{2K^2}\,\widehat G^J_{\bm\mu}(\tau_0,z)~,\qquad
  \kappa=64\pi i\,K_U\beta^5\alpha_{\rm g}^{12}\beta_{\rm g}^{-8}~.
\end{equation}
Comparing with the four-dimensional $\mathcal N=2^*$ theory: there,
$\nu\propto s^{-3/2}$ and $\widehat G\propto s^{1/2}$, and the residue picks $\partial_v\widehat G|_{v=0}$. In five
dimensions, the mass $z$ keeps $v$ finite as $\tau\to\tau_0$, $\nu$ has a simple pole, and the residue is
the Appell-type function itself, evaluated at the mass.

The blowup formula is automatic. Under $X\to\widehat X$, $K^2\to K^2-1$
by~\eqref{topInv}, and~\eqref{GH} gains a factor $\vartheta_{3-2\mu}(2\tau_0,z)$. As a result,
$\Phi(\widehat X)/\Phi(X)=\vartheta_{3-2\mu}(2\tau_0,z)/\eta(\tau_0)^2=\mathsf Y^{\rm UV}_\mu$, the blowup
factor~\eqref{Y UV mod} in the modular grading, as anticipated
in~\eqref{eq:reduceP2}.

\sss{Normalisation.}
The function $\kappa$ does not depend on $X$ or $\bm\mu$. We fix it on $\mathbb P^2$, where $K^2=9$. The
holomorphic part of~\eqref{Phi kappa} must be the generating function~\eqref{eq:Zhol} in the
modular grading. For both values of $\mu$, it reproduces Yoshioka's generating
functions~\cite{Yoshioka1994,Yoshioka1995} (see also~\cite{Bringmann:2010sd,Beaujard:2020sgs,Khlaif:2026rnb,KPTtoAppear1})
if 
\begin{equation}\label{kappa}
  \kappa(\tau_0,z)=\frac{w-w^{-1}}{\eta(\tau_0)^{18}\,\vartheta_1(\tau_0,z)^2}~,\qquad w=y^{1/2}~.
\end{equation}
This fixes the combination $K_U\alpha_{\rm g}^{12}\beta_{\rm g}^{-8}$, not the individual gravitational couplings $\alpha_{\rm g}$ and $\beta_{\rm g}$.
Then, with $K^2=9-b_2^-$,
\begin{equation}\label{general}
  \Phi^J_{\bm\mu}(X)=\frac{(w-w^{-1})\,\widehat G^J_{\bm\mu}(\tau_0,z)}{\eta(\tau_0)^{2b_2^-}\,\vartheta_1(\tau_0,z)^2}~.
\end{equation}
Its holomorphic part is $\sum_{c_2}\Omega^J(c_1,c_2;y)\,\sfq^{\,c_2-\frac14c_1^2-\frac{\chi}{12}}$, with the
refined invariants $\Omega^J=y^{-d/2}\chi_{-y}$ of~\eqref{chi-y}. These are Laurent polynomials
in $w$, invariant under the Weyl inversion $w\to w^{-1}$, or rational functions of $w$ with the same symmetry when strictly
semistable sheaves are present. To pass to the natural grading~\eqref{ZmuJ=chiy}, let
\begin{equation}\label{Dprod}
  h_X(\qq,y):=\prod_{n\geq1}\frac1{(1-\sfq^n)^{b_2}(1-y\sfq^n)(1-y^{-1}\sfq^n)}
  =\sum_{n\ge0}y^{-n}\chi_{-y}\big(X^{[n]}\big)\,\sfq^n
\end{equation}
be the generating function of the normalised $\chi_y$ genera of the Hilbert schemes of points
on $X$~\cite[Equation~(1b)]{Goettsche1990},~\cite[Equation~(6.2)]{Naka99},~\cite[Equation~(5.1)]{Khlaif:2026rnb}.
With $\vartheta_1(\tau,z)=i\sfq^{1/8}(w-w^{-1})\prod_n(1-\sfq^n)(1-y\sfq^n)(1-y^{-1}\sfq^n)$ and $b_2=b_2^-+1$, one has
$\eta(\tau_0)^{2b_2^-}\vartheta_1(\tau_0,z)^2=-\sfq^{\chi/12}(w-w^{-1})^2h_X(\qq,y)^{-2}$, so that
\begin{equation}\label{eq:Znat odd}
  Z^{J,{\rm nat}}_{\bm\mu}(X)=\sum_{c_2}\Omega^J(c_1,c_2;y)\,\sfq^{\,c_2-\frac14c_1^2}
  =-\frac{h_X(\qq,y)^2\,G^J_{\bm\mu}(\tau_0,z)}{w-w^{-1}}~,
\end{equation}
where $G^J_{\bm\mu}$ is the holomorphic part of $\widehat G^J_{\bm\mu}$.

\subsection{The projective space \texorpdfstring{$\mathbb P^2$}{P2}}\label{sec:P2}

For $\mathbb P^2$, $b_2=b_2^+=1$, $J=H$, $\bm k_m=\frac32H$, $(\chi,\sigma,\bm k_m^2)=(3,1,\frac94)$, and
$\bm\mu=\mu H$ with $c_1=2\mu\in\{0,1\}$. The anti-derivative is~\eqref{eq:Ghat}. By~\eqref{general}
and~\eqref{eq:Znat odd}, the generating function~\eqref{ZmuJ=chiy} in the natural grading, and the completed partition function~\eqref{eq:Zfull} in the modular grading, are
\begin{equation}\label{P2}
\begin{split}
  Z^{\rm nat}_\mu(\mathbb P^2)&=\sum_{c_2}\Omega(2\mu,c_2;y)\,\sfq^{\,c_2-\mu^2}=-\frac{h_{\mathbb P^2}(\qq,y)^2\,G_\mu(\tau_0,z)}{w-w^{-1}}~,\\
  Z_\mu(\mathbb P^2)&=\frac{(w-w^{-1})\,\widehat G_\mu(\tau_0,z)}{\vartheta_1(\tau_0,z)^2}
  =-\sfq^{-\frac14}\,\frac{h_{\mathbb P^2}(\qq,y)^2\,\widehat G_\mu(\tau_0,z)}{w-w^{-1}}~.
\end{split}
\end{equation} 
Comparing with
\cite[Equations~(6.11)--(6.12) and (6.21)--(6.22)]{Khlaif:2026rnb},
\begin{equation}
  -\frac{\sfq^{\mu^2}\,G_\mu(\tau_0,z)}{w-w^{-1}}=3H^{\rm ref}_{2\mu}(\tau_0,w)~,
\end{equation}
the refined generating function of Hurwitz class numbers conjectured there and derived in~\cite{KPTtoAppear1}, which reduces to
$3\sum_nH(4n-2\mu)\sfq^n$ at $y=1$. Thus, the $U$-plane integral also provides its non-holomorphic
completion, $-\sfq^{\mu^2}\widehat G_\mu/(w-w^{-1})$.\footnote{The conventions of~\cite{Khlaif:2026rnb} differ
from ours as follows. They grade by $\sfq^{c_2}$, their $y_{\rm adj}$ is our $y$, and the variable $y$ in
their (6.12) and (6.21)--(6.22) is our $w$. Their Poincar\'e polynomials $p=y^{d/2}\Omega$ in (6.1)--(6.5)
and Table~2 are related to ours by~\eqref{eq:dimgrading}:
$\sum_{c_2}p\,\sfq^{c_2}=y^{-3/2}\sfq^{\mu^2}Z^{\mathbb P^2}_\mu(y^2\qq,y)$.}

\subsubsection*{Odd $c_1$}
We list the coefficients of $y^{d/2},y^{d/2-1},\dots$ down to the middle one, with $d=4c_2-4$, and the Euler
number:
\begin{center}
\begin{tabular}{c|l|r}
$c_2$ & $\Omega(1,c_2;y)$ & $y=1$\\ \hline
1 & 1 & 1\\
2 & 1, 2, 3 & 9\\
3 & 1, 2, 6, 9, 12 & 48\\
4 & 1, 2, 6, 13, 24, 35, 41 & 203\\
5 & 1, 2, 6, 13, 29, 51, 85, 113, 129 & 729\\
6 & 1, 2, 6, 13, 29, 57, 106, 175, 262, 337, 370 & 2346\\
7 & 1, 2, 6, 13, 29, 57, 113, 200, 342, 527, 746, 922, 1002 & 6918
\end{tabular}
\end{center}
These are the Betti numbers of $\mathcal M^H_{\mathbb P^2}(2,-1,c_2)$. They agree with Yoshioka's
formula~\cite{Yoshioka1994} through $\sfq^8$, and with the localisation results
of~\cite[Table~2]{Khlaif:2026rnb}. At $y=1$ one recovers
$\sfq^{1/4}Z^{\mathbb P^2,{\rm nat}}_{1/2}=3\sum_nH(4n-1)\sfq^n/\prod_n(1-\sfq^n)^6$~\cite{Klyachko1991,Vafa:1994tf,Kool2015}.

\subsubsection*{Even $c_1$}
Now, $d=4c_2-3$ is odd, and the invariants are rational functions of $w$. We list the coefficients of
$w^{d+1},w^{d-1},\dots,w^0$ of $(w+w^{-1})\,\Omega(0,c_2;y)$:
\begin{center}
\begin{tabular}{c|l|r}
$c_2$ & $(w+w^{-1})\,\Omega(0,c_2;y)$ & $\Omega|_{y=1}$\\ \hline
0 & $-\frac12$ & $-\frac14$\\
1 & 0 & 0\\
2 & $1,\frac32,2,\frac32$ & $\frac{21}4$\\
3 & $1,3,6,10,12,12$ & 38\\
4 & $1,3,8,\frac{33}2,30,42,51,\frac{105}2$ & $\frac{711}4$\\
5 & $1,3,8,19,39,71,112,152,179,188$ & 678\\
6 & $1,3,8,19,42,\frac{165}2,152,249,368,\frac{959}2,559,583$ & $\frac{4509}2$\\
7 & $1,3,8,19,42,86,166,300,503,777,1092,1386,1590,1662$ & 6804
\end{tabular}
\end{center}
The Euler numbers are those of~\cite[Equation~(6.19)]{Khlaif:2026rnb}. The constant term is
\begin{equation}
  \Omega(0,0;y)=-\frac{1}{2(w+w^{-1})}\ \xrightarrow{\;y\to1\;}\ -\frac14~.
\end{equation}
It is $(-1)^d$, with $d=-3$, times the rational invariant $\frac{w-w^{-1}}{2(w^2-w^{-2})}$ of the strictly
semistable sheaf $\mathcal O\oplus\mathcal O$, as given by the multicover formula with $\Omega(\mathcal O)=1$.
On the $U$-plane, it is part of the anti-derivative: at $\sfq^0$,
$G_0(\tau_0,z)=\frac12-\frac{w^{-1}}{w+w^{-1}}=\frac{w-w^{-1}}{2(w+w^{-1})}$, and no separate input is needed.
In the equivariant localisation of~\cite{Khlaif:2026rnb},\footnote{Similar observations were made in~\cite{Dennemann:2026idg} for
the equivariant localisation of the four-dimensional $\mathcal N=2^*$ $\SU(2)$ theory on $\mathbb P^2$.} the unrefined constant $-\frac14$ had to be added
by hand, and it was tentatively attributed to the fluxes $(0,k,k)$ and their permutations. The
Jeffrey--Kirwan form of the localisation prescription~\cite{KPTtoAppear1} shows instead that it comes from
the zero flux $(0,0,0)$, through the residue of its integrand at the adjoint-mass pole, and it reproduces
its refinement $-1/(2(w+w^{-1}))$.

\sss{Integer invariants from the multicover formula.} The integer invariants follow from the multicover formula~\cite{Manschot:2011dj,Manschot:2011ym,Manschot2018,Beaujard:2020sgs}. For a
rational surface $X$ and $c_1\equiv0$, it reads
\begin{equation}\label{eq:multicover}
  \Omega^{\rm int}(0,c_2;y)=\Omega(0,c_2;y)+\frac{1}{2(w+w^{-1})}\,\big[\sfq^{c_2/2}\big]\,h_X(\qq,y^2)~,
\end{equation}
where we recall the definition of $h_X$ in~\eqref{Dprod}. 
The second term is present only for even $c_2$. Only then is $(2,0,c_2)$ twice a rank-one class, and only then are there strictly semistable sheaves $I_{Z_1}\oplus I_{Z_2}$, with $|Z_1|=|Z_2|=\frac{c_2}2$.
For odd $c_2$, $\Omega^{\rm int}=\Omega$. For $\mathbb P^2$, we list the coefficients of
$w^d,w^{d-2},\dots,w^1$:
\begin{center}
\begin{tabular}{c|l|r}
$c_2$ & $\Omega^{\rm int}(0,c_2;y)$ & $y=1$\\ \hline
2 & 1, 1, 1 & 6\\
3 & 1, 2, 4, 6, 6 & 38\\
4 & 1, 2, 6, 11, 19, 24, 27 & 180\\
5 & 1, 2, 6, 13, 26, 45, 67, 85, 94 & 678\\
6 & 1, 2, 6, 13, 29, 54, 98, 152, 216, 266, 293 & 2260\\
7 & 1, 2, 6, 13, 29, 57, 109, 191, 312, 465, 627, 759, 831 & 6804
\end{tabular}
\end{center}
The multicover term cancels the constant term, $\Omega^{\rm int}(0,0;y)=0$. For $c_2=2$ the table gives
the Poincar\'e polynomial of $\mathcal M_{\mathbb P^2}(2,0,2)\simeq\mathbb P^5$~\cite{KPTtoAppear1}. The coefficients agree with
Yoshioka's formula~\cite{Yoshioka1995} and with~\cite[Equation~(6.20)]{Khlaif:2026rnb}.

\sss{Limits.} Both limits to 4d $\CN=2^*$ and 5d $\CN=1$ in Figure~\ref{fig:theories} can be read off from the result~\eqref{P2}. In the 4d limit $\beta\to0$, $z\to0$, and since $\widehat G_\mu$ is odd in $v$,
\begin{equation}
  \lim_{z\to0}Z_\mu^{\mathbb P^2}(\tau_0,z)=\frac{i}{2\pi}\,\frac{\partial_z\widehat G_\mu(\tau_0,0)}{\eta(\tau_0)^6}=\frac{3\,\widehat H_{2\mu}(\tau_0)}{\eta(\tau_0)^6}~.
\end{equation}
This is the Vafa--Witten result with Zagier's completion $\widehat H_{2\mu}$ of $\sum_nH(4n-2\mu)\sfq^{n-\mu^2}$~\cite{Vafa:1994tf}.

In the decoupling limit $m\to\infty$, the pure theory has the parameter $\CR^4=\sfq\,y^{-2}=\sfq\,e^{2\beta m}$ of~\cite{Kim:2025fpz}. Keeping $\CR$ fixed as $y\to0$, the second line of~\eqref{eq:dimgrading} with $\chi_{\rm h}=1$ gives $\sum_d\CR^d\,\chi(\mathcal M,\mathcal O_{\mathcal M})$, since $\chi_{-y}(\mathcal M)\to\chi(\mathcal M,\mathcal O_{\mathcal M})$. Only the $n=0,1$ terms of~\eqref{eq:G} and the leading terms of the theta functions and of $h_{\mathbb P^2}$ survive, and we find
\begin{equation}
  \big(\CR\,y^{1/2}\big)^{-3}\,Z^{\mathbb P^2,\rm nat}_\mu(\CR^4y^2,y)\ \xrightarrow{\ y\to0\ }\
  \begin{cases}
    \dfrac{1}{1-\CR^4}~, & \mu=\frac12~,\\[2mm]
    -\dfrac{1}{2\CR^3y}+\dfrac1{2\CR^3}+\dfrac{\CR^5}{1-\CR^4}+\mathcal O(y)~, & \mu=0~.
  \end{cases}
\end{equation}
The $\mu=\frac12$ expression agrees with the K-theoretic Donaldson invariants of~\cite{Gottsche:2006}, see e.g.~\cite[Equation~(6.11)]{Kim:2025fpz} for $n=-3$. The $\mu=0$ result has a pole at $y=0$, which comes from the strictly semistable sector at $c_2=0$. All other coefficients are finite, and we find agreement with~\cite[Equation~(6.14)]{Kim:2025fpz} from order $\CR^5$. Apart from the divergent term, the only other difference is the linear term. Here $\bm k^{(\rm I)}=0$, so the instantons couple to the trivial line bundle, $n_I=0$, which is $n=-3$ by the relation $n_I=-n+c_1(K_{\mathbb P^2})$ of~\cite[Equation~(4.72)]{Kim:2025fpz}. For this linear term,~\cite{Kim:2025fpz} and~\cite{Gottsche:2006} find $-\frac92\CR$ and $\CR$, respectively, and we find $0$ (see also their comment below (F.7)).

\subsection{The Hirzebruch surface \texorpdfstring{$\mathbb F_1$}{F1}}\label{sec:F1}

The surface $\mathbb F_1={\rm Bl}_{\rm pt}\mathbb P^2$ has $\chi=4$, $\sigma=0$, $b_2^-=1$ and $K^2=8$. In the basis
of Section~\ref{sec:rational}, $L=\mathbb ZH\oplus\mathbb ZE$ with $H^2=1$, $E^2=-1$, and
\begin{equation}
  K=-3H+E~,\qquad \bm k_m=\tfrac32H-\tfrac12E~.
\end{equation}
As a Hirzebruch surface, $E$ is the $(-1)$-section and $f=H-E$ is the fibre class, with $f^2=0$. The
K\"ahler cone consists of the classes proportional to $J_t=H-tE$ with $0<t<1$. Its boundary rays are $H$
($t=0$), the pullback of the hyperplane class of $\mathbb P^2$, and $f$ ($t=1$). The anticanonical class
$-K=3H-E$, at $t=\frac13$, lies in the interior, and we take $J\propto-K$. For $\bm k=k_0H+k_1E\in L+\bm\mu$,
with $\bm\mu=\mu_0H+\mu_1E$,
\begin{equation}\label{eq:F1lattice}
  B(\bm k,J_t)=k_0+t\,k_1~,\qquad B(\bm k,-K)=3k_0+k_1~,\qquad \bm k^2=k_0^2-k_1^2~.
\end{equation}
The four classes $(\mu_0,\mu_1)=(\frac12,0)$, $(0,\frac12)$, $(\frac12,\frac12)$ and $(0,0)$ are represented by
$c_1=H$, $E$, $f$ and $0$ (mod $2L$), with $c_1^2=1,-1,0,0$, and $d=4c_2-c_1^2-3$.

\subsubsection*{The generating function at $J=-K$}
We obtain the anti-derivative at $J=-K$ in two steps. First, at $J=H$ the lattice splits into the
positive definite line $\mathbb ZH$ and the negative definite line $\mathbb ZE$. The theta series factorises
as in~\eqref{Psi factor}, and its anti-derivative is~\eqref{GH},
$\widehat G^H_{\bm\mu}=\widehat G_{\mu_0}(\tau,\bar\tau,v,\bar v)\,\vartheta_{3-2\mu_1}(2\tau,v)$. By~\eqref{general},
the $U$-plane integral at $J=H$ is therefore the $\mathbb P^2$ result~\eqref{P2} times the blowup factor
$\vartheta_{3-2\mu_1}(2\tau_0,z)/\eta(\tau_0)^2$ of~\eqref{Y UV mod}. 
However, $H$
lies on the boundary of the K\"ahler cone: since $B(E,H)=0$, it is not ample, and it lies on all the walls
$\xi\propto E$. Second, we move from $J'=H$ to $J=-K$ with the wall-crossing formula~\eqref{eq:WC},
$\widehat G^{-K}_{\bm\mu}=\widehat G^H_{\bm\mu}+\widehat\Theta^{-K,H}_{\bm\mu}$. With~\eqref{eq:F1lattice} and
$B(\bm k,K)=-3k_0-k_1$, the holomorphic part at $\tau=\tau_0$, $v=z$ is
\begin{equation}\label{eq:F1WC}
\begin{split}
  G^{-K}_{\bm\mu}(\tau_0,z)&=G_{\mu_0}(\tau_0,z)\,\vartheta_{3-2\mu_1}(2\tau_0,z)+\Theta^{-K,H}_{\bm\mu}(\tau_0,z)~,\\
  \Theta^{-K,H}_{\bm\mu}(\tau_0,z)&=\frac12\sum_{k_0\in\mathbb Z+\mu_0}\ \sum_{k_1\in\mathbb Z+\mu_1}
  \big[{\rm sgn}(3k_0+k_1)-{\rm sgn}(k_0)\big]\,y^{-3k_0-k_1}\,\qq^{\,k_1^2-k_0^2}~,
\end{split}
\end{equation}
with $G_{\mu_0}$ as in~\eqref{eq:G}. It can be checked that the strong-coupling cusps do not contribute here. 
Inserting~\eqref{eq:F1WC} in~\eqref{eq:Znat odd}, with $b_2=2$, gives the generating
function of the refined invariants of $\mathbb F_1$ at $J=-K$ in the natural grading,
\begin{equation}\label{eq:ZF1}
\begin{split}
  Z^{-K,{\rm nat}}_{\bm\mu}(\mathbb F_1)&=\sum_{c_2}\Omega(c_1,c_2;y)\,\qq^{\,c_2-\frac14c_1^2}
  \\&=-\frac{h_{\mathbb F_1}(\qq,y)^2}{w-w^{-1}}\Big[G_{\mu_0}(\tau_0,z)\,\vartheta_{3-2\mu_1}(2\tau_0,z)
  +\Theta^{-K,H}_{\bm\mu}(\tau_0,z)\Big]~,
  \end{split}
\end{equation}
with $h_{\mathbb F_1}(\qq,y)=\prod_{n\ge1}[(1-\qq^n)^2(1-y\qq^n)(1-y^{-1}\qq^n)]^{-1}$. The non-holomorphic completion
follows by replacing $G_{\mu_0}$ and $\Theta^{-K,H}_{\bm\mu}$ with their completions in~\eqref{general}.

\subsubsection*{Explicit results for $c_1=H$, $E$ and $f$}
For these classes, the $\Omega(c_1,c_2;y)$ are
palindromic Laurent polynomials in $w$ with positive integer coefficients. We list the coefficients of
$w^d,w^{d-2},\dots$ down to the middle one, together with the Euler number. Here, $d=4c_2-4$, $4c_2-2$ and $4c_2-3$
for $c_1=H$, $E$ and $f$.
\begin{center}
\begin{tabular}{c|l|r}
$c_2$ & $\Omega(H,c_2;y)$ & $y{=}1$\\ \hline
$1$ & $1$ & $1$ \\
$2$ & $1, 3, 5$ & $13$ \\
$3$ & $1, 3, 10, 19, 27$ & $93$ \\
$4$ & $1, 3, 10, 26, 56, 94, 117$ & $497$ \\
$5$ & $1, 3, 10, 26, 65, 136, 254, 381, 451$ & $2203$ \\
$6$ & $1, 3, 10, 26, 65, 147, 309, 583, 975, 1374, 1565$ & $8551$ \\
$7$ & $1, 3, 10, 26, 65, 147, 322, 651, 1242, 2155, 3361, 4503, 5026$ & $29998$ \\
\end{tabular}
\end{center}
\begin{center}
\begin{tabular}{c|l|r}
$c_2$ & $\Omega(E,c_2;y)$ & $y{=}1$\\ \hline
$1$ & $1, 1$ & $3$ \\
$2$ & $1, 3, 7, 9$ & $31$ \\
$3$ & $1, 3, 10, 22, 40, 47$ & $199$ \\
$4$ & $1, 3, 10, 26, 60, 114, 177, 205$ & $987$ \\
$5$ & $1, 3, 10, 26, 65, 141, 281, 476, 684, 772$ & $4146$ \\
$6$ & $1, 3, 10, 26, 65, 147, 315, 617, 1105, 1745, 2366, 2629$ & $15429$ \\
\end{tabular}
\end{center}
\begin{center}
\begin{tabular}{c|l|r}
$c_2$ & $\Omega(f,c_2;y)$ & $y{=}1$\\ \hline
$1$ & $1$ & $2$ \\
$2$ & $1, 3, 7$ & $22$ \\
$3$ & $1, 3, 10, 22, 36$ & $144$ \\
$4$ & $1, 3, 10, 26, 60, 109, 156$ & $730$ \\
$5$ & $1, 3, 10, 26, 65, 141, 274, 446, 590$ & $3112$ \\
$6$ & $1, 3, 10, 26, 65, 147, 315, 609, 1065, 1607, 2022$ & $11740$ \\
$7$ & $1, 3, 10, 26, 65, 147, 322, 658, 1273, 2271, 3688, 5264, 6400$ & $40256$ \\
\end{tabular}
\end{center}
The leading coefficients $1,3,10,26,65,147,322$ stabilise to those of $(1-y)\prod_{n\geq1}(1-y^n)^{-4}$, just as the
coefficients $1,2,6,13,29,57,113$ for $\mathbb P^2$ in Subsection~\ref{sec:P2} stabilise to those of
$(1-y)\prod_{n\geq1}(1-y^n)^{-3}$. In both cases the exponent is $\chi(X)$.

\sss{Comparison with~\cite{Beaujard:2020sgs} and~\cite{Khlaif:2026rnb}.}
In the basis $(H,C)$ of~\cite[Appendix~A.1.2]{Beaujard:2020sgs}, with $C=E$, the classes
$(c_{1,H},c_{1,C})=(1,0)$, $(0,1)$, $(1,1)$ and $(0,0)$ are our $c_1=H$, $E$, $f$ and $0$. In the basis $(f_3,f_4)$
of~\cite[Section~7]{Khlaif:2026rnb} they are $(0,1)$, $(1,1)$, $(1,0)$ and $(0,0)$. Both references grade by
$\qq^{c_2}$. For the second class,~\cite{Khlaif:2026rnb} use the lift $c_1=2H-E$, which shifts $c_2$ by one. Their
variable $y$ is our $w$, and their Laurent polynomials $p(\mathcal M,y)$ are our $\Omega$. The canonical chamber
$J\propto c_1(\mathbb F_1)=2C+3F$ of both references is our $J=-K$. With these identifications, all entries of the
tables above that appear in~\cite[Equation~(A.25)]{Beaujard:2020sgs} and~\cite[Equations~(7.13)--(7.14)]{Khlaif:2026rnb} agree. They
also agree with the refined results from supersymmetric localisation of the 5d
theory~\cite[Equations~(7.80), (7.83), and (7.86)]{Khlaif:2026rnb}, and with the Euler numbers from toric
localisation~\cite[Equations~(7.44)--(7.46)]{Khlaif:2026rnb}, with one exception. For $c_1=H$ and $c_2=4$,
\cite[Equation~(7.45)]{Khlaif:2026rnb} finds the Euler number $496$ instead of $497$. This is a chamber effect. The
computations of~\cite{Khlaif:2026rnb} use $J=C+1.1\,F$, \ie, \ $t=\frac1{11}$, which is separated from $-K$ by the wall
$\xi=H-4E$ at $t=\frac14$. Replacing ${\rm sgn}(3k_0+k_1)$ by ${\rm sgn}(k_0+\frac1{11}k_1)$ in~\eqref{eq:F1WC}, we find
the middle coefficient $116$ instead of $117$ in $\Omega(H,4;y)$, and the Euler number $496$, in agreement
with~\cite[Equation~(7.45)]{Khlaif:2026rnb}. At $J=-K$, the 5d localisation of~\cite{KPTtoAppear1} gives $117$ and $497$.

More generally,~\cite[Appendix~A.1.2]{Beaujard:2020sgs} lists how the invariants change away from the
canonical chamber, in terms of $\eta=m_1/m_2$ with $J_{m_1,m_2}=(m_1+m_2)H-m_2C$, \ie, \ $t=1/(1+\eta)$.
Equation~\eqref{eq:F1WC}, with ${\rm sgn}(3k_0+k_1)$ replaced by ${\rm sgn}(k_0+t\,k_1)$, reproduces all of these jumps:
\begin{itemize}
\item $c_1=H$: $\Omega(H,1;y)=1$ for $t<\frac12$ and $0$ for $t>\frac12$. $\Omega(H,2;y)$ has coefficients $1,3,5$
  for $t<\frac12$, $1,1,1$ for $\frac12<t<\frac34$, and vanishes for $t>\frac34$.
\item $c_1=E$: $\Omega(E,1;y)=w^2+1+w^{-2}$ for $t<\frac23$ and $0$ otherwise. $\Omega(E,2;y)$ has coefficients
  $1,3,7,9$ for $t<\frac23$, $1,1,1,1$ for $\frac23<t<\frac45$, and vanishes for $t>\frac45$.
\item $c_1=f$: no dependence on $t$ for $c_2\leq3$.
\end{itemize}

\subsubsection*{Explicit results for $c_1=0$}
For $c_1=0$, the moduli spaces contain strictly semistable sheaves, and the $U$-plane integral gives rational
invariants, as for $\mathbb P^2$ in Subsection~\ref{sec:P2}. Since $\vartheta_3(2\tau_0,z)=1+\CO(\qq)$, and since
$\Theta^{-K,H}_{\bm\mu}$ starts at $\qq^1$, the constant term is the same as for $\mathbb P^2$,
$\Omega(0,0;y)=-1/(2(w+w^{-1}))$. We list the coefficients of $w^{d+1},w^{d-1},\dots,w^0$ of
$(w+w^{-1})\,\Omega(0,c_2;y)$:
\begin{center}
\begin{tabular}{c|l|r}
$c_2$ & $(w+w^{-1})\,\Omega(0,c_2;y)$ & $\Omega|_{y=1}$\\ \hline
$0$ & $-\tfrac12$ & $-\tfrac14$ \\
$1$ & $0$ & $0$ \\
$2$ & $1, \tfrac{5}{2}, 5, 5$ & $11$ \\
$3$ & $1, 4, 11, 24, 37, 42$ & $98$ \\
$4$ & $1, 4, 13, \tfrac{67}{2}, 75, \tfrac{267}{2}, 193, 215$ & $\tfrac{1121}{2}$ \\
$5$ & $1, 4, 13, 36, 88, 192, 366, 598, 811, 898$ & $2558$ \\
$6$ & $1, 4, 13, 36, 91, \tfrac{417}{2}, 445, \tfrac{1721}{2}, 1500, \tfrac{4573}{2}, 2986, 3261$ & $10062$ \\
$7$ & $1, 4, 13, 36, 91, 212, 465, 960, 1854, 3318, 5405, 7850, 9930, 10758$ & $35518$ \\
\end{tabular}
\end{center}
The rational Euler numbers $-\frac14,0,11,98,\frac{1121}2,2558$ are those of the second line
of~\cite[Equation~(7.14)]{Khlaif:2026rnb}, which~\cite[Equation~(7.49)]{Khlaif:2026rnb} also obtains from the toric localisation of~\cite{Kool2015}. At the
refined level,~\cite[Equation~(7.15)]{Khlaif:2026rnb} gives the constant term $-w/(2(1+w^2))=\Omega(0,0;y)$, and the first
term of its $\qq^2$ coefficient is the rational invariant $\Omega(0,2;y)$, with
$(w+w^{-1})\,\Omega(0,2;y)=w^6+\frac52w^4+5w^2+5+\dots$. The rational invariants through $c_2=5$ also agree with the 5d
equivariant supersymmetric localisation of~\cite{KPTtoAppear1}, where the constant term arises from the residue of the zero-flux integrand
at the adjoint-mass pole.

\sss{Rational and integer invariants.}
The integer invariants follow from the multicover formula~\eqref{eq:multicover} with $X=\mathbb F_1$,
\begin{equation}
  \Omega^{\rm int}(0,c_2;y)=\Omega(0,c_2;y)+\frac{1}{2(w+w^{-1})}\,\big[\sfq^{c_2/2}\big]\,h_{\mathbb F_1}(\sfq,y^2)~,
\end{equation}
with~\eqref{Dprod}
\begin{equation}
    h_{\mathbb F_1}(\sfq,y^2)=\prod_{n\ge1}\frac{1}{(1-\sfq^n)^2(1-y^2\sfq^n)(1-y^{-2}\sfq^n)}~.
\end{equation}
The correction is present only for even $c_2$, where the strictly semistable sheaves $I_{Z_1}\oplus I_{Z_2}$, with
$|Z_1|=|Z_2|=\frac{c_2}2$, exist. For instance,
$\Omega^{\rm int}(0,2;y)=\Omega(0,2;y)+\frac{w^4+2+w^{-4}}{2(w+w^{-1})}$. At $y=1$, the correction is
$\frac14[\qq^{c_2/2}]\prod_n(1-\qq^n)^{-4}$, \ie, \ $\frac14$, $1$, $\frac72$ and $10$ for $c_2=0,2,4,6$. We list the
coefficients of $w^d,w^{d-2},\dots,w^1$ of the integer invariants:
\begin{center}
\begin{tabular}{c|l|r}
$c_2$ & $\Omega^{\rm int}(0,c_2;y)$ & $y{=}1$\\ \hline
$2$ & $1, 2, 3$ & $12$ \\
$3$ & $1, 3, 8, 16, 21$ & $98$ \\
$4$ & $1, 3, 10, 24, 51, 84, 109$ & $564$ \\
$5$ & $1, 3, 10, 26, 62, 130, 236, 362, 449$ & $2558$ \\
$6$ & $1, 3, 10, 26, 65, 144, 301, 561, 939, 1352, 1634$ & $10072$ \\
$7$ & $1, 3, 10, 26, 65, 147, 318, 642, 1212, 2106, 3299, 4551, 5379$ & $35518$ \\
\end{tabular}
\end{center}
For odd $c_2$, these are equal to the rational invariants, and $\Omega^{\rm int}(0,0;y)=\Omega^{\rm int}(0,1;y)=0$. They agree
with $h^{\mathbb F_1}_{2,(0,0)}$ in~\cite[Equation~(7.13)]{Khlaif:2026rnb} and~\cite[Equation~(A.25)]{Beaujard:2020sgs}, and the Euler
numbers $12,98,564,2558$ are those of the first line of~\cite[Equation~(7.14)]{Khlaif:2026rnb}. There, the second line
exhibits the same split into rational invariants and multicover terms, {\it e.g.,} $12=11+1$ and
$564=\frac{1121}2+\frac72$. Finally, for $c_2=3$,~\cite[Appendix~A.1.2]{Beaujard:2020sgs} finds that the middle
coefficient drops from $21$ to $20$ at $t=\frac12$. This also follows from~\eqref{eq:F1WC} with
${\rm sgn}(k_0+t\,k_1)$, from the wall $\xi=2H-4E$.

\subsection{The Hirzebruch surface \texorpdfstring{$\mathbb F_0=\mathbb P^1\times\mathbb P^1$}{F0}}\label{sec:evenlattices}\label{sec:F0}

A rational surface has an even intersection form only if it is diffeomorphic to $\mathbb F_0=\mathbb P^1\times\mathbb P^1$.
Indeed, $\mathbb P^2$ and $\mathbb F_{2n+1}$ are odd, and any other rational surface is a blowup, so it contains a class
$E$ with $E^2=-1$. We use the basis $s$, $f$ of the two rulings, with $s^2=f^2=0$ and $s\cdot f=1$, so that $L$ is the
hyperbolic plane $\left(\begin{smallmatrix}0&1\\1&0\end{smallmatrix}\right)$. The surface has $\chi=4$, $\sigma=0$,
$b_2^-=1$ and $K^2=8$, with
\begin{equation}
  K=-2s-2f~,\qquad \bm k_m=s+f~.
\end{equation}
The K\"ahler cone consists of the classes proportional to $J_t=s+t\,f$ with $t>0$, and $J\propto-K$ is $t=1$. Since
$K\cdot J_t=-2(1+t)<0$, there are no Seiberg--Witten contributions. The three classes $c_1=s$, $s+f$ and $0$ (mod $2L$,
and up to exchanging $s$ and $f$) have $c_1^2=0,2,0$, and $d=4c_2-c_1^2-3$.

Since $L$ is even, it has no vector of square one. It therefore never splits as $\langle1\rangle\oplus\langle-1\rangle$,
and the theta series~\eqref{SNtheta} does not factorise as in~\eqref{Psi factor} for any $J$. One could construct the
anti-derivative directly as a completed indefinite theta series~\cite{ZwegersThesis,Alexandrov:2019rth}, but this is
not necessary. Everything we need already follows from Section~\ref{sec:rational}: the blowup formula, \ie, the
factorisation~\eqref{Psi factor} along an exceptional class, which holds exactly on the $U$-plane
by~\eqref{v identity 5d}, and the wall-crossing formula~\eqref{eq:WC}. Blowing up $\mathbb F_0$ at a point gives the del
Pezzo surface ${\rm dP}_2$, which is also a blowup of $\mathbb P^2$, and whose lattice is odd. As for $\mathbb F_1$ in
Subsection~\ref{sec:F1}, we evaluate the $U$-plane integral of ${\rm dP}_2$ at $J=H$ and cross the walls, here to a
period point orthogonal to the new exceptional class, and finally divide by the blowup factor. With $\ell=0$, the
residue formula~\eqref{general} applies to ${\rm dP}_2$ without change. We now give the details.

\sss{${\rm dP}_2$ as a blowup of $\mathbb F_0$.}
The surface ${\rm dP}_2={\rm Bl}_{p,q}\mathbb P^2$ has the lattice $\mathbb ZH\oplus\mathbb ZE_1\oplus\mathbb ZE_2$ and
$K_{{\rm dP}_2}=-3H+E_1+E_2$. It contains three $(-1)$-curves: $E_1$, $E_2$, and the proper transform
$L_{pq}=H-E_1-E_2$ of the line through $p$ and $q$. Blowing down $E_1$ and $E_2$ gives $\mathbb P^2$, while
blowing down $L_{pq}$ gives $\mathbb F_0$, with
\begin{equation}\label{eq:F0basis}
  s=H-E_1~,\qquad f=H-E_2~.
\end{equation}
Indeed $s^2=f^2=0$, $s\cdot f=1$ and $s\cdot L_{pq}=f\cdot L_{pq}=0$. Under this identification,
$c_1=c_s\,s+c_f\,f$ becomes $(c_s+c_f)H-c_sE_1-c_fE_2$, and $J_t$ becomes $\widetilde J_t=(1+t)H-E_1-t\,E_2$. The
flux $\bm\mu=\frac12c_1$ thus corresponds to
\begin{equation}
  \widehat{\bm\mu}=\mu_0H+\mu_1E_1+\mu_2E_2~,\qquad (\mu_0,\mu_1,\mu_2)=\big(\tfrac12(c_s+c_f),\tfrac12c_s,\tfrac12c_f\big)
  \ \ {\rm mod}\ 1~,
\end{equation}
\ie, $(\frac12,\frac12,0)$, $(0,\frac12,\frac12)$ and $(0,0,0)$ for $c_1=s$, $s+f$ and $0$.

\sss{The generating function at $J_t$.}
We obtain the generating function in three steps.
\begin{enumerate}
\item \emph{Blowup along $L_{pq}$.} The lattice of ${\rm dP}_2$ is the orthogonal sum of $L$, embedded
  by~\eqref{eq:F0basis}, and $\mathbb ZL_{pq}$. Since $\widetilde J_t$ is orthogonal to $L_{pq}$ and
  $\widehat{\bm\mu}$ has no component along $L_{pq}$, the theta series of ${\rm dP}_2$ at $\widetilde J_t$ factorises
  as in~\eqref{Psi factor}, into that of $\mathbb F_0$ at $J_t$ and $\vartheta_3(2\tau,v)$. Hence, the $U$-plane
  integral of ${\rm dP}_2$ at $\widetilde J_t$ is that of $\mathbb F_0$ at $J_t$ times the blowup factor
  $\vartheta_3(2\tau_0,z)/\eta(\tau_0)^2$ of~\eqref{Y UV mod}.
\item \emph{${\rm dP}_2$ at $J=H$.} Here, the lattice of ${\rm dP}_2$ splits into the positive definite line $\mathbb ZH$
  and the negative definite lattice $\mathbb ZE_1\oplus\mathbb ZE_2$, and by~\eqref{GH} the anti-derivative is
  \begin{equation}
    \widehat G^H_{\widehat{\bm\mu}}=\widehat G_{\mu_0}(\tau,\bar\tau,v,\bar v)\,\vartheta_{3-2\mu_1}(2\tau,v)\,\vartheta_{3-2\mu_2}(2\tau,v)~,
  \end{equation}
  \ie,  the $\mathbb P^2$ result times two blowup factors.
\item \emph{Wall-crossing on ${\rm dP}_2$ from $H$ to $\widetilde J_t$.} For $\bm k=k_0H+k_1E_1+k_2E_2$,
  \begin{equation}\label{eq:dP2lattice}
    B(\bm k,\widetilde J_t)=(1+t)k_0+k_1+t\,k_2~,\qquad B(\bm k,K_{{\rm dP}_2})=-3k_0-k_1-k_2~,\qquad
    \bm k^2=k_0^2-k_1^2-k_2^2~,
  \end{equation}
  and $B(\bm k,H)=k_0$. By~\eqref{eq:WC},
  $\widehat G^{\widetilde J_t}_{\widehat{\bm\mu}}=\widehat G^H_{\widehat{\bm\mu}}+\widehat\Theta^{\widetilde J_t,H}_{\widehat{\bm\mu}}$, whose
  holomorphic part at $\tau=\tau_0$, $v=z$ is
  \begin{equation}\label{eq:F0WC}
  \begin{split}
    G^{\widetilde J_t}_{\widehat{\bm\mu}}(\tau_0,z)&=G_{\mu_0}(\tau_0,z)\,\vartheta_{3-2\mu_1}(2\tau_0,z)\,\vartheta_{3-2\mu_2}(2\tau_0,z)
    +\Theta^{\widetilde J_t,H}_{\widehat{\bm\mu}}(\tau_0,z)~,\\
    \Theta^{\widetilde J_t,H}_{\widehat{\bm\mu}}(\tau_0,z)&=\frac12\sum_{k_i\in\mathbb Z+\mu_i}
    \big[{\rm sgn}\big((1+t)k_0+k_1+t\,k_2\big)-{\rm sgn}(k_0)\big]\,y^{-3k_0-k_1-k_2}\,\qq^{\,k_1^2+k_2^2-k_0^2}~.
  \end{split}
  \end{equation}
\end{enumerate}
We insert~\eqref{eq:F0WC} in~\eqref{eq:Znat odd} for ${\rm dP}_2$, and divide by the blowup factor of step~1. Since
$h_{{\rm dP}_2}^2=h_{\mathbb F_0}^2/\prod_n(1-\qq^n)^2$, the factor $\eta(\tau_0)^{-2}$ cancels up to the grading, and
the generating function of the refined invariants of $\mathbb F_0$ in the natural grading is
\begin{equation}\label{eq:ZF0}
  Z^{J_t,{\rm nat}}_{\bm\mu}(\mathbb F_0)=\sum_{c_2}\Omega(c_1,c_2;y)\,\qq^{\,c_2-\frac14c_1^2}
  =-\frac{h_{\mathbb F_0}(\qq,y)^2}{(w-w^{-1})\,\vartheta_3(2\tau_0,z)}\,G^{\widetilde J_t}_{\widehat{\bm\mu}}(\tau_0,z)~,
\end{equation}
with $h_{\mathbb F_0}(\qq,y)=\prod_{n\ge1}[(1-\qq^n)^2(1-y\qq^n)(1-y^{-1}\qq^n)]^{-1}$.

\subsubsection*{Explicit results for $c_1=s$ and $s+f$}
We evaluate~\eqref{eq:ZF0} at $t=1$. At this point the result is symmetric under exchanging $s$ and $f$, which
exchanges $E_1$ and $E_2$, so the invariants for $c_1=f$ equal those for $c_1=s$. For $c_1=s$ and $s+f$, the $\Omega(c_1,c_2;y)$ are palindromic Laurent polynomials in $w$
with positive integer coefficients. We list the coefficients of $w^d,w^{d-2},\dots,w^1$, together with the Euler
number. Here $d=4c_2-3$ and $4c_2-5$ for $c_1=s$ and $s+f$.
\begin{center}
\begin{tabular}{c|l|r}
$c_2$ & $\Omega(s,c_2;y)$ & $y{=}1$\\ \hline
$1$ & $1$ & $2$ \\
$2$ & $1, 3, 7$ & $22$ \\
$3$ & $1, 3, 10, 22, 37$ & $146$ \\
$4$ & $1, 3, 10, 26, 60, 110, 161$ & $742$ \\
$5$ & $1, 3, 10, 26, 65, 141, 276, 454, 611$ & $3174$ \\
$6$ & $1, 3, 10, 26, 65, 147, 315, 611, 1077, 1643, 2096$ & $11988$ \\
\end{tabular}
\end{center}
\begin{center}
\begin{tabular}{c|l|r}
$c_2$ & $\Omega(s+f,c_2;y)$ & $y{=}1$\\ \hline
$2$ & $1, 1$ & $4$ \\
$3$ & $1, 3, 7, 9$ & $40$ \\
$4$ & $1, 3, 10, 22, 40, 50$ & $252$ \\
$5$ & $1, 3, 10, 26, 60, 114, 181, 221$ & $1232$ \\
$6$ & $1, 3, 10, 26, 65, 141, 281, 481, 706, 844$ & $5116$ \\
\end{tabular}
\end{center}
As for $\mathbb F_1$, the leading coefficients stabilise to those of $(1-y)\prod_{n\geq1}(1-y^n)^{-4}$.

\sss{Comparison with~\cite{Beaujard:2020sgs} and~\cite{Khlaif:2026rnb}.}
In~\cite[Appendix~A.1.1]{Beaujard:2020sgs}, $c_1=\beta C-\alpha F$ with $C=s$ and $F=f$. In the basis $(f_3,f_4)$
of~\cite[Section~7]{Khlaif:2026rnb}, our $c_1=s$, $f$, $s+f$ and $0$ are $(0,1)$, $(1,0)$, $(1,1)$ and $(0,0)$. The
canonical chamber $J\propto c_1(\mathbb F_0)=2C+2F$ of both references is our $t=1$. With the conventions recalled in
Subsection~\ref{sec:F1}, all entries of the tables above that appear in~\cite{Haghighat:2012bm,Manschot2018,Beaujard:2020sgs,Khlaif:2026rnb} agree. They also agree with the refined results from 5d
localisation~\cite[Equations~(7.69) and (7.72)]{Khlaif:2026rnb} and~\cite{KPTtoAppear1}, and with the Euler numbers from toric
localisation~\cite[Equations~(7.33)--(7.34)]{Khlaif:2026rnb}, including the Euler number $1232$ for $c_1=s+f$ and $c_2=5$.

Moreover,~\cite[Appendix~A.1.1]{Beaujard:2020sgs} lists how the invariants change away from the canonical chamber,
in terms of $\eta=m_1/m_2$ with $J_{m_1,m_2}=m_1C+m_2F$, \ie,  $t=1/\eta$. Equation~\eqref{eq:ZF0} at general $t$
reproduces all of these jumps:
\begin{itemize}
\item $c_1=f$: $\Omega(f,1;y)=w+w^{-1}$ for $t>\frac12$, and $0$ for $t<\frac12$. $\Omega(f,2;y)$ has coefficients
  $1,3,7$ for $t>\frac12$, $1,1,1$ for $\frac14<t<\frac12$, and vanishes for $t<\frac14$. $\Omega(f,3;y)$ has
  coefficients $1,3,10,22,36$ for $t>\frac32$, $1,3,10,22,37$ for $\frac12<t<\frac32$, $1,3,7,9,9$ for
  $\frac14<t<\frac12$, $1,1,1,1,1$ for $\frac16<t<\frac14$, and vanishes for $t<\frac16$.
\item $c_1=s+f$: $\Omega(s+f,2;y)$ has coefficients $1,1$ for $\frac13<t<3$, and vanishes otherwise.
  $\Omega(s+f,3;y)$ has coefficients $1,3,7,9$ for $\frac13<t<3$, $1,1,1,1$ for $\frac15<t<\frac13$ and for
  $3<t<5$, and vanishes for $t<\frac15$ and $t>5$.
\end{itemize}

\subsubsection*{Explicit results for $c_1=0$}
For $c_1=0$, the $U$-plane integral gives rational invariants, as for $\mathbb P^2$ and $\mathbb F_1$. Since
$\vartheta_3(2\tau_0,z)=1+\CO(\qq)$, the constant term is again $\Omega(0,0;y)=-1/(2(w+w^{-1}))$. We list the coefficients
of $w^{d+1},w^{d-1},\dots,w^0$ of $(w+w^{-1})\,\Omega(0,c_2;y)$:
\begin{center}
\begin{tabular}{c|l|r}
$c_2$ & $(w+w^{-1})\,\Omega(0,c_2;y)$ & $\Omega|_{y=1}$\\ \hline
$0$ & $-\tfrac12$ & $-\tfrac14$ \\
$1$ & $0$ & $0$ \\
$2$ & $1, \tfrac52, 5, 5$ & $11$ \\
$3$ & $1, 4, 11, 24, 36, 40$ & $96$ \\
$4$ & $1, 4, 13, \tfrac{67}2, 75, \tfrac{265}2, 187, 205$ & $\tfrac{1097}2$ \\
$5$ & $1, 4, 13, 36, 88, 192, 364, 588, 782, 856$ & $2496$ \\
$6$ & $1, 4, 13, 36, 91, \tfrac{417}2, 445, \tfrac{1717}2, 1486, \tfrac{4477}2, 2876, 3113$ & $9814$ \\
\end{tabular}
\end{center}
Through $c_2=2$ these coincide with the rational invariants of $\mathbb F_1$, and they differ from $c_2=3$ on. The
rational Euler numbers $-\frac14,0,11,96,\frac{1097}2,2496$ are those of the second line
of~\cite[Equation~(7.11)]{Khlaif:2026rnb}, which~\cite[Equation~(7.38)]{Khlaif:2026rnb} also obtains from the toric localisation of~\cite{Kool2015}. At the
refined level,~\cite[Equation~(7.12)]{Khlaif:2026rnb} gives the constant term $\Omega(0,0;y)$, and the $\qq^2$ coefficient as
the sum of the rational invariant $\Omega(0,2;y)$ and the multicover term below. The rational invariants also agree with the 5d localisation of~\cite{KPTtoAppear1}.

\sss{Rational and integer invariants.}
The integer invariants follow from the multicover formula~\eqref{eq:multicover} with $X=\mathbb F_0$. Since
$h_{\mathbb F_0}=h_{\mathbb F_1}$, the correction is the same as for $\mathbb F_1$: it is present only for even $c_2$, and at
$y=1$ it equals $\frac14$, $1$, $\frac72$ and $10$ for $c_2=0,2,4,6$. We list the coefficients of
$w^d,w^{d-2},\dots,w^1$ of the integer invariants:
\begin{center}
\begin{tabular}{c|l|r}
$c_2$ & $\Omega^{\rm int}(0,c_2;y)$ & $y{=}1$\\ \hline
$2$ & $1, 2, 3$ & $12$ \\
$3$ & $1, 3, 8, 16, 20$ & $96$ \\
$4$ & $1, 3, 10, 24, 51, 83, 104$ & $552$ \\
$5$ & $1, 3, 10, 26, 62, 130, 234, 354, 428$ & $2496$ \\
$6$ & $1, 3, 10, 26, 65, 144, 301, 559, 927, 1316, 1560$ & $9824$ \\
\end{tabular}
\end{center}
For odd $c_2$ these equal the rational invariants, and $\Omega^{\rm int}(0,0;y)=\Omega^{\rm int}(0,1;y)=0$. They agree
with $h^{\mathbb F_0}_{2,(0,0)}$ in~\cite[Equation~(A.23)]{Beaujard:2020sgs} and~\cite[Equation~(7.10)]{Khlaif:2026rnb}, and the Euler numbers
$12,96,552$ are those of the first line of~\cite[Equation~(7.11)]{Khlaif:2026rnb}.

\subsection{Wilson loops}\label{subsec:Wilson}

\sss{Normalisation of $U$.}
The Coulomb branch parameter is the vev $U=c\langle W\rangle$ of the fundamental Wilson loop $W$ around $\mathbb S^1_\beta$, as discussed in~\eqref{U wilson}. To fix $c$, we use that the Hamiltonian~\eqref{eq:RS Hamiltonian} of the RS system is the generating function of the Wilson loops~\cite{Nekrasov:1996cz}. Its precise normalisation follows from the weak-coupling limit in~\cite[Subsection~4.2]{Braden:1999zp}, $2\cos(a\beta)=i\widetilde U\sin\pi z$, where the left-hand side is the classical value of the fundamental Wilson loop in their conventions. With $2i\sin(\pi z)=w-w^{-1}$ for $w=y^{\frac12}=e^{\pi iz}$, this gives $\widetilde U=\frac{2\,\langle W\rangle}{w-w^{-1}}$.  In our convention~\eqref{U tilde U}, this gives
\begin{equation}\label{eq:cW}
  U=c\,\langle W\rangle~,\qquad c=\frac{\sqrt{-M}}{w-w^{-1}}~.
\end{equation}
For small $\beta$, we have $c=-\frac12+\mathcal O(\beta^2m^2)$. As a check, the holonomy saddles $W=\pm2$ are mapped to $U=\mp1+\mathcal O(\beta^2m^2)$, in agreement with the discussion below~\eqref{tilde U sqrt u}. 

\sss{Selection rule.}
$W$ is charged under the $\mathbb Z_2$ centre symmetry along $\mathbb S^1_\beta$, $W\mapsto-W$, which acts on the Coulomb branch as $U\mapsto-U$, as discussed around~\eqref{U wilson}. Since the $U$-plane integrand is invariant under $U\mapsto-U$ for every $\bm\mu$, the two sheets cancel for odd powers of $U$, and
\begin{equation}\label{eq:Wodd}
  \big\langle W^{2n+1}\big\rangle^J_{\bm\mu}=0~.
\end{equation}
In the $\SO(3)_s$ theories, $W$ is not a genuine line operator, and only even powers, such as the adjoint Wilson loop $W^2-1$, are. The natural observables are therefore functions of $U^2$, \ie,  of the $\CN=2^*$ coordinate $u$ by~\eqref{Mstring double cover}.

\sss{Insertions in the $U$-plane integral.}
The Wilson loop is $\mathcal Q$-closed and is inserted at a point $p\in X$, so it is a point observable in the 4d TQFT. In the low-energy theory, it becomes $U/c$, and products of Wilson loops at different points become powers of $U$, as for the observable $u$ in Donaldson--Witten theory~\cite{Moore:1997pc}. Therefore,
\begin{equation}\label{eq:W2n}
  \big\langle W^{2n}\big\rangle^J_{\bm\mu}=c^{-2n}K_U\int_{\CF}d\tau\wedge d\bar\tau\;\nu\,U^{2n}\,\Psi^J_{\bm\mu}~.
\end{equation}
The evaluation proceeds as for the partition functions before. At the cusps, $U$ is finite, and, at the branch point, $U^{2n}=\mathcal O(t^n)$, so these still do not contribute. At $U=\infty$, $U^{2n}=(-M)^ns^{-n}+\dots$, so that $\nu\,U^{2n}$ has a pole of order $n+1$ in $s$. The residue then involves the Taylor coefficients of $\widehat G^J_{\bm\mu}$ and of $v$, $C$ and the Coulomb branch functions at $\tau=\tau_0$ up to order $s^n$. We expect~\eqref{eq:W2n} to give the refined VW invariants with insertions of the K-theory class of the restriction of the universal sheaf to $p$, the analogue of the point class for K-theoretic Donaldson invariants~\cite{Gottsche:2006}. See~\cite[Subsection~4.2]{Kim:2025fpz} for a discussion in the pure 5d SYM case. 

\sss{Blowup formula and UV${}={}$IR.}
Wilson loops sharpen the UV${}={}$IR argument of the paragraph above~\eqref{UV=IR mu0}. Suppose that the UV blowup formula~\eqref{UV blowup} also holds with insertions of $W^{2n}$ at points away from the blowup divisor $E$, as the blowup formula of Donaldson invariants does for the point class~\cite{Fintushel1996}. Then
\begin{equation}
  \int_{\CF}\big({\sf Y}^{\rm IR}_\mu-{\sf Y}^{\rm UV}_\mu\big)\,U^{2n}\,\nu\,\Psi^J_{\bm\mu}\,d\tau\wedge d\bar\tau=0\qquad\text{for all }n\geq0~.
\end{equation}
Since the residue at $U=\infty$ with $U^{2n}$ inserted probes the integrand to order $s^n$, the identities for all $n$ together would fix ${\sf Y}^{\rm IR}_\mu-{\sf Y}^{\rm UV}_\mu$ order by order in $s$. By holomorphy, this would give ${\sf Y}^{\rm IR}_\mu={\sf Y}^{\rm UV}_\mu$ on the whole $U$-plane, rather than only at $U=\infty$. On the UV side, this requires the K-theoretic blowup formula with the insertions above. This has recently been addressed in~\cite{Gu:2026sai} for pure 5d $\CN=1$ SYM in the $\Omega$-background.

\sss{Evaluation.}
Since only $U=\infty$ contributes, the insertion of $U^l$ gives
\begin{equation}\label{eq:Ul residue}
  \big\langle U^l\big\rangle^J_{\bm\mu}=\kappa(\tau_0,z)\,\eta(\tau_0)^{2K^2}\,\mathop{\rm Res}_{s=0}\bigg[\frac{\nu}{\nu_*}\,U^l\,\widehat G^J_{\bm\mu}(\tau,\bar\tau,v,\bar v)\bigg]~,
\end{equation}
with $\kappa$ as in~\eqref{kappa}, and where ${\rm Res}_{s=0}$ denotes the coefficient of $s^{-1}\bar s^0$. For $l=0$, this is~\eqref{Phi kappa}. For odd $l$, the expression in brackets only contains half-integer powers of $s$, and~\eqref{eq:Ul residue} vanishes, in agreement with~\eqref{eq:Wodd}. For $l=2n$, $U^{2n}=(1-4Mu/m^2)^n$ has a pole of order $n$ at $s=0$, and the residue requires $v$, $f$, $u$ and $\widehat G^J_{\bm\mu}$ up to order $s^n$.

At $J=H$, by~\eqref{v identity 5d}, the factors $\vartheta_{3-2\mu_i}(2\tau,v)$ of~\eqref{GH} combine into
\begin{center}
    $(\vartheta_3(2\tau,v)/\vartheta_3(2\tau_0,z))^9\prod_i\vartheta_{3-2\mu_i}(2\tau_0,z)$~.
\end{center}
With~\eqref{nu*}, it follows: 
\begin{equation}
  \big\langle U^{2n}\big\rangle^H_{\bm\mu}(X)=\Big(\prod_{i=1}^{b_2^-}\mathsf Y^{\rm UV}_{\mu_i}\Big)\big\langle U^{2n}\big\rangle_{\mu_0}(\mathbb P^2)~,
\end{equation}
\ie,  the blowup formula also holds with Wilson loop insertions.

For $\mathbb P^2$, as for~\eqref{P2}, the holomorphic part in the natural grading is
\begin{equation}\label{eq:W2n P2}
  Z^{\rm nat}_\mu\big[W^{2n}\big]:=\sum_{c_2}\Omega^{(2n)}(2\mu,c_2;y)\,\sfq^{\,c_2-\mu^2}
  =-\frac{h_{\mathbb P^2}(\sfq,y)^2}{c^{2n}\,(w-w^{-1})}\,\mathop{\rm Res}_{s=0}\bigg[\frac{\nu}{\nu_*}\,U^{2n}\,G_\mu(\tau,v)\bigg]~,
\end{equation}
with $c^{-2}=-(w-w^{-1})^2/M$ from~\eqref{eq:cW}, and $\Omega^{(0)}=\Omega$. For $c_1=H$, we list the coefficients of $w^{2k},w^{2k-2},\dots,w^0$ of $\Omega^{(2)}$ and $\Omega^{(4)}$, with $w^{2k}$ the highest power, and their values at $y=1$:
\begin{center}
\begin{tabular}{c|l|r|l|r}
$c_2$ & $\Omega^{(2)}(1,c_2;y)$ & $y{=}1$ & $\Omega^{(4)}(1,c_2;y)$ & $y{=}1$\\ \hline
1 & 4 & 4 & 16 & 16\\
2 & 10, 16 & 36 & 3, $-28$, 194 & 144\\
3 & 16, 40, 80 & 192 & 30, $-138$, 42, 900 & 768\\
4 & 20, 65, 202, 238 & 812 & 114, $-271$, $-437$, 619, 3198 & 3248\\
5 & 20, 84, 330, 604, 840 & 2916 & 294, $-356$, $-890$, $-1586$, 3436, 9868 & 11664
\end{tabular}
\end{center}
For $c_1=0$, we list the coefficients of $w^{2k},\dots,w^0$ of $(w+w^{-1})\,\Omega^{(2)}(0,c_2;y)$:
\begin{center}
\begin{tabular}{c|l|r}
$c_2$ & $(w+w^{-1})\,\Omega^{(2)}(0,c_2;y)$ & $\Omega^{(2)}|_{y=1}$\\ \hline
0 & $-\frac12$, $-1$ & $-1$\\
1 & $\frac52$, 0, $-5$ & 0\\
2 & 8, 15, $\frac52$, $-9$ & 21\\
3 & 15, 42, $\frac{115}2$, 34, 7 & 152\\
4 & $\frac{45}2$, 77, 163, 220, 170, 117 & 711\\
5 & $\frac{59}2$, 116, 294, 565, 740, 675, 585 & 2712
\end{tabular}
\end{center}
We note the following features.
\begin{itemize}
\item For $c_1=H$, all $\Omega^{(2n)}$ are Laurent polynomials in $w$ with integer coefficients. This is a non-trivial check of the normalisation~\eqref{eq:cW} and of~\eqref{v identity 5d}: separately, $M$, $c^2$ and the residue have denominators such as $w^2+10+w^{-2}$, which cancel. We find the same for $n=3,4,5$.
\item For $c_2=1$ and $c_1=H$, the moduli space is a point, and $\Omega^{(2n)}=4^n$, the classical value $W^{2n}$ at $W=\pm2$.
\item At $y=1$, \ie,  $m=0$, we have $M=0$, so $U^2=1$ by~\eqref{tilde U sqrt u} and $c^2=\frac14$. Hence, $\Omega^{(2n)}|_{y=1}=4^n\,\Omega|_{y=1}$, as in the tables.
\item For $c_1=0$, the constant term is $(w+w^{-1})^{2n}\,\Omega(0,0;y)$, as for $W=w+w^{-1}$ on the strictly semistable sheaf $\mathcal O\oplus\mathcal O$. For $c_2=1$, $\Omega^{(2)}$ is non-zero although $\Omega(0,1;y)=0$, but it vanishes at $y=1$.
\end{itemize}

\section{K3 surfaces}\label{sec:K3}

For K3 surfaces the refined Vafa--Witten invariants are known rigorously. They were conjectured by Göttsche and
Kool~\cite{Gottsche:2017vxs} and proven by Thomas~\cite{Thomas:2018lvl,Thomas:2024uyr}; see also~\cite{Laarakker:2018cwb} for the monopole
contributions on surfaces with $p_g>0$. In this section, we derive them from the $U$-plane perspective and find perfect agreement.

\sss{Contributions of the singularities.}
Since $b_2^+({\rm K3})=3$, the $U$-plane integral vanishes, and the partition function is the sum of the
contributions of the six $I_2$ singularities $\mathtt U_j^\pm$, as discussed in~\eqref{tU_j}. We follow closely the corresponding
computation for topological SQCD in~\cite{Furrer:2026byd,FMM:future}.
For K3, $K^2=0$, and so the canonical $\mathrm{Spin}^c$ structure $\ell=0$ corresponds to $\bm k_m=0$. As a consequence, we do not require the couplings $\tC_j$ and $\tD_j$. 
The only basic class is
$c=0$, with ${\rm SW}(0)=1$. K3 is of SW simple type, so the residue at each singularity reduces to the leading coefficient of the local expansion. 

From~\eqref{eq:n2star}, $U^2=1-4Mu/m^2$ and~\eqref{CB functions}, we compute the couplings~\eqref{eq:UD local} and~\eqref{eq:tx}:
\begin{equation}\label{tm}
\begin{aligned}
  \mathtt m_j&=-\varsigma_j\,\frac{128\,M\,\eta(\tau_0)^{12}}{\mathtt U_j\,\vartheta_{k_j}(\tau_0)^8}~,\qquad
  &(k_j)&=(2,4,3)~,\qquad (\varsigma_j)=(1,-1,1)~,\\
  \mathtt x_j&=\zeta_j\,\frac{\vartheta_{k_j}(\tau_0)^2}{8\beta\sqrt M\,\eta(\tau_0)^6}~,\qquad &(\zeta_j)&=(i,-i,1)~.
\end{aligned}
\end{equation}
On the second sheet, $\mathtt m_j$ and $\mathtt x_j$ both change sign, so that $\mathtt m_j\mathtt x_j$ is unchanged.
The signs of $\mathtt m_j$ and $\mathtt x_j$ depend on the choice of branches, but only $(\mathtt m_j\mathtt x_j)^2$
enters below.

For K3, $\chi_h=2$ and $K^2=0$. We consider the flux $\bm\mu=0$, \ie,  $c_1\in 2L$, represented by $c_1=0$, and
denote the generating function of the refined invariants by $Z_0^{\rm K3}$. In the unrefined limit, it reduces to the ${\rm SU}(2)$ partition function of~\cite{Vafa:1994tf}. The ${\rm SO}(3)$
partition function also includes the fluxes $\bm\mu\neq0$, which we do not consider here. By~\eqref{eq:ZSWj},
\begin{equation}\label{eq:ZK3sum}
  Z^{\rm K3}_0=\widetilde{\mathcal N}\sum_{j=1}^3\sum_\pm c_j^{-1}\,(\mathtt m_j\mathtt x_j)^2~,
\end{equation}
where $\widetilde{\mathcal N}$ absorbs $\mathcal N$, $\alpha_{\rm g}$ and $\beta_{\rm g}$, and the $c_j$ are the relative
normalisations of the three duality frames. The transformation $\tau_0\to\tau_0+1$ exchanges $\mathtt U_2$ and
$\mathtt U_3$, and maps $(\mathtt m_2\mathtt x_2)^2$ to $(\mathtt m_3\mathtt x_3)^2$, so $c_2=c_3$. We fix
$c_j=(1,2^{11},2^{11})$ by imposing S-duality, and by requiring that the unrefined limit reproduces the Vafa--Witten
formula~\cite[Equation (4.17)]{Vafa:1994tf}, see~\eqref{eq:VWK3} below. With $\mathtt U_j^2=1-e_jM$ and~\eqref{tm}, we obtain
\begin{equation}\label{Z0K3initial}
  Z_0^{\rm K3}=-\frac{M\widetilde{\mathcal N}\eta(\tau_0)^{12}}{4\beta^2}\bigg(\frac{2^{11}}{(1-e_1M)\,\vartheta_2(\tau_0)^{12}}
  +\frac{1}{(1-e_2M)\,\vartheta_4(\tau_0)^{12}}-\frac{1}{(1-e_3M)\,\vartheta_3(\tau_0)^{12}}\bigg)~.
\end{equation}

This can be simplified as follows. By~\cite[Subsection 4.1]{Vafa:1994tf}, the unrefined K3 partition function is a (modified) Hecke
transform of order 2 of $G(\tau)\equiv\eta(\tau)^{-24}$. Indeed, the theta functions in~\eqref{Z0K3initial} can be
eliminated with
\begin{equation}\label{eq:Gtheta}
  G(2\tau_0)=\frac{2^{12}}{\vartheta_2^{12}\eta^{12}}~,\qquad G\Big(\frac{\tau_0}2\Big)=\frac{1}{\vartheta_4^{12}\eta^{12}}~,\qquad
  G\Big(\frac{\tau_0+1}2\Big)=-\frac{1}{\vartheta_3^{12}\eta^{12}}~,
\end{equation}
and the three terms are labelled by the half-periods of the torus $E_{\tau_0}=\mathbb C/(\mathbb Z+\tau_0\mathbb Z)$, \ie,  its
non-zero 2-torsion points,
\begin{equation}\label{half periods}
  \omega\in E_{\tau_0}[2]\setminus\{0\}=\Big\{\frac12,\frac{\tau_0}2,\frac{1+\tau_0}2\Big\}~,
\end{equation}
with $\wp(\omega_j)=\pi^2e_j$ by~\eqref{eq:wp theta} and~\eqref{halfperiods}. The quotient $E_{\tau_0}/\langle\omega\rangle$
is a 2-isogenous torus, with modulus
\begin{equation}\label{eq:tauomega}
  \tau_\omega=\frac{a_\omega\tau_0+b_\omega}{d_\omega}=2\tau_0~,\ \frac{\tau_0}2~,\ \frac{\tau_0+1}2~,\qquad
  (a_\omega,b_\omega,d_\omega)=(2,0,1)~,\ (1,0,2)~,\ (1,1,2)~,
\end{equation}
for $\omega=\frac12,\frac{\tau_0}2,\frac{1+\tau_0}2$, respectively. The integers $d_\omega$ appear as weights below,
and $a_\omega$ in the elliptic argument in~\eqref{K3 Jacobi}. Using $M=\pi^2/\wp(z)$ from~\eqref{M wp}, we have
$M/(1-e_jM)=\pi^2/(\wp(z)-\wp(\omega_j))$. We fix the normalisation by comparison with~\eqref{K3 Thomas} below,
\begin{equation}\label{eq:Ntilde}
  \widetilde{\mathcal N}=8\beta^2\eta(\tau_0)^{-12}\,\frac{(w-w^{-1})^2}{\vartheta_1(\tau_0,z)^4}~,
\end{equation}
and obtain
\begin{equation}\label{K3 final}
  Z_0^{\rm K3}=\pi^2\,\eta(\tau_0)^{12}\,\frac{(w-w^{-1})^2}{\vartheta_1(\tau_0,z)^4}
  \sum_{\omega\in E_{\tau_0}[2]\setminus\{0\}}\frac{d_\omega\,\eta(\tau_\omega)^{-24}}{\wp(\omega)-\wp(z)}~.
\end{equation}
Each term has a double pole at $z=\omega$, where $\mathtt U_j^+$ and $\mathtt U_j^-$ collide in an $I_4$ singularity at $U=0$, as discussed in Section~\ref{subsec:SW}. For $\omega=\frac{\tau_0}2,\frac{1+\tau_0}2$ these lie at $y=\pm\qq^{1/2}$ and only bound the domain of convergence of the $\qq$-expansion, whereas for $\omega=\frac12$ the pole is at $y=-1$, and gives the denominator $[2]_y^2$ of the strictly semistable contribution, discussed below in~\eqref{K3 Thomas}.

\sss{Expansion.}
We write $Z_0^{\rm K3}=\sum_{c_2}\Omega(0,c_2;y)\,\qq^{c_2}$. The terms of~\eqref{K3 final} with
$\omega=\frac{\tau_0}2,\frac{1+\tau_0}2$, which come from $\mathtt U_2^\pm$ and $\mathtt U_3^\pm$, give palindromic Laurent
polynomials in $w$ of degree $d=4c_2-6$ with integer coefficients. We list their coefficients of
$w^d,w^{d-2},\dots,w^0$, together with the Euler number of the full $\Omega(0,c_2;y)$: 
\begin{center}
{\small\setlength{\tabcolsep}{4pt}
\begin{tabular}{c|l|r}
$c_2$ & $\omega=\frac{\tau_0}2,\frac{1+\tau_0}2$ & $\Omega|_{y=1}$\\ \hline
$0$ & & $\tfrac14$ \\
$1$ & & $0$ \\
$2$ & $2, 20$ & $30$ \\
$3$ & $4, 64, 508, 2048$ & $3200$ \\
$4$ & $6, 108, 1062, 7128, 33492, 92664$ & $176337$ \\
$5$ & $8, 152, 1616, 12280, 72544, 339688, 1205064, 2667792$ & $5930496$ \\
$6$ & $10, 196, 2170, 17432, 111692, 595880, 2686364, 10098720, 29742228, 56674616$ & $143184800$ \\
\end{tabular}}
\end{center}
These are the normalised $\chi_y$-genera $y^{-n}\chi_{-y}({\rm K3}^{[n]})$ of the Hilbert schemes of $n=2c_2-3$
points on K3~\cite[Theorems 5.38 and 5.44]{Thomas:2018lvl}. The term with $\omega=\frac12$, from $\mathtt U_1^\pm$, contributes only for even $c_2=2n$. It equals
$(w+w^{-1})^{-2}$ times $y^{-2n}\chi_{-y^2}({\rm K3}^{[n]})$, \ie,  for $c_2=0,2,4,6$, $(w+w^{-1})^{-2}$ times
\begin{equation}
  1~,\quad 2w^4+20+2w^{-4}~,\quad 3w^8+42w^4+234+\dots~,\quad 4w^{12}+64w^8+508w^4+2048+\dots~,
\end{equation}
where the dots denote the terms with negative powers of $w$. For instance,
$\Omega(0,2;y)=2w^2+20+2w^{-2}+(2w^4+20+2w^{-4})/(w+w^{-1})^2$.

\sss{Comparison with Thomas' formula.}
Let $Z_0^{(r)}(\qq,y)=\sum_k{\rm VW}_{r,k}(y)\,\qq^k$ be the generating function of the refined Vafa--Witten invariants of
a K3 surface $S$ with generic polarisation, for rank $r$, $c_1=0$ and $c_2=k$, \ie,  for the total Chern class
$\alpha=(r,0,k)$ in the notation of~\cite{Thomas:2018lvl,Thomas:2024uyr}. Strictly semistable sheaves are included via Joyce--Song
pairs~\cite[Section 5]{Thomas:2018lvl}. On the instanton branch, the invariants are
$(-1)^{\rm vd}y^{-{\rm vd}/2}\chi^{\rm vir}_{-y}(\mathcal M)$, as in~\eqref{chi-y}, with Thomas' variable $t$ equal to our
$y$. Ref.~\cite[Corollary 5.48]{Thomas:2018lvl} finds:
\begin{equation}\label{Thomas K3}
  Z^{(r)}_0(\qq,y)=\sum_{d|r}\frac1{[d]_y^2}\,\frac dr\,\qq^r\sum_{j=0}^{r/d-1}
  \widetilde\Delta\Big(e^{2\pi idj/r}\qq^{\frac{d^2}r},y^d\Big)^{-1}~.
\end{equation}
Here
\begin{equation}\label{eq:dy}
  [d]_y=\frac{y^{\frac d2}-y^{-\frac d2}}{y^{\frac12}-y^{-\frac12}}~,
\end{equation}
and $\widetilde\Delta$ is given by
\begin{equation}\label{eq:Deltatilde}
  \widetilde\Delta(\qq,y)=\qq\prod_{n\ge1}(1-\qq^n)^{20}(1-y\qq^n)^2(1-y^{-1}\qq^n)^2
  =-\frac{\eta(\tau_0)^{18}\vartheta_1(\tau_0,z)^2}{(w-w^{-1})^2}~,
\end{equation}
with $w=y^{\frac12}$ as before. For $r=2$, the divisors $d=1$ and $d=2$ give
\begin{equation}\label{K3 Thomas}
  Z^{(2)}_0(\qq,y)=\qq^2\bigg(\frac12\Big[\widetilde\Delta\big(\qq^{\frac12},y\big)^{-1}+\widetilde\Delta\big(-\qq^{\frac12},y\big)^{-1}\Big]
  +\frac1{[2]_y^2}\,\widetilde\Delta\big(\qq^2,y^2\big)^{-1}\bigg)~,
\end{equation}
with $[2]_y=w+w^{-1}$.

To compare, let $\varphi_{10,1}(\tau,z)=\eta(\tau)^{18}\vartheta_1(\tau,z)^2$ be the Jacobi cusp form of weight 10 and
index 1, so that $\widetilde\Delta=-\varphi_{10,1}/(w-w^{-1})^2$. With~\eqref{eq:tauomega},~\eqref{K3 Thomas} becomes
\begin{equation}\label{K3 Jacobi}
  \qq^{-2}Z_0^{(2)}(\qq,y)=-(w-w^{-1})^2\sum_{\omega\in E_{\tau_0}[2]\setminus\{0\}}\frac{d_\omega^{-1}}{\varphi_{10,1}(\tau_\omega,a_\omega z)}~.
\end{equation}
This is a modified Hecke transform of $1/\varphi_{10,1}$. The Hecke operator $V_2$ of~\cite[Section 4]{eichler1985theory} would
give the same sum, but with weight $2^{-11}$ instead of $d_\omega^{-1}=1$ for $\omega=\frac12$.

Our result~\eqref{K3 final} agrees with~\eqref{K3 Jacobi} term by term, by the identity
\begin{equation}\label{eq:K3 termwise}
  \frac{1}{\varphi_{10,1}(\tau_\omega,a_\omega z)}
  =\frac{d_\omega^2\,\pi^2\,\eta(\tau_0)^{12}\,\eta(\tau_\omega)^{-24}}{\vartheta_1(\tau_0,z)^4\,\big(\wp(z)-\wp(\omega)\big)}~.
\end{equation}
For $\omega=\frac{\tau_0}2$, this follows from~\eqref{eq:wp theta}, \ie, 
$\wp(z)-\wp(\frac{\tau_0}2)=\pi^2\vartheta_2^2\vartheta_3^2\vartheta_4(z)^2/\vartheta_1(z)^2$, together with
$\vartheta_1(\frac{\tau_0}2,z)=\vartheta_1(\tau_0,z)\,\vartheta_4(\tau_0,z)\,\eta(\frac{\tau_0}2)/\eta(\tau_0)^2$ and
$\vartheta_2\vartheta_3=2\eta(\tau_0)^4/\eta(\frac{\tau_0}2)^2$. The other two terms follow by the modular
transformations $\tau_0\to\tau_0+1$ and $\tau_0\to-1/\tau_0$. In particular, the singularities $\mathtt U_1^\pm$, with
$\tau_\omega=2\tau_0$, reproduce the monopole branch, while $\mathtt U_2^\pm$ and $\mathtt U_3^\pm$ reproduce the instanton
branch.

\paragraph{Unrefined limit and Vafa--Witten.}
Equation~\eqref{K3 final} is the generating function in the modular grading, $Z_0^{\rm K3}=\qq^{-2}\sum_{c_2}\Omega(0,c_2;y)\,\qq^{c_2}$, since $\chi({\rm K3})/12=2$. For $z\to0$, $\wp(z)\simeq z^{-2}$, $(w-w^{-1})^2\simeq-4\pi^2z^2$ and $\vartheta_1(\tau_0,z)^4\simeq(2\pi\eta^3z)^4$, so that the prefactor of each term in~\eqref{K3 final} tends to $\frac14$. Hence
\begin{equation}\label{eq:VWK3}
  Z_0^{\rm K3}\big|_{y=1}=\frac14\sum_\omega d_\omega\,G(\tau_\omega)
  =\frac14G(2\tau_0)+\frac12G\Big(\frac{\tau_0}2\Big)+\frac12G\Big(\frac{\tau_0+1}2\Big)~,
\end{equation}
which is the Vafa--Witten formula~\cite[Equation (4.17)]{Vafa:1994tf}. Its expansion
$\qq^{-2}\big(\frac14+30\,\qq^2+3200\,\qq^3+176337\,\qq^4+\dots\big)$ gives the Euler numbers in the table above.

We leave an evaluation of the K3 partition function for other values of $\bfmu$, as well as for general four-manifolds with $b_2^+>1$ for future work.

\subsubsection*{Acknowledgement}
We would like to thank Jan Manschot, Gregory Moore, Boris Pioline and Alessandro Tanzini for discussions and correspondence. We are particularly grateful to Jan Manschot and Vivek Saxena for feedback on a draft of this paper. O.K. is grateful to B. Pioline and A. Tanzini for their collaboration on the related projects~\cite{Khlaif:2026rnb,KPTtoAppear1}. E.F. would like to thank the Philippe Meyer Institute and the Physics Department of the \'Ecole Normale Sup\'erieure Paris for hospitality during the completion of this work. The work of E.F. is supported by the US Department of Energy under grant DE-SC0010008.  O.K. is a Junior Research Fellow at the Philippe Meyer Institute.

\subsubsection*{AI statement}
The authors acknowledge the use of GPT 6 (OpenAI) and Claude Opus 5.5 (Anthropic) to assist with literature review, computations, and the development of code for symbolic and numerical checks. The central ideas, overall approach and scientific conclusions are the authors’ own. All results, derivations and references have been checked by the authors, who take full responsibility for the content of this paper.

\appendix
\section{Modular and elliptic functions}\label{app:modularForms}
In this Appendix, let us review some of the modular forms that will play an important role in our analysis in the main text.

\subsection{Theta functions}
The Jacobi theta functions are defined as follows:
\begin{equation}\label{JTFSsum}
    \begin{split}
        &\jt_1(\tau,z) := i \sum_{n\in\mathbb{Z}+\frac{1}{2}} (-1)^{n-\frac{1}{2}} q^{\frac{n^2}{2}} y^n~,\\
        &\jt_2(\tau,z) := \sum_{n\in\mathbb{Z}+\frac{1}{2}} q^{\frac{n^2}{2}} y^n~,\\
        &\jt_3(\tau,z) := \sum_{n\in\mathbb{Z}} q^{\frac{n^2}{2}} y^n~,\\
        &\jt_4(\tau,z) := \sum_{n\in\mathbb{Z}} (-1)^n q^{\frac{n^2}{2}} y^n~,
    \end{split}
\end{equation}
where $q\equiv e^{2\pi i\tau}$ and $y\equiv e^{2\pi iz}$. 

With $\jt_i(\tau)\equiv\jt_i(\tau,0)$, we have 
\begin{equation}\label{thetaidentities}
\begin{split}
  &\jt_2(\tau)^4+\jt_4(\tau)^4=\jt_3(\tau)^4~,\qquad \jt_2(\tau)\jt_3(\tau)\jt_4(\tau)=2\eta(\tau)^3~,\qquad \jt_2(\tau)^2=2\jt_2(2\tau)\jt_3(2\tau)~,\\
  &\jt_3(\tau)^2=\jt_3(2\tau)^2+\jt_2(2\tau)^2~,\qquad \jt_4(\tau)^2=\jt_3(2\tau)^2-\jt_2(2\tau)^2~,
\end{split}
\end{equation}
where the Dedekind $\eta$ function and its normalised version, which appears in the natural grading, are
\begin{equation}\label{etaFunc}
  \eta(\tau)=q^{\frac{1}{24}}\prod_{n\geq 1}(1-q^n)~,\qquad \hat\eta(\tau)=q^{-\frac1{24}}\eta(\tau)~.
\end{equation}
We also use the Eisenstein series
\begin{equation}\label{eisenstein}
E_{k}(\tau)=1-\frac{2k}{B_k}\sum_{n=1}^\infty \sigma_{k-1}(n) q^n~.
\end{equation}
The derivatives of the Jacobi theta functions defined in~\eqref{JTFSsum} are:
\begin{equation}\label{DJTFs}
    \begin{split}
        &\frac{1}{2\pi i} \frac{d}{d\tau} \jt_2(\tau)^4 = \frac{\jt_2(\tau)^4}{6} \left(E_2(\tau) + \jt_3(\tau)^4 + \jt_4(\tau)^4\right)~,\\
        &\frac{1}{2\pi i} \frac{d}{d\tau} \jt_3(\tau)^4 = \frac{\jt_3(\tau)^4}{6} \left(E_2(\tau) + \jt_2(\tau)^4 - \jt_4(\tau)^4\right)~,\\
        &\frac{1}{2\pi i} \frac{d}{d\tau} \jt_4(\tau)^4 = \frac{\jt_4(\tau)^4}{6} \left(E_2(\tau) - \jt_2(\tau)^4 - \jt_3(\tau)^4\right)~,
    \end{split}
\end{equation}
with $E_2$ as in~\eqref{eisenstein}.

\subsection{The \ws{} function}
\label{app:weierstrass}
Consider a lattice $\Lambda=\mathbb Z\omega \oplus\mathbb Z \omega'$, with $\tau=\omega'/\omega \in \mathbb H$.
The \ws{} elliptic function is a map from $\mathbb C/\Lambda$ to $\mathbb C$, 
\bea
\label{eq:WPv1}
\wp_\Lambda(z)\coloneqq \wp_\Lambda(z,\omega,\omega')\coloneqq \frac{1}{z^2}+\sum_{\lambda\in \Lambda\setminus \{0\}}\left(\frac{1}{(z-\lambda)^2}-\frac{1}{\lambda^2}\right)~,
\eea
where we use the subscript $\Lambda$ to stress that it is a lattice sum. The \ws{} $\wp_\Lambda$ function is homogeneous of degree $-2$, that is, it satisfies
\bea\label{wp homogeneity}
\wp_\Lambda(tz,t\omega,t\omega')=t^{-2}\wp_\Lambda(z,\omega,\omega')
\eea
for all $t\neq 0$. Thus, we can express it as a function of $z$ and $\tau=\omega'/\omega$ only, which we denote by 
\bea\label{eq:WPv2}
\wp(z,\tau)\coloneqq\wp_\Lambda(z,1,\tau)=\omega^2\wp_\Lambda(\tfrac{z}{\omega},\omega,\omega')~,
\eea
where we remove the subscript. Moreover, we sometimes drop the dependence on $\tau$, and denote $\wp(z)=\wp(z,\tau)$. 
The function $\wp$ is meromorphic in $\mathbb C$ with double poles in $\Lambda_\tau=\mathbb Z\oplus\tau\mathbb Z$. It is even, $\wp(-z)=\wp(z)$, and doubly periodic, $\wp(z+\lambda)=\wp(z)$ for all $\lambda\in\Lambda$. The Laurent expansion at $z=0$ reads
\bea
\wp(z)=\frac{1}{z^2}+\sum_{k=1}^\infty (2k+1)G_{2k+2}z^{2k}~, \qquad G_{k}(\Lambda)=\sum_{\lambda\in \Lambda\setminus \{0\}}\lambda^{-k}~,
\eea
where $G_k$ are the Eisenstein series, which are related to the $E_k$ of~\eqref{eisenstein} as $G_k=2\zeta(k)E_k$ to the normalisations $E_k$. We can express $\wp(z)$ in terms of the elliptic Jacobi theta functions,
\bea\label{eq:wp theta}
\wp(z)=\left(\frac{\pi\jt_2\jt_3\jt_4(z)}{\jt_1(z)}\right)^2-\frac{\pi^2}{3}(\jt_2^4+\jt_3^4)~,
\eea
where we suppress the $\tau$ dependence.

The zeros of $\wp'$ are the half-periods
\be\label{eq:half periods}
\omega\in E_{\tn}[2]\setminus\{0\}=\Big\{\tfrac12,\ \tfrac{\tn}2,\ \tfrac{1+\tn}2\Big\}~.
\ee
The values of $\wp$ at the half-periods are:
\be\label{halfperiods wp}
\wp(\tfrac12)=\pi^2e_1~,\qquad \wp(\tfrac\tau2)=\pi^2e_2~,\qquad \wp(\tfrac{1+\tau}2)=\pi^2e_3~.
\ee
They are given explicitly in terms of theta functions,
\begin{equation}\label{halfperiods}
\begin{split}
    &e_1(\tau) \equiv \frac13 (\jt_3(\tau)^4 + \jt_4(\tau)^4)~,\\
    &e_2(\tau) \equiv - \frac13 (\jt_2(\tau)^4 + \jt_3(\tau)^4)~,\\
    &e_3(\tau) \equiv \frac13 (\jt_2(\tau)^4 - \jt_4(\tau)^4)~.
\end{split}
\end{equation}
As a consequence, $\sum_je_j=0$, $e_1e_2+e_1e_3+e_2e_3=-\frac13E_4$ and $e_1e_2e_3=\frac2{27}E_6$.

The \ws{} function satisfies the differential equation
\bea
\label{eq:Weierstrass}
\wp'(z)^2&=4(\wp(z)-\pi^2 e_1)(\wp(z)-\pi^2 e_2)(\wp(z)-\pi^2 e_3) \\
&=4\wp(z)^3-g_2 \wp(z)-g_3~,
\eea
which gives the uniformisation $(x,y)=(\wp(z),\wp'(z))$ of the elliptic curve $y^2=4x^3-g_2x-g_3$.

\section{4d \texorpdfstring{$\nstar$}{N=2*} theory}
\label{app:nstar}
The $\beta\to 0$ limit of the 5d $\CN=1^*$ theory on $\mathbb R^4\times \mathbb S^1_\beta$ recovers the 4d $\SU(2)$ $\nstar$ theory, which has an adjoint hypermultiplet with mass $m$. This theory is a perturbation of the maximally supersymmetric $\CN=4$ theory by an $\CN=2$ invariant mass term.

\sss{Seiberg--Witten curve.}
The Seiberg--Witten curve is~\cite{Seiberg:1994aj}:
\begin{equation}\label{n=2*curve}
y^2 = \prod_{i=1}^3 \left(x - e_i(\tn)  u - \frac14 e_i(\tn)^2 m^2\right)~,
\end{equation}
with the half-periods defined as in~\eqref{halfperiods}, which are functions of $\tn$.
It can be rewritten in \ws{} form~\eqref{curve ws}, with \ws{} invariants $g_2$ and $g_3$:\footnote{The $\CJ$-invariant of the elliptic surface is a rational function of degree 6 in $u$. We use the modular lambda function $\lambda=\jt_2^4/\jt_3^4$  as a generator of the intermediate field for $\Gamma(2)$, which factors the associated sextic equation into quadratic equations~\cite{Aspman:2021vhs}.} 
\begin{equation}\label{g2g34dN2*}
\begin{split}
       &g_2=\frac1{27}\left(9E_4u^2+\frac32E_6m^2u+\frac1{16}E_4^2m^4\right)~, \\
       &g_3=\frac1{729}\left(27E_6u^3+\frac{27}4E_4^2m^2u^2+\frac9{16}E_4E_6m^4u+\frac1{64}(2E_6^2-E_4^3)m^6\right)~,
\end{split}
\end{equation}
with $E_{4}$ and $E_6$ the Eisenstein series. Using well-established 
techniques, we express $u$ as a function of $\tau$:\footnote{See~\cite{Aspman:2021vhs}}
\begin{equation}\label{un=2*theta}
 u(\tau,\tn)\, =\, m^2\, \frac{\jt_4(\tau)^4\,\jt_3(\tn)^8 \,+\, 2\, \jt_2(\tau)^4  \,\jt_3(\tn)^4\,  \jt_4(\tn)^4 \,-\, \jt_3(\tau)^4 \, \jt_4(\tn)^8}{12 \,f(\tau,\tn)}~,
\end{equation}
where we introduced:
\begin{equation}\label{functionf}
f(\tau,\uv)\coloneqq \jt_4(\tau)^4\jt_3(\uv)^4 - \jt_3(\tau)^4 \jt_4(\uv)^4~.
\end{equation}
This expression agrees with previous results~\cite{Huang:2011qx,Manschot:2021qqe}.
It is a meromorphic modular form under a simultaneous $\SL$ transformation of both $\tau$ and $\uv$ with weight $2$ for $\uv$ and weight $0$ for $\tau$. For fixed $\tn$, it is a modular form for $\Gamma(2)$.

The Kodaira singular configuration is: 
\bea
(I_0^*;3I_2)~.
\eea
The three $I_2$ singularities are at:
\bea
\tu_j\coloneqq \frac{m^2}{4}e_j(\tn)~.
\eea
The mathematical discriminant is $\Delta_{\rm math}=\prod_{j=1}^3(u-\tu_j)^2$.
The physical discriminant~\cite{Shapere:2008zf} reads accordingly: 
\begin{equation}\label{discriminantn2star}
\Delta\,=\,\prod_{j=1}^3({u}\,-\,\tu_j)\,=\,(2m)^6\,\frac{\eta(\tau)^{12}\,\eta(\uv)^{24}}{f(\tau,\uv)^3}~.
\end{equation}
The weak-coupling $I_0^*$ singularity $ u=\infty$ is at a finite value $\tau=\tn$ (modulo $\Gamma(2)$).

At the cusps of the fundamental domain for $\Gamma(2)$, we find the values:
\bea\label{n2starsing}
 u(\im\infty,\uv)& = \tu_1~, \quad 
 u(0,\uv)& = \tu_2~, \quad 
 u(1,\uv)& = \tu_3~.
\eea
At the singularities $\tau\to 0$ and $\tau\to 1$ a monopole and a dyon become massless~\cite{Seiberg:1994rs,Seiberg:1994aj}. They flow to the singularities $\pm2\Lambda^2$ 
of the pure $\CN=2$ theory in the decoupling limit $m\to\infty$.

\sss{Coulomb branch functions.}
The holomorphic period evaluates to:
\begin{equation}\begin{aligned}\label{n2stardadu}
\frac{da}{d u}(\tau,\uv)&\,=\,\frac{\sqrt{f(\tau,\uv)}}{4m  \,\eta(\uv)^6}~.
\end{aligned}\end{equation}
We can differentiate~\eqref{un=2*theta} with respect to $\tau$ to find: 
\begin{equation}\label{dutilde/dtau}
\frac{d u}{d\tau} \,=\, 2^6 \,\pi \im \, m^2 \,\frac{\eta(\tau)^{12} \,\eta(\uv)^{12}}{f(\tau,\uv)^2}~.
\end{equation}
For this, one needs to consider the explicit form of the derivatives of the Jacobi theta functions given in~\eqref{DJTFs}. It is then straightforward to compute:
\begin{equation}\label{dadtaunf2star}
\frac{da}{d\tau} \,=\, \frac{da}{d u}\, \frac{d u}{d\tau} \,=\, 16\,\pi\im \, m\, \frac{\eta(\tau)^{12} \,\eta(\uv)^6}{f(\tau,\uv)^{3/2}}~,
\end{equation}
which agrees with~\cite[Equation (B.24)]{Manschot:2021qqe}.
This allows one to prove the Matone-type relation~\cite[Equation (4.30)]{Manschot:2021qqe}:
\begin{equation}\label{n2starmatone}
\frac{d u}{d\tau}\,=\,\frac{16\pi\im}{m^2}\,\left(\frac{da}{d u}\right)^2 \,\Delta~.
\end{equation}

An argument analogous to that in Section~\ref{sec:flavour coupling} gives 
\bea\label{nstar identity}
\frac{\jt_2(2\tau,v)}{\jt_3(2\tau,v)}\,=\,\frac{\jt_2(2\tn)}{\jt_3(2\tn)}~.
\eea

Inserting $A\propto (\frac{d u}{da})^{\frac12}$ and $B\propto \Delta^{1/8}$ from~\eqref{n2stardadu} and~\eqref{discriminantn2star} gives
\bea\label{C nstar}
C\,=\,\CN_*\, \frac{f(\tau,\tn)^{\frac12}\,\eta(\tn)^8\,\jt_3(2\tau,v)^4}{\eta(\tau)^6\,\jt_3(2\tn)^4}~,
\eea
with a constant $\CN_*$ fixed by comparison with the literature.

\renewcommand{\baselinestretch}{1.2} 
\bibliography{uplane} 
\bibliographystyle{ytamsalpha} 
\end{document}